\documentclass[a4paper,11pt]{article}
\usepackage{jheppub} 
\usepackage{lineno}
\usepackage[utf8]{inputenc}
\usepackage{amsmath, amssymb, amsfonts}
\usepackage{amsthm}
\usepackage{xcolor}
\usepackage{comment}
\usepackage{hyperref}
\usepackage{tikz}
\usepackage{rotating}
\usepackage{array}
\usepackage{appendix}
\usepackage{bbold}
\usepackage{textcomp}
\usepackage{float}
\usepackage{comment}
\usepackage{diagbox}
\newcolumntype{C}{>{$}c<{$}}
\usepackage{booktabs,multirow}
\allowdisplaybreaks

\usepackage{mathtools}
\usepackage{mathrsfs}
\usepackage{dsfont}
\usepackage{xfrac}
\usepackage{graphicx}
\usetikzlibrary{calc,decorations.pathreplacing}
\usetikzlibrary{arrows,chains,matrix,positioning,scopes,decorations.markings,arrows.meta,hobby,intersections,shapes.geometric}

\DeclareMathOperator{\tr}{tr}
\def\Ham{\mathsf{H}}
\def\hol{c}
\def\SchottkyG{\Gamma^S}
\def\TSchottkyG{\tilde{\Gamma}^S}

\title{Integrability Does Not Melt:\\ Conformal Blocks at Finite Temperature and Beyond}

\author[a]{Ilija Buri\'c,}
\author[b]{Francesco Mangialardi,}
\author[c]{Francesco Russo,}
\author[b,d]{Volker Schomerus}

\affiliation[a]{School of Mathematics and Hamilton Mathematics Institute, Trinity College, Dublin 2, Ireland}
\affiliation[b]{Deutsches Elektronen Synchrotron DESY, Notkestr. 85, 22607 Hamburg, Germany}
\affiliation[c]{CPHT, CNRS, \'Ecole polytechnique, Institut Polytechnique de Paris, 91120 Palaiseau, France}
\affiliation[d]{II. Institut f\"{u}r Theoretische Physik, Universit\"{a}t Hamburg, Luruper Chaussee 149, D-22761 Hamburg, Germany}

\begin{document}

\abstract{
Conformal field theories in $d$ dimensions can be placed on a large family of conformally flat manifolds, obtained by gluing three-holed spheres along a trivalent graph. The family includes the sphere $S^d$, the thermal manifold $S^1\times S^{d-1}$ and the genus-two geometry of Benjamin et al. Correlation functions on these manifolds contain the same dynamical data as on the sphere, but their partial wave expansions involve new and considerably more intricate conformal blocks. We show that these blocks are governed by quantum Hitchin integrable systems. More precisely, the Casimir differential equations for $N$-point blocks on a genus-$g$ manifold arise from the Hitchin system on an auxiliary Riemann surface of genus $g$ with $N$ punctures, taken to a maximal degeneration limit that is selected by the OPE channel. We derive this through the critical-level limit of auxiliary WZNW models for the complexified conformal group. At genus zero, we recover the known relation between multipoint blocks and Gaudin models. At genus one, thermal blocks are described by degenerate elliptic Hitchin systems: integrability does not melt. Since Hitchin systems also describe the Coulomb branches of four-dimensional $\mathcal{N}=2$ theories of class $\mathcal{S}$, we obtain a dictionary between conformal blocks and supersymmetric gauge theories.}

\maketitle

\section{Introduction}

In two dimensions, it has long been appreciated that conformal field theory should be studied not only on the sphere $S^2$ but also on Riemann surfaces of arbitrary genus. Crossing symmetry of four-point functions on the sphere does not by itself guarantee a consistent theory: modular covariance of one-point functions on the torus is an independent requirement, and only together the two ensure consistency on surfaces of any genus \cite{Friedan:1986ua,Moore:1988qv}. The torus in particular has turned out to be extremely powerful: modular invariance of the torus partition function relates the high- and low-temperature behaviour of the theory and underlies Cardy's formula for the asymptotic density of states \cite{Cardy:1986ie}, as well as the modern numerical and analytic modular bootstrap \cite{Hellerman:2009bu,Friedan:2013cba,Collier:2016cls}. Surfaces of genus two have been used to extend these constraints to OPE coefficients \cite{Keller:2017iql,Cho:2017fzo}. In higher dimensions, the study of conformal field theories on manifolds other than the sphere $S^d$ has only just begun, with a considerable amount of work dedicated to the thermal manifold $S^1_\beta \times S^{d-1}$, \cite{Cardy:1991kr,El-Showk:2011yvt,Gobeil:2018fzy,Benjamin:2023qsc,Benjamin:2024kdg,Buric:2024kxo,Buric:2025uqt,Buric:2026pes}. In addition, Benjamin, Lee, Ooguri and Simmons-Duffin introduced a conformally flat manifold of `genus two', sewn from two three-holed spheres, and used it to obtain new insight into the asymptotics of heavy-heavy-heavy OPE coefficients \cite{Benjamin:2023qsc}; see also \cite{Simmons-Duffin:2025qox} for the associated crossing equation.\footnote{Higher-genus partition functions in arbitrary spacetime dimension have also recently appeared in the study of vacuum correlations, where they compute the sandwiched Rényi mutual information between disjoint balls \cite{Jia:2026ujf}.} What these two examples have in common is that correlation functions of local fields contain no new dynamical information compared to the sphere. They are fully determined by the spectrum of the theory on $S^{d-1}$ and its OPE coefficients, i.e.\ by the same data that determine correlation functions on $S^d$. 
On the other hand, their partial wave expansions involve new, and considerably more complicated, conformal blocks. Very little is known about these beyond the simplest cases, see \cite{Gobeil:2018fzy,Alkalaev:2022kal,Alkalaev:2023evp,Alkalaev:2024jxh,Buric:2024kxo,Buric:2025uqt,Ammon:2025cdz,Alkalaev:2026sha, Mandrygin:2026hik} for thermal blocks and \cite{Simmons-Duffin:2025qox} for genus two.
\smallskip

On the sphere, by contrast, conformal blocks have been under intense study for more than two decades. Moreover, an increasingly important role in this effort has been played by integrability. For scalar four-point functions, Dolan and Osborn characterised the blocks as eigenfunctions of the Casimir differential operators of the conformal group, acting on the two cross ratios \cite{Dolan:2003hv}. These equations gave access to closed-form expressions in $d=6$, extending the earlier ones in $d=2$ and $d=4$ \cite{Dolan:2000ut}, and to series representations in general $d$ \cite{Dolan:2003hv,Dolan:2011dv,Isachenkov:2017qgn}; see also \cite{Costa:2011dw,Hogervorst:2013sma,Hogervorst:2013kva,CastedoEcheverri:2015mkz,CastedoEcheverri:2016dfa,Costa:2016hju,Costa:2016xah,Karateev:2017jgd,Erramilli:2020rlr} for efficient radial expansions, treatment of spinning operators and further results. It was later observed by Isachenkov and one of the present authors that, after a simple change of variables and conjugation by an elementary function, the Casimir equation coincides with the eigenvalue equation of a two-particle hyperbolic Calogero-Sutherland Hamiltonian of type $BC_2$, whose couplings depend on the dimension $d$ and on the differences of external conformal weights, \cite{Isachenkov:2016gim}. Conformal blocks are thus wavefunctions of a (super)integrable quantum mechanical system, and results from harmonic analysis and the theory of Heckman-Opdam hypergeometric functions become directly available for conformal field theory, \cite{Isachenkov:2017qgn}. This reinterpretation was subsequently extended to spinning four-point functions and to defect configurations \cite{Schomerus:2016epl,Schomerus:2017eny,Isachenkov:2018pef,Buric:2022ucg}. In a series of papers \cite{Buric:2020dyz,Buric:2021ywo,Buric:2021ttm,Buric:2021kgy} it was then shown that the same relation extends to correlation functions of $N$ scalar fields. For $N > 4$ and $d\geq 3$, the Casimir operators no longer suffice to characterise the blocks, and additional vertex differential operators are required. Both sets of operators are obtained from an integrable Gaudin model on an auxiliary $N$-punctured two-sphere, whose spins take values in representations of the conformal group. The multipoint blocks are wavefunctions of this Gaudin model in a particular limit of its inhomogeneities, in which the punctures collide in a hierarchical pattern that reflects the choice of an OPE channel \cite{Buric:2021ywo}. These OPE limits correspond to maximally degenerate stable curves \cite{Aguirre:2010rho}, and for comb channels they reduce to the caterpillar limit.
\smallskip

The main goal of the present work is to bring the above two strands together, i.e.\ to extend the relation between conformal blocks and integrability from the sphere to a large class of conformally flat manifolds that includes the thermal manifold and the genus-two geometry of \cite{Benjamin:2023qsc} as special cases, but is considerably more general. The manifolds we consider are constructed by gluing elementary building blocks, following the idea of \cite{Benjamin:2023qsc}. The combinatorial input is a trivalent graph $\Gamma$ with $g$ independent loops and $N$ external legs. To each of its $2g-2+N$ vertices we associate a three-holed $d$-sphere, whose boundary components are identified along the internal edges of $\Gamma$ by conformal transformations. The remaining $N$ holes are closed off with balls, each containing the insertion point of a local field. For $g=0$, this reproduces the sphere $S^d$ with $N$ insertions and $\Gamma$ is an ordinary OPE diagram, while for $g=1$ we recover the thermal manifold $S^1 \times S^{d-1}$. As we shall show, the resulting manifolds, or more precisely, their moduli spaces of conformal structures, depend only on $g$ and $N$, whereas the graph $\Gamma$ specifies an OPE channel in which correlation functions may be expanded in conformal blocks. As in the two examples above, correlators on these manifolds are determined by the dynamical data of the theory on $S^d$, i.e. the coefficients $\Lambda$
in the conformal block expansion 
\begin{equation}  \label{eq:correlatorgenusg}
\langle \phi_1(x_1) \dots \phi_N(x_N) \rangle_{\{g_e\}} = \Omega_{\Delta_i}(x_i,g_e) 
\sum_{\{\mathcal{O}_e\}} \Lambda^{\{\Delta_e,\ell_e\}}_{\Gamma;\{\Delta_i\}} \; g^{\Gamma;\{\Delta_i\}}_{\{\Delta_e,\ell_e\}}(\zeta) \,,
\end{equation} 
can be written as $(2g-2+N)$-fold products of the OPE coefficients $\lambda$ for primary fields in 
the CFT on the sphere. In this formula, the summation on the right hand side runs over sets of primary fields $\mathcal{O}_e$ with $e = 1, \dots, E = 3g-3+N$ of weight $\Delta_e$ and spin $\ell_e$ (not necessarily symmetric traceless). The $g_e$ are elements of the conformal group that serve as generalised fugacities, see below. Note that the summation also includes 
a sum over tensor structures which we neglected to write. After splitting off some kinematical prefactor $\Omega$, the conformal blocks $g^{\Gamma;\{\Delta_i\}}_{\{\Delta_e,\ell_e\}}$ are functions of a set of cross ratios $\zeta\in\mathcal{M}$ that depends on both $g$ and $N$, see eq.\ \eqref{eq::second_coset}. The blocks are new and the central target of our work. Let us note that the block expansion of correlators on the thermal manifold
$S^1 \times \mathbb{R}^{d-1}$ is not of the form \eqref{eq:correlatorgenusg}. In that case, the block expansion involves a new set of dynamical constants that are needed to determine the thermal one-point functions.\footnote{In principle, one-point functions on $S^1 \times \mathbb{R}^{d-1}$ are fully determined by CFT data on the sphere, but due to the complicated relation between the two, they are often considered as independent.}  
\smallskip

Our main result is that the integrable structure of conformal blocks on the sphere survives the passage to this entire family of manifolds. For every genus $g$, number $N$ of insertions and an OPE channel $\Gamma$, the corresponding conformal blocks are governed by a quantum Hitchin system on an auxiliary Riemann surface $\Sigma_{g,N}$ of genus $g$ with $N$ punctures, whose structure group is the complexified conformal group. More precisely, the Casimir differential operators that characterise the blocks arise as Hamiltonians of this Hitchin system in a limit in which $\Sigma_{g,N}$ degenerates maximally, i.e.\ it is pinched along a maximal system of curves until it falls apart into $2g-2+N$ three-punctured spheres. Such maximal degenerations are labelled by trivalent graphs with $g$ loops and $N$ legs, and the degeneration relevant for the OPE channel $\Gamma$ is the one labelled by $\Gamma$ itself. The same graph thus plays two roles: it prescribes how the $d$-dimensional manifold is glued together as well as how the auxiliary surface is taken apart. At genus zero, the Hitchin system on the $N$-punctured sphere is the Gaudin model, the maximal degenerations are the OPE limits mentioned above, and we recover the results of \cite{Buric:2021ywo}. At genus one, we obtain a degenerate elliptic Hitchin system which governs thermal conformal blocks on $S^1\times S^{d-1}$ in any OPE channel. Placing a conformal field theory at finite temperature therefore does not destroy the integrability of its conformal blocks. It merely replaces the rational Gaudin model by its elliptic cousin: integrability does not melt.
\smallskip

There are several routes to Hitchin systems. One that is particularly natural for readers with a background in conformal field theory passes through
two-dimensional Wess-Zumino-Novikov-Witten (WZNW) models on the auxiliary surface $\Sigma_{g,N}$. The relevant WZNW model is built on the complexification $G_\mathbb{C} = SO(d+2,\mathbb{C})$ of the $d$-dimensional conformal group. Its vertex operators are chosen such that the zero modes of the current algebra act on them in the same way as the global conformal generators act on the fields of the $d$-dimensional theory. One may then think of WZNW conformal blocks as affinisations of the global conformal blocks. In comparison with the latter, they depend on an additional choice, namely that of the auxiliary surface $\Sigma_{g,N}$ with its $3g-3+N$ complex moduli, including the positions of the punctures. On surfaces of genus $g > 0$, it is natural to consider twisted blocks, in which a holonomy of the current algebra is inserted along the b-cycles of $\Sigma_{g,N}$. These twisted blocks are controlled by the Knizhnik--Zamolodchikov-Bernard (KZB) connection, \cite{Bernard:1987df,Bernard:1988yv,Felder:1995iv,Ivanov:1994ab,Felder:1996rf}. As observed by Bernard, this connection acts not only on the moduli of $\Sigma_{g,N}$ but also on the twist parameters \cite{Bernard:1987df,Bernard:1988yv}. The twists, together with the variables on which the zero modes act at the punctures, will turn out to host the cross ratios of the correlation functions in the $d$-dimensional conformal field theory. In order to reach the conformal blocks of the latter, the dependence on the auxiliary surface must be eliminated. This is achieved in two steps. In the first, we send the level $k$ of the WZNW model to its critical value $k = -h^\vee$. In this limit, the derivatives with respect to the moduli of $\Sigma_{g,N}$ drop out of the KZB equations, the moduli freeze and become parameters of a family of commuting differential operators in the remaining variables, namely the quantum Hitchin Hamiltonians, \cite{Feigin:1994in,Teschner:2010je,Beilinson:1991}. In the second step, we send the frozen moduli to one of the zero-dimensional strata on the boundary of the Deligne-Mumford compactification $\overline{\mathcal{M}}_{g,N}$ of the moduli space of $\Sigma_{g,N}$, \cite{Deligne:1969}. These special points are precisely the maximal degenerations described above, are labelled by trivalent graphs, and may be thought of as certain scaling limits of the parameters of the integrable model. Combining the two steps, we obtain the Hitchin systems that describe the conformal blocks on a genus-$g$ manifold in a given OPE channel. While the procedure that we have described is somewhat elaborate, the resulting formulas relating Casimir operators and limits of Hitchin Hamiltonians are explicit and simple to state.
\medskip 

\paragraph{Summary of results.} Let us now outline the content of this paper in a bit more detail. In Section~\ref{S:Sewing Conformally Flat Manifolds}, we begin by recalling the Casimir equations for multipoint blocks on $S^d$ and for thermal $N$-point blocks on $S^1\times S^{d-1}$, which serve as familiar examples throughout. We then present the gluing prescription for our genus-$g$ manifolds and construct the space of cross ratios for $N$-point functions of scalar fields. The latter first appears as a coset that depends on the graph $\Gamma$, and we show that it can be reduced to a graph-independent coset $G\backslash\big(G^g \times (G/P_0)^N\big)$ which depends on $g$ and $N$ only. On this space, we give a general construction of Casimir differential operators, one set for each internal edge of $\Gamma$, and explain how the graph enters through a simple combinatorial rule. The well-known Casimir equations on $S^d$ and $S^1\times S^{d-1}$ are recovered as special cases, and the Casimir equations for the two channels of the genus-two partition function of \cite{Benjamin:2023qsc,Simmons-Duffin:2025qox} are worked out for $d=1$ in Appendix~\ref{A:Casimir equations for the sunrise and dumbbell blocks}.

Section \ref{S:WZNW Models and Critical Level Integrable Systems} introduces Hitchin integrable systems through their connection with the WZNW model, focusing on their Lax matrices and quadratic Hamiltonians. We begin with the familiar case of the WZNW model on the sphere, for which the associated Hitchin system is the Gaudin model, and then discuss the case of higher genus Riemann surfaces $\Sigma_{g,N}$. In Section \ref{S:Hitchin} we describe how these integrable models reduce under a maximal degeneration of the surface $\Sigma_{g,N}$ on which they are defined, and show that the Hamiltonians of the resulting limiting systems coincide with the Casimir differential operators constructed in Section~\ref{S:Sewing Conformally Flat Manifolds}. For general genus, the limit is taken in two stages: we first degenerate $\Sigma_{g,N}$ to a sphere with $N+2g$ punctures and then decompose the latter into three-punctured spheres according to the channel $\Gamma$. While we establish the correspondence explicitly for the quadratic Casimir operators, it is expected to extend to the higher order Casimir operators as well.
\medskip 

Hitchin systems provide a fairly universal map of finite-dimensional integrable systems, \cite{Hitchin:1987mz,Nekrasov:1995nq}. Many prominent examples find their place on this map, 
including Gaudin models, Calogero-Moser-Sutherland systems and their spinning generalisations, \cite{Levin:1997tb}. Our work identifies the precise locations on this map at which conformal blocks are found. This makes it possible to import results from the study of Hitchin systems into the theory of blocks, in particular concerning the new special functions that Hitchin systems characterise and the techniques that have been developed to construct them. One of the largest communities studying Hitchin systems is the one working on four-dimensional $\mathcal{N}=2$ supersymmetric gauge theories of class $\mathcal{S}$, \cite{Gaiotto:2009we,Donagi:1995cf}. Since the Coulomb branch of every class $\mathcal{S}$ theory is described by a Hitchin system on the surface on which the six-dimensional $(2,0)$ theory is compactified, the map of Hitchin systems we described above is also a map of class $\mathcal{S}$ theories. Consequently, conformal Casimir equations can be located within the study of Coulomb branches of class $\mathcal{S}$ theories, and the Hitchin Hamiltonians that govern conformal blocks become the quantised Coulomb branch observables of specific gauge theories. In Section~\ref{S:From Class S Theories to Conformal Blocks} we spell out the resulting dictionary in detail, focusing on $d=4$ where the complexified conformal algebra $\mathfrak{so}(6,\mathbb{C})\cong\mathfrak{sl}(4,\mathbb{C})$ singles out the six-dimensional theory of type $A_3$. It turns out that conformal blocks that do not involve a choice of tensor structures at the vertices of the OPE diagram, such as the blocks of scalar four-point functions on $S^d$, are associated with Lagrangian theories. For these, the conformal blocks can be obtained directly from Nekrasov's partition function, \cite{Nekrasov:2002qd}, in the presence of a full surface operator, taken in the Nekrasov--Shatashvili limit, \cite{Nekrasov:2009rc,Alday:2010vg,Kanno:2011fw,Frenkel:2015rda}. Blocks with non-trivial tensor structures, on the other hand, such as thermal blocks with one or more insertions in $d\geq 3$, correspond to non-Lagrangian theories. In $d=4$, for instance, every vertex with a single scalar and two generic legs is realised by the rank-one $E_7$ theory of Minahan and Nemeschansky \cite{Minahan:1996cj}. The partition functions of such theories are accessible through the refined topological vertex \cite{Iqbal:2007ii,Hollands:2011zc,Bao:2013pwa,Mitev:2014isa,Coman:2019eex}, which suggests a route to the corresponding conformal blocks. We return to this possibility, along with several other directions for further research, in the concluding Section~\ref{S:Summary and Perspectives}.  

\paragraph{Conventions.} Throughout this paper, $G$ denotes the conformal group and $\mathfrak{g}=\mathfrak{so}(d+1,1)$ its Lie algebra. Whenever we work with a Cartan-Weyl basis, and in our discussion of WZNW models in Section~\ref{S:WZNW Models and Critical Level Integrable Systems}, both are tacitly replaced by their complexifications $SO(d+2,\mathbb{C})$ and $\mathfrak{so}(d+2,\mathbb{C})$. We fix a basis $t_A$, $A=1,\dots,\dim G$, of $\mathfrak{g}$ and normalise the invariant bilinear form $\kappa$ through the trace in the $(d+2)$-dimensional vector representation,
\begin{equation}\label{eq::conventions_basis}
[t_A,t_B]\;=\;i f_{AB}{}^C\,t_C\ ,\qquad \kappa_{AB}\;=\;\kappa(t_A,t_B)\;=\;\frac12\,\tr_{d+2}\big(t_At_B\big)\ .
\end{equation}
Indices are raised with the inverse $\kappa^{AB}$, e.g.\ $t^A=\kappa^{AB}t_B$, and $\kappa_{(p)}^{A_1\cdots A_p}$ denotes the symmetric invariant tensor that defines the Casimir element of degree $p$, with $\kappa_{(2)}^{AB}=\kappa^{AB}$. The form $\kappa$ in \eqref{eq::conventions_basis} is the Killing form divided by $2d$. By a slight abuse of language, we shall nonetheless refer to it in the following as the Killing form.
With this normalisation, the quadratic Casimir element \(C_{(2)}=t^At_A\) takes the value
\begin{equation}
  C_{(2)}(\Delta,\ell)=\Delta(\Delta-d)+\ell(\ell+d-2)  \,,
\end{equation}
in a conformal representation of scaling dimension $\Delta$ and symmetric traceless spin $\ell$.

In a Cartan-Weyl basis, consisting of Cartan generators $H_a$, $a=1,\dots,r$, where $r$ is the rank of $\mathfrak{g}$, and of root vectors $e_\alpha$ labelled by the roots $\alpha\in R$, we use
\begin{equation}\label{eq::CW_conventions}
\begin{gathered}
[H_a,e_\alpha]\;=\;\alpha_a\,e_\alpha\ ,\qquad [e_\alpha,e_{-\alpha}]\;=\;\alpha\cdot H\,,\\[1ex]
\kappa(H_a,H_b)\;=\;\delta_{ab}\ ,\qquad \kappa(e_\alpha,e_{-\alpha})\;=\;1\,,
\end{gathered}
\end{equation}
all other components of $\kappa$ being zero.

\section{Casimir Operators on Conformal Manifolds}
\label{S:Sewing Conformally Flat Manifolds}

In this section, we consider correlation functions of $N$ local fields on a large class of conformally flat manifolds. These manifolds are designed such that correlators are fully determined by the dynamical data of the CFT on $S^d$, or equivalently on a cylinder $\mathbb{R}\times S^{d-1}$, which is conformally equivalent to $S^d$ with two points removed. Given the number $N$ of insertion points, there is one such manifold for every non-negative integer $g$, which may be sewn from $2g+N-2$ three-holed $d$-spheres and $N$ $d$-dimensional balls with a puncture in the centre. These pieces can be glued together in many different ways, one for every connected trivalent graph with $2g+N-2$ vertices and $N$ external edges. All of these gluings produce the same family of manifolds, but each of them singles out an OPE channel in which correlation functions may be evaluated, namely the one whose OPE diagram is the graph that encodes the gluing. The precise construction of these manifolds is the main topic of Subsection~\ref{SS:sewing}. In a given OPE channel, the correlation functions may be expanded in terms of conformal blocks. The latter are characterised by a set of Casimir differential equations, supplemented by vertex differential equations whenever the vertices of the OPE diagram carry tensor structures, together with appropriate boundary conditions. The general construction of the Casimir operators is the main goal of the third subsection. In the first subsection, we shall briefly review the standard constructions of Casimir operators for $N$-point functions of scalar fields on $S^d$ and in the thermal geometry  $S^1 \times S^{d-1}$. These geometries are in fact particular cases of our family of manifolds when $g=0$ or 1, respectively. This will later serve as a familiar background to illustrate our general, and at times somewhat abstract, discussion of the higher genus setup.  

\subsection{A brief review of Casimir operators}

There are two important setups in which conformal blocks have already been studied very extensively. Starting from the most well-known example of scalar four-point functions on $S^d$, for which the relevant Casimir equations were written down and studied in the work of Dolan and Osborn \cite{Dolan:2003hv,Dolan:2011dv}, many extensions were considered. These include blocks for spinning four-point functions, \cite{Costa:2011dw,CastedoEcheverri:2015mkz,CastedoEcheverri:2016dfa,Costa:2016hju,Costa:2016xah,Schomerus:2016epl,Schomerus:2017eny,Karateev:2017jgd,Erramilli:2020rlr,Buric:2022ucg}, the case of $N > 4$ field insertions, \cite{Rosenhaus:2018zqn,Buric:2020dyz,Antunes:2021kmm,Poland:2021xjs,Buric:2021ywo,Buric:2021ttm,Buric:2021kgy,Fortin:2020zxw,Fortin:2022grf,Kaviraj:2022wbw,Poland:2023vpn,Fortin:2023xqq}, and $N$-point correlators in the thermal geometry $S^1 \times S^{d-1}$, \cite{Gobeil:2018fzy,Buric:2024kxo,Buric:2025uqt,Alkalaev:2022kal,Alkalaev:2023evp,Alkalaev:2024jxh,Ammon:2025cdz,Alkalaev:2026sha}. In all these cases, Casimir differential equations have been employed as one powerful tool to approach the relevant conformal blocks (alongside other approaches). Here we shall focus on the case of scalar external fields for pedagogical reasons. The extension to spinning fields is, in principle, straightforward. We will comment on the required adjustments from time to time. In the first subsection, we shall briefly recall the construction of Casimir operators for scalar $N$-point functions on the sphere $S^d$, the case that we shall from now on refer to as ``genus zero''. The second subsection is then devoted to the thermal geometry. Since this is the main example that motivated this work, we shall provide a lightning review of the construction of the quadratic Casimir operators for thermal $N$-point functions following \cite{Gobeil:2018fzy,Alkalaev:2022kal,Buric:2024kxo}.

\subsubsection{Casimir operators at genus zero}
\label{Ss::Casimir_operators_genus_0}

The genus zero case is the ordinary case of CFT on the sphere $S^d$. An extensive discussion describing the construction 
of Casimir equations (and also the additional vertex operators) for conformal blocks on this manifold can be 
found in \cite{Buric:2021ywo}. Here we give only a minimal summary.
\smallskip 

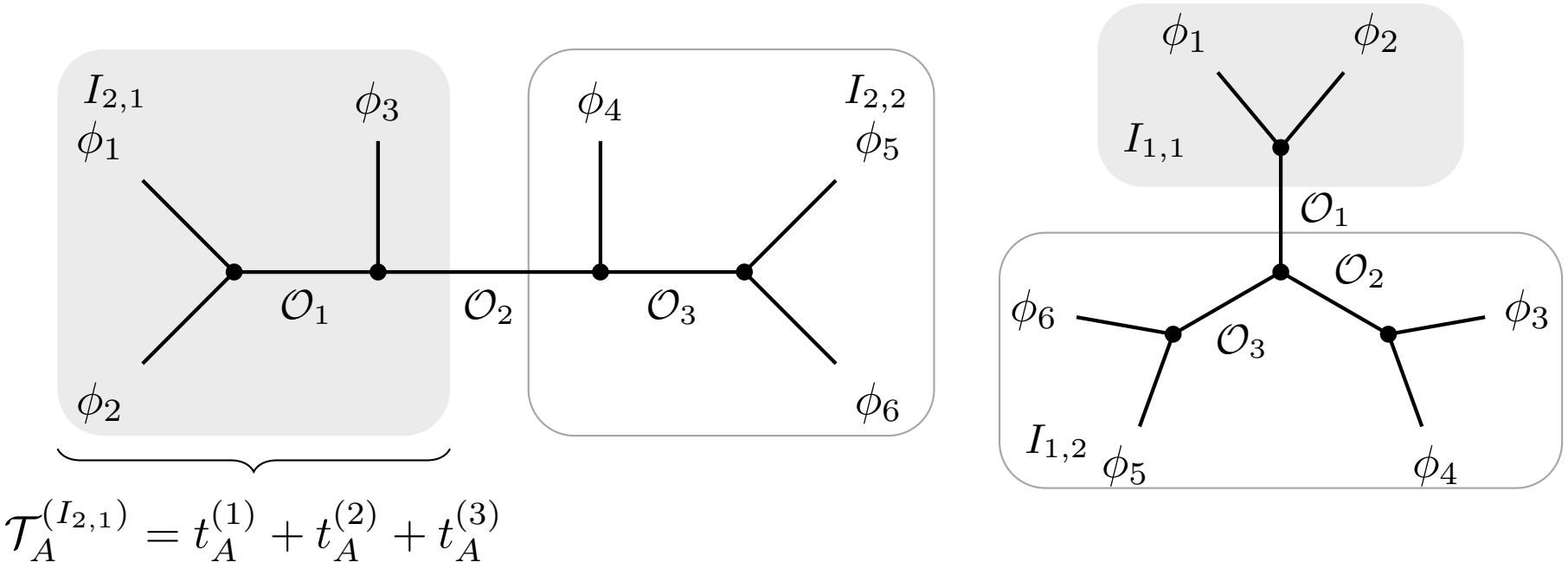
\begin{figure}[ht]
\centering
\begin{tikzpicture}[
    line width=0.8pt,
    vtx/.style={circle, fill, inner sep=1.3pt},
    ext/.style={font=\small},
    op/.style={font=\footnotesize},
    lab/.style={font=\footnotesize},
    shaded/.style={fill=black!8, rounded corners=10pt},
    outlined/.style={draw=black!35, thin, rounded corners=10pt}
]

\begin{scope}
  \coordinate (v1) at (0,0);
  \coordinate (v2) at (1.1,0);
  \coordinate (v3) at (2.8,0);
  \coordinate (v4) at (3.9,0);
  \coordinate (m)  at ($(v2)!0.5!(v3)$);
  \fill[shaded]  (-1.35,-1.25) rectangle ($(m)+(-0.3,1.7)$);
  \draw[outlined] ($(m)+(0.3,-1.25)$) rectangle (5.35,1.7);
  \node[lab, anchor=north west] at (-1.3,1.65) {$I_{2,1}$};
  \node[lab, anchor=north east] at (5.3,1.65)  {$I_{2,2}$};
  \draw (v1) -- node[op, below] {$\mathcal{O}_1$} (v2)
             -- (v3)
             -- node[op, below] {$\mathcal{O}_3$} (v4);
  \node[op, below] at (m) {$\mathcal{O}_2$};
  \draw (v1) -- (-0.7, 0.7)  node[ext, above left]  {$\phi_1$};
  \draw (v1) -- (-0.7,-0.7)  node[ext, below left]  {$\phi_2$};
  \draw (v2) -- (1.1, 1.0)   node[ext, above]       {$\phi_3$};
  \draw (v3) -- (2.8, 1.0)   node[ext, above]       {$\phi_4$};
  \draw (v4) -- (4.6, 0.7)   node[ext, above right] {$\phi_5$};
  \draw (v4) -- (4.6,-0.7)   node[ext, below right] {$\phi_6$};
  \foreach \v in {v1,v2,v3,v4} \node[vtx] at (\v) {};
  \draw[decorate, decoration={brace, mirror, amplitude=5pt}, thin]
        (-1.35,-1.35) -- ($(m)+(-0.3,-1.35)$)
        node[midway, below=7pt, font=\small]
        {$\mathcal{T}^{(I_{2,1})}_A = t^{(1)}_A + t^{(2)}_A + t^{(3)}_A$};
\end{scope}

\begin{scope}[xshift=8cm]
  \coordinate (c) at (0,0);
  \coordinate (a) at (90:0.95);
  \coordinate (b) at (330:0.95);
  \coordinate (d) at (210:0.95);
  \fill[shaded]   (-1.4,0.65) rectangle (1.4,2.05);
  \draw[outlined] (-2.15,-1.65) rectangle (2.15,0.3);
  \node[lab, anchor=south west] at (-1.35,0.7)  {$I_{1,1}$};
  \node[lab, anchor=south west] at (-2.1,-1.6)  {$I_{1,2}$};
  \draw (c) -- (a);
  \node[op, right] at ($(c)!0.5!(a)$) {$\mathcal{O}_1$};
  \draw (c) -- node[op, pos=0.55, anchor=240] {$\mathcal{O}_2$} (b);
  \draw (c) -- node[op, pos=0.55, anchor=120] {$\mathcal{O}_3$} (d);
  \foreach \w/\ang/\i/\j in {a/90/1/2, b/330/3/4, d/210/5/6}{
    \draw (\w) -- ($(\w)+(\ang+40:0.75)$) node[ext, anchor=\ang+220] {$\phi_{\i}$};
    \draw (\w) -- ($(\w)+(\ang-40:0.75)$) node[ext, anchor=\ang+140] {$\phi_{\j}$};
    \node[vtx] at (\w) {};
  }
  \node[vtx] at (c) {};
\end{scope}
\end{tikzpicture}
\caption{Comb (left) and snowflake (right) channels for a six-point block, each cut along one internal line. Cutting $\mathcal{O}_2$ in the comb channel separates $I_{2,1}=\{1,2,3\}$ from $I_{2,2}=\{4,5,6\}$. Cutting $\mathcal{O}_1$ in the snowflake channel instead separates $I_{1,1}=\{1,2\}$ from $I_{1,2}=\{3,4,5,6\}$.}
\label{fig:6pt_channels}
\end{figure}

Conformal $N$-point blocks are associated to OPE diagrams, i.e. to planar tree diagrams with enumerated (external) legs. The legs correspond to the fields $\phi_i,\,i=1\dots N$ in the correlation function. The internal edges are associated instead with the operators that are exchanged in the OPE expansions. We enumerate internal lines by Latin indices $n=1,\dots,N-3$. Cutting any internal line separates the diagram into two disconnected pieces, and so to each internal line $n$ is associated a partition of the external fields into two disjoint sets $I_{n,1},I_{n,2}$. For example, see Figure~\ref{fig:6pt_channels} for the two possible OPE diagrams (up to permutations of external fields) corresponding to a six-point function.
\smallskip

Given any subset $I$ of fields, we may consider the differential operator
\begin{equation}\label{eq::genus_0_generators}
    \mathcal{T}_A^{(I)}=\sum_{i\in I} t_A^{(i)}\,,
\end{equation}
where $t_A^{(i)}$ describes the action of the conformal generator $t_A$ on the external field $\phi_i$. It is then immediate to construct the Casimir differential operators that measure quantum numbers of the exchanged fields in an OPE channel. They are given by
\begin{equation}\label{eq::genus_0_Casimirs}
    C_{(p)}^n=\kappa_{(p)}^{A_1\dots A_p}\mathcal{T}_{A_1}^{(I_{n,1})}\cdots\mathcal{T}_{A_p}^{(I_{n,1})}\,,
\end{equation}
where $\kappa_{(p)}$ is a conformally invariant tensor of degree $p$. Given a channel, i.e. a choice of an OPE diagram, conformal blocks are simultaneous eigenfunctions of Casimir operators corresponding to each internal edge. Explicit expressions for the Casimir operators as differential operators of order $p$ in the cross ratios can be found in \cite{Buric:2021ywo}.
For us, the abstract formula \eqref{eq::genus_0_Casimirs} will suffice. Let us just stress that as we have written these operators here, they act as $p^\textrm{th}$-order differential operators in position space coordinates $x_i, i \in I$ of a subset of the primary fields. Conformal Ward identities ensure that these operators descend to the space of cross ratios, i.e. to the space that is parametrised by $G$-invariant combinations of the insertion points.  

\subsubsection{Casimir operators at genus one}
\label{Subs::genus_1_manifolds}

Let us consider now the genus one manifold, which corresponds to the thermal geometry $S^1\times S^{d-1}$ (possibly with field insertions). We are interested in describing the quadratic Casimir equations for conformal blocks on this manifold, in the different OPE channels.
\medskip

\begin{figure}[ht]
\centering
\begin{tikzpicture}[
    line width=0.8pt,
    vtx/.style={circle, fill, inner sep=1.3pt},
    ext/.style={font=\small},
    op/.style={font=\footnotesize}
]

\begin{scope}
  \def\R{0.9}
  \draw (0,0) circle (\R);
  \foreach \ang/\i in {90/1, 210/2, 330/3}{
    \draw (\ang:\R) -- (\ang:\R+0.75) node[ext, anchor=\ang+180] {$\phi_{\i}$};
    \node[vtx] at (\ang:\R) {};
  }
  \node[op] at (150:\R-0.3) {$\mathcal{O}_1$};
  \node[op] at (30:\R-0.3)  {$\mathcal{O}_3$};
  \node[op] at (270:\R-0.3) {$\mathcal{O}_2$};
\end{scope}

\begin{scope}[xshift=4.2cm, yshift=0.4cm]
  \def\R{0.8}
  \coordinate (p) at (0,-\R-0.9);
  \draw (0,0) circle (\R);
  \draw (90:\R) -- (90:\R+0.75) node[ext, anchor=270] {$\phi_1$};
  \draw (270:\R) -- node[op, right, pos=0.3] {$\mathcal{O}_3$} (p);
  \draw (p) -- ++(215:0.85) node[ext, anchor=35]  {$\phi_2$};
  \draw (p) -- ++(325:0.85) node[ext, anchor=145] {$\phi_3$};
  \foreach \v in {(90:\R),(270:\R),(p)} \node[vtx] at \v {};
  \node[op] at (180:\R-0.3) {$\mathcal{O}_1$};
  \node[op] at (0:\R-0.3)   {$\mathcal{O}_2$};
\end{scope}

\begin{scope}[xshift=8.4cm, yshift=1.0cm]
  \def\R{0.7}
  \coordinate (q1) at (0,-\R-0.8);
  \coordinate (q2) at (0,-\R-1.6);
  \draw (0,0) circle (\R);
  \node[op] at (0,0) {$\mathcal{O}_1$};
  \draw (270:\R) -- node[op, right, pos=0.35] {$\mathcal{O}_2$} (q1)
                 -- node[op, left] {$\mathcal{O}_3$} (q2);
  \draw (q1) -- ++(-35:0.85) node[ext, anchor=180] {$\phi_1$};
  \draw (q2) -- ++(215:0.85) node[ext, anchor=35]  {$\phi_2$};
  \draw (q2) -- ++(325:0.85) node[ext, anchor=145] {$\phi_3$};
  \foreach \v in {(270:\R),(q1),(q2)} \node[vtx] at \v {};
\end{scope}
\end{tikzpicture}
\caption{Thermal OPE channels for $N=3$, with the necklace diagram on the left. The other two diagrams have two- and one-point necklace subdiagrams, and non-trivial pendants attached to them.}
\label{fig:thermal_channels}
\end{figure}
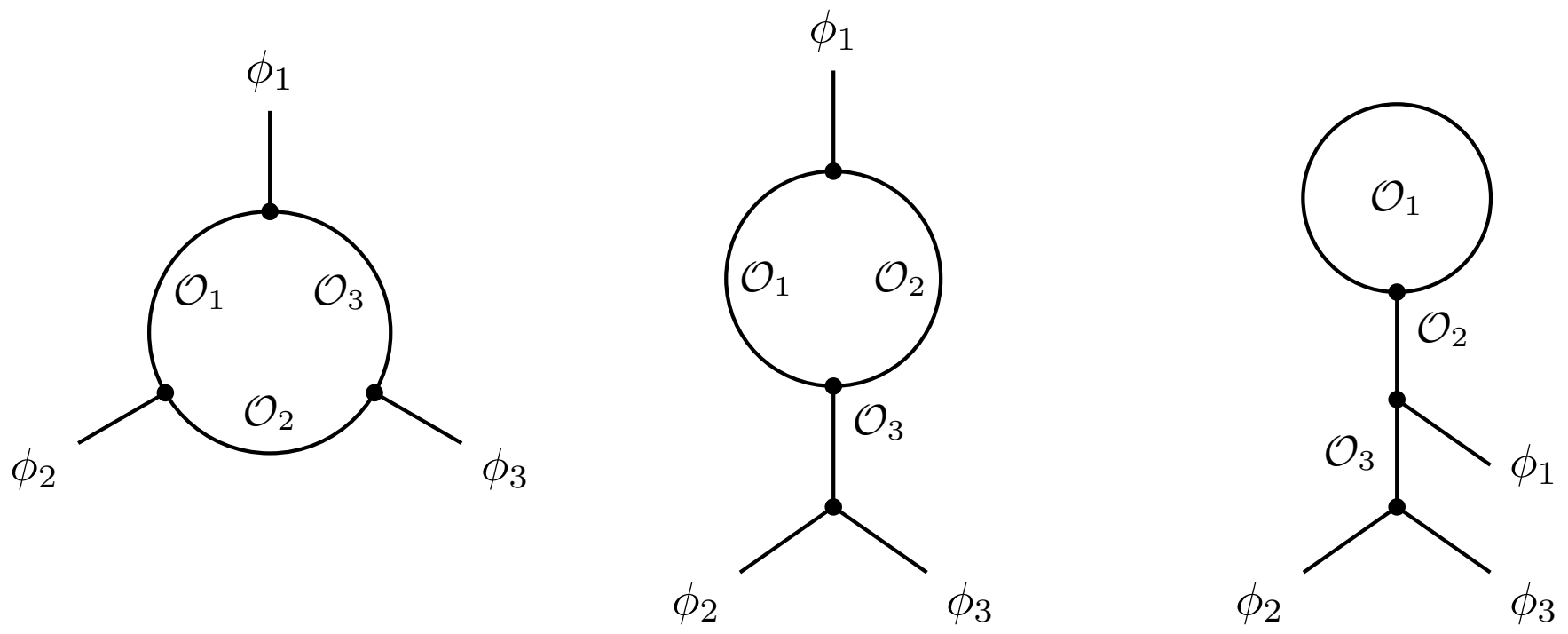

The classification of all possible types of thermal OPE channels has already been described in \cite{Alkalaev:2022kal} in the context of $2d$ CFT. This result remains unchanged in higher dimensions. The key observation is that, for an $N$-point correlation function, any OPE channel can be divided into a core formed by a $p$-point necklace diagram, and then possibly a number of plane OPE diagrams attached to its external legs, which we refer to as ``pendants''. For example, the three possible channels for $N=3$ are shown in Figure~\ref{fig:thermal_channels}. The quadratic Casimir equations associated to thermal OPE diagrams split into a set of usual plane Casimir equations for the exchanged operators in the pendants and a set of necklace Casimir equations for the operators propagating in the necklace. The necklace Casimir equations are derived by considering the insertion of the conformal generators in different positions inside the thermal trace.
\smallskip

Let $H_a$ and $e_\alpha$ denote the Cartan generators and root vectors of the (complexified) conformal algebra, respectively, normalised as in equation \eqref{eq::CW_conventions}. We choose the Cartan subalgebra such that $H_1=D$ generates dilations, while $H_2,\dots,H_r$ generate rotations in $r-1$ mutually orthogonal planes of $\mathbb{R}^d$. We consider an unnormalised thermal correlation function,\footnote{For correlators on $S^1\times S^{d-1}$, we follow the usual practice and consider traces with insertions of (exponentials of) Cartan generators. Insertions of more general group elements can be reduced to these using cyclicity of the trace, see comments in Section \ref{Ss::Back to thermal Casimir equations} and also \cite{Buric:2024kxo}.}
\begin{equation}\label{eq::thermal_correlator}
G_N(x_i,\mu)\equiv\tr_\mathcal{H}\left(\phi_1(x_1)\phi_2(x_2) \dots \phi_N(x_N) \, e^{\mu\cdot H}\right)\,,
\end{equation}
where $\mathcal{H}$ is the space of states of the theory on $S^{d-1}$, and $\phi_i(x_i)$ are the usual primary fields on $\mathbb{R}^d$. Here the thermal manifold $S^1\times S^{d-1}$ is realised as the quotient of $\mathbb{R}^d\setminus\{0\}$ by the cyclic group generated by $e^{\mu\cdot H}$, a dilation combined with a rotation, with $\mu_1=-\beta$, where $\beta$ is the inverse temperature. The plane without the origin is thus a cover of the thermal manifold, and the trace \eqref{eq::thermal_correlator} converges if all insertion points lie in a single fundamental domain, i.e. on one sheet of the cover, and are radially ordered,
\begin{equation}\label{eq::radial_ordering}
|x_1|\;>\;|x_2|\;>\;\dots\;>\;|x_N|\;>\;e^{-\beta}\,|x_1|\ .
\end{equation}
The order of the fields in the trace also fixes our labelling of external fields in the OPE channels, which must respect the same ordering (see Figure~\ref{fig:thermal_channels} to build intuition). With these conventions, we can write the insertion of a conformal generator $t_A$ as a differential operator acting on $G_N$,
\begin{equation}
\tr_{\mathcal{H}}\left(\phi_1 \dots \phi_m t_A \phi_{m+1} \dots \phi_N \,e^{\mu\cdot H} \right) \equiv \mathcal{T}_A^{(1\dots m|m+1\dots N)} G_N(x,\mu)\ .
\end{equation}
The action of the generators is obtained by moving the insertion through the trace. We illustrate this on the example of a root vector $e_\alpha$. Commuting $e_\alpha$ past $\phi_i$ produces the generator $e^{(i)}_\alpha$, while commuting past $e^{\mu\cdot H}$ gives the prefactor $e^{-\alpha\cdot\mu}$. After moving $e_\alpha$ all the way to the right, we use the cyclicity of the trace to place it all the way to the left. Finally, $e_\alpha$ is moved past $\phi_1,\dots,\phi_m$ to its original position,
\begin{equation}\label{commuting-inside-trace}
    \begin{split}
       \tr_{\mathcal{H}}&\left(\phi_1\dots\phi_m e_\alpha \phi_{m+1}\dots \phi_N \,e^{\mu\cdot H}\right)\\
        &=\left(\sum_{i=m+1}^N e_\alpha^{(i)}\right) G_N(x, \mu) + \tr_{\mathcal{H}}\left(\phi_1\dots\phi_N e_\alpha\,e^{\mu\cdot H}\right)\\
        &=\left(\sum_{i=m+1}^N e_\alpha^{(i)}\right) G_N(x, \mu) + e^{-\alpha\cdot\mu}\tr_{\mathcal{H}}\left(\phi_1\dots\phi_N \,e^{\mu\cdot H}e_\alpha\right)\\
        &=
        \left(\sum_{i=m+1}^{N}e_{\alpha}^{(i)}\right) G_N(x, \mu) + e^{-\alpha\cdot\mu}\Bigg[\left(\sum_{i=1}^{m}e_{\alpha}^{(i)}\right) G_N(x, \mu)\\
        &\qquad\qquad+\tr_{\mathcal{H}}\left(\phi_1\dots\phi_m e_\alpha \phi_{m+1}\dots \phi_N \,e^{\mu\cdot H}\right)\Bigg]\,.
    \end{split}
\end{equation}
The original insertion appears on both sides of this equation, and solving for it produces the denominator $1-e^{-\alpha\cdot\mu}$. The Cartan generators $H_a$ instead commute with the twist, so they do not need to go around the loop: inserting $H_a$ just before the twist simply gives $\partial_{\mu_a}G_N$, and only the fields $\phi_{m+1},\dots,\phi_N$ contribute. Altogether, in the Cartan-Weyl basis we have
\begin{equation}\label{eq::thermal_generators_action}
\begin{split}
 \mathcal{T}_a^{(1\dots m|m+1\dots N)}
        &= \partial_{\mu_a} + \sum_{i=m+1}^N H^{(i)}_a\,,\\[1ex]
        \mathcal{T}_\alpha^{(1\dots m|m+1\dots N)}
       &= \frac{e^{-\alpha\cdot\mu}\sum_{i=1}^m e_{\alpha}^{(i)}+\sum_{i=m+1}^N
       e_{\alpha}^{(i)}}{1-e^{-\alpha\cdot\mu}} \ .
\end{split}
\end{equation}
Introducing the notation for the action of the quadratic Casimir
\begin{equation}
\tr_{\mathcal{H}}\left(\phi_1\dots\phi_m C_{(2)} \phi_{m+1}\dots \phi_N \,e^{\mu\cdot H}\right)= C_{(2)}^{(1\dots m|m+1\dots N)} G_N(x,\mu)\,,
\end{equation}
we can write
\begin{equation} \label{eq::D2_explicit}
    \delta(\mu)C_{(2)}^{(1\dots m|m+1\dots N)}\delta^{-1}(\mu)=\kappa_{(2)}^{AB}\mathcal{T}_A^{(1\dots m|m+1\dots N)}\mathcal{T}_B^{(1\dots m|m+1\dots N)}+K_G\,,
\end{equation}
with $K_G=-[d(d+1)(d+2)]/24$ a constant term. In the last line, in order to obtain this simple form, we have conjugated the Casimir by the factor
\begin{equation} \label{eq::weyl_denominator}
    \delta(\mu)=\prod_{\alpha\in R^+}\sinh{\frac{\alpha\cdot\mu}{2}}\,,
\end{equation}
where the product runs over the positive roots $\alpha\in R^+$ of the conformal algebra. The differential operators $\mathcal{T}$ that appear in the expression for the second order Casimir operators were introduced in eq.\ \eqref{eq::thermal_generators_action}. Similar formulas can be derived for higher order Casimirs, but we will not address these here, see the end of Section~\ref{Ss::Casimirs_reduction_to_coset}. Together with the previous subsection which applies to pendants, the preceding analysis allows to derive Casimir operators for all OPE diagrams at genus one. As in the case 
of genus zero, it is not difficult to find more explicit formulas for these differential operators, 
at least in principle. Once again, they are initially expressed as differential operators that 
act on position variables $x_i$ and fugacities $e^{\mu_i}$. Ward identities allow us then to reduce them to cross ratios. Explicit formulas for $N=1$ can be found e.g.
in \cite{Gobeil:2018fzy,Buric:2024kxo}. Since the number of cross ratios is given by $dN$,
these operators quickly become rather complicated as one increases the number $N$ of scalar field insertions or the dimension $d$ of the underlying space. Fortunately, the rather abstract expressions we have given here suffice for our purposes.

\paragraph{Example.} 
Let us consider a three-point function and the Casimir operator \eqref{eq::D2_explicit} with $m=3$, i.e.\ with the generators inserted between $\phi_3$ and the density matrix $e^{\mu\cdot H}$, so that all three fields stand to its left in the trace. It measures the operator that propagates in the trace of the thermal correlator. In Figure \ref{fig:thermal_channels}, this is the exchanged operator $\mathcal{O}_3$ in the first channel, $\mathcal{O}_2$ in the second and $\mathcal{O}_1$ in the last one.
Equation \eqref{eq::thermal_generators_action} with $m=3$ gives
\begin{equation}
    \mathcal{T}_a^{(123|)}=\partial_{\mu_a}\,,\qquad
    \mathcal{T}_\alpha^{(123|)}=\frac{e^{-\alpha\cdot\mu}}{1-e^{-\alpha\cdot\mu}}\left(e_\alpha^{(1)}+e_\alpha^{(2)}+e_\alpha^{(3)}\right),
\end{equation}
so that the conjugated Casimir reads
\begin{align}
    \delta(\mu)\,C_{(2)}^{(123|)}\,\delta^{-1}(\mu)& = \sum_{a=1}^r\partial_{\mu_a}^2
    -\sum_{\alpha\in R}\frac{\left(e_\alpha^{(1)}+e_\alpha^{(2)}+e_\alpha^{(3)}\right)\left(e_{-\alpha}^{(1)}+e_{-\alpha}^{(2)}+e_{-\alpha}^{(3)}\right)}{4\sinh^2\frac{\alpha\cdot\mu}{2}} \nonumber \\[2mm]
    & \hspace{6cm} -\frac{d(d+1)(d+2)}{24}\,,
\end{align}
where $r$ is the rank of the conformal algebra. Undoing the conjugation, we obtain
\begin{align}\label{eq::necklace_3pt_casimir_unconj}
    C_{(2)}^{(123|)}& = \sum_{a=1}^r\partial_{\mu_a}^2
    +\frac12\sum_{\alpha\in R}\coth\frac{\alpha\cdot\mu}{2}\;\alpha\cdot\partial_\mu \nonumber \\[2mm]
    &\qquad -\sum_{\alpha\in R}\frac{\left(e_\alpha^{(1)}+e_\alpha^{(2)}+e_\alpha^{(3)}\right)\left(e_{-\alpha}^{(1)}+e_{-\alpha}^{(2)}+e_{-\alpha}^{(3)}\right)}{4\sinh^2\frac{\alpha\cdot\mu}{2}}\,,
\end{align}
which coincides with eq.~(2.34) of \cite{Buric:2024kxo}. The remaining Casimir operators are obtained in the same way. In the necklace channel, those of $\mathcal{O}_1$ and $\mathcal{O}_2$ follow from eq.~\eqref{eq::D2_explicit} with $m=1$ and $m=2$, respectively. In the second channel, the Casimir of $\mathcal{O}_1$ follows from eq.~\eqref{eq::D2_explicit} with $m=1$, while $\mathcal{O}_3$ belongs to the pendant and is measured by the plane Casimir \eqref{eq::genus_0_Casimirs} built from $t^{(2)}_A+t^{(3)}_A$. In the last channel, both $\mathcal{O}_2$ and $\mathcal{O}_3$ belong to the pendant, and are measured by the plane Casimirs built from $t^{(1)}_A+t^{(2)}_A+t^{(3)}_A$ and $t^{(2)}_A+t^{(3)}_A$, respectively.

\subsection{Conformally flat manifolds from sewing}
\label{SS:sewing}

In the last subsection, we have seen the two most well-known examples of conformally flat manifolds and we discussed the associated Casimir differential operators. As we have commented above, after using conformal Ward identities, these operators descend to the space of cross ratios. Our goal in this subsection is to extend the construction of conformally flat manifolds and to discuss the relevant spaces of cross ratios. To this end, we follow the idea that was first proposed in \cite{Benjamin:2023qsc} to construct ``genus-two'' manifolds without punctures. Here we shall glue genus-$g$ manifolds for arbitrary $g \geq 0$ with $N\geq 0$ punctures. While the manifolds and their moduli spaces (of conformal structures) only depend on these two integers, their construction uses the choice of a trivalent graph $\Gamma$. This generalises the notion of an OPE channel. We shall first describe the construction of the relevant manifolds and their moduli spaces for a given graph $\Gamma$ in the first subsection before reducing to a graph-independent description of the moduli spaces in the second. 

\subsubsection{The sewing construction and moduli spaces}
\label{Ss::Sewing construction and moduli spaces}

The combinatorial input for our construction of conformally flat manifolds is a connected trivalent graph $\Gamma$ with $N$ external edges, or legs, and $g$ independent loops. We write $V(\Gamma)$ for its set of vertices, $E(\Gamma)$ for its set of internal edges and $F(\Gamma)$ for its set of legs, and we abbreviate the cardinalities as $V$, $E$ and $N$. Trivalence means that every vertex is met by exactly three edges. This counting includes the external edges (legs). Note that the three numbers are related by
\begin{equation}\label{eq::graph_counting}
V\;=\;2g-2+N\ ,\qquad E\;=\;3g-3+N\ ,\qquad E-V+1\;=\;g\ .
\end{equation}
Throughout, we orient every internal edge $e$ once and for all and denote by $t(e)$ and $h(e)$ the vertices at its tail and its head; a self-loop is allowed, in which case $t(e)=h(e)$. For a leg $\phi$ we write $v(\phi)$ for the unique vertex it meets, see Figure \ref{fig:graph_language} for an example. The relations \eqref{eq::graph_counting} require $2g-2+N>0$, which excludes only the cases $g=0, N<3$ and $(g,N)=(1,0)$; the second of these is the genus one case with no insertions and is treated below as a degenerate limit of the general prescription. Examples of graphs that we have in mind include the genus zero and genus one cases of Figures~\ref{fig:6pt_channels} and~\ref{fig:thermal_channels}, as well as higher genus ones. A genus two example that we shall use repeatedly is the \emph{dumbbell graph with one leg}, shown at the bottom of Figure~\ref{fig:graph_language}: two self-loops $e_1$ and $e_2$ at the vertices $v_1$ and $v_2$ are joined by the edges $e_3$ and $e_4$ through a third vertex $v_3$, which carries the leg.
From the point of view of conformal field theory, each external edge corresponds to a field of an $N$-point correlation function and each vertex signifies taking an OPE. 
\smallskip

\begin{figure}[ht]
\centering
\begin{tikzpicture}[
    line width=0.8pt,
    vtx/.style={circle, fill, inner sep=1.3pt},
    pt/.style={circle, draw, fill=white, inner sep=1.2pt, line width=0.7pt},
    ext/.style={font=\small},
    lab/.style={font=\footnotesize},
    stub/.style={black!35},
    mid/.style={postaction={decorate}, decoration={markings,
        mark=at position 0.55 with {\arrow{Stealth[length=5pt]}}}}
]

\begin{scope}
  \coordinate (t) at (-0.8,0); \coordinate (h) at (0.8,0);
  \draw[stub] (t) -- ++(140:0.5) (t) -- ++(220:0.5);
  \draw[stub] (h) -- ++(40:0.5)  (h) -- ++(-40:0.5);
  \draw[mid] (t) -- node[ext, above=1pt] {$e$} (h);
  \node[vtx] at (t) {}; \node[vtx] at (h) {};
  \node[lab, below=5pt] at (t) {$t(e)$};
  \node[lab, below=5pt] at (h) {$h(e)$};
\end{scope}

\begin{scope}[xshift=3.6cm, yshift=-0.25cm]
  \coordinate (v) at (0,0);
  \draw[stub] (v) -- ++(0,-0.5);
  \draw[mid] (v) arc[start angle=270, end angle=-90, radius=0.45];
  \node[ext] at (0,0.45) {$e$};
  \node[vtx] at (v) {};
  \node[lab, anchor=north west] at (0.12,-0.08) {$t(e)=h(e)$};
\end{scope}

\begin{scope}[xshift=7.2cm]
  \coordinate (v) at (0,0);
  \draw[stub] (v) -- ++(140:0.5) (v) -- ++(220:0.5);
  \draw (v) -- (1,0) coordinate (a);
  \node[vtx] at (v) {}; \node[pt] at (a) {};
  \node[ext, right=2pt] at (a) {$\phi$};
  \node[lab, below=5pt] at (v) {$v(\phi)$};
\end{scope}

\begin{scope}[xshift=1.8cm, yshift=-2.4cm]
  \coordinate (v1) at (0,0); \coordinate (v3) at (1.9,0); \coordinate (v2) at (3.8,0);
  \draw[mid] (v1) arc[start angle=0, end angle=360, radius=0.6];
  \node[ext] at (-0.6,0) {$e_1$};
  \draw[mid] (v1) -- node[ext, above=1pt] {$e_3$} (v3);
  \draw[mid] (v3) -- node[ext, above=1pt] {$e_4$} (v2);
  \draw[mid] (v2) arc[start angle=180, end angle=-180, radius=0.6];
  \node[ext] at (4.4,0) {$e_2$};
  \draw (v3) -- ++(0,-0.7) coordinate (a1);
  \node[pt] at (a1) {};
  \node[ext, below=1pt] at (a1) {$\phi_1$};
  \foreach \v in {v1,v2,v3} \node[vtx] at (\v) {};
  \node[lab, anchor=north west] at ($(v1)+(0.08,-0.1)$) {$v_1$};
  \node[lab, anchor=north east] at ($(v2)+(-0.08,-0.1)$) {$v_2$};
  \node[lab, anchor=north west] at ($(v3)+(0.08,-0.1)$) {$v_3$};
\end{scope}
\end{tikzpicture}
\caption{Top: an oriented internal edge, a self-loop and a leg. Bottom: the dumbbell graph with one leg, $(g,N)=(2,1)$.}
\label{fig:graph_language}
\end{figure}
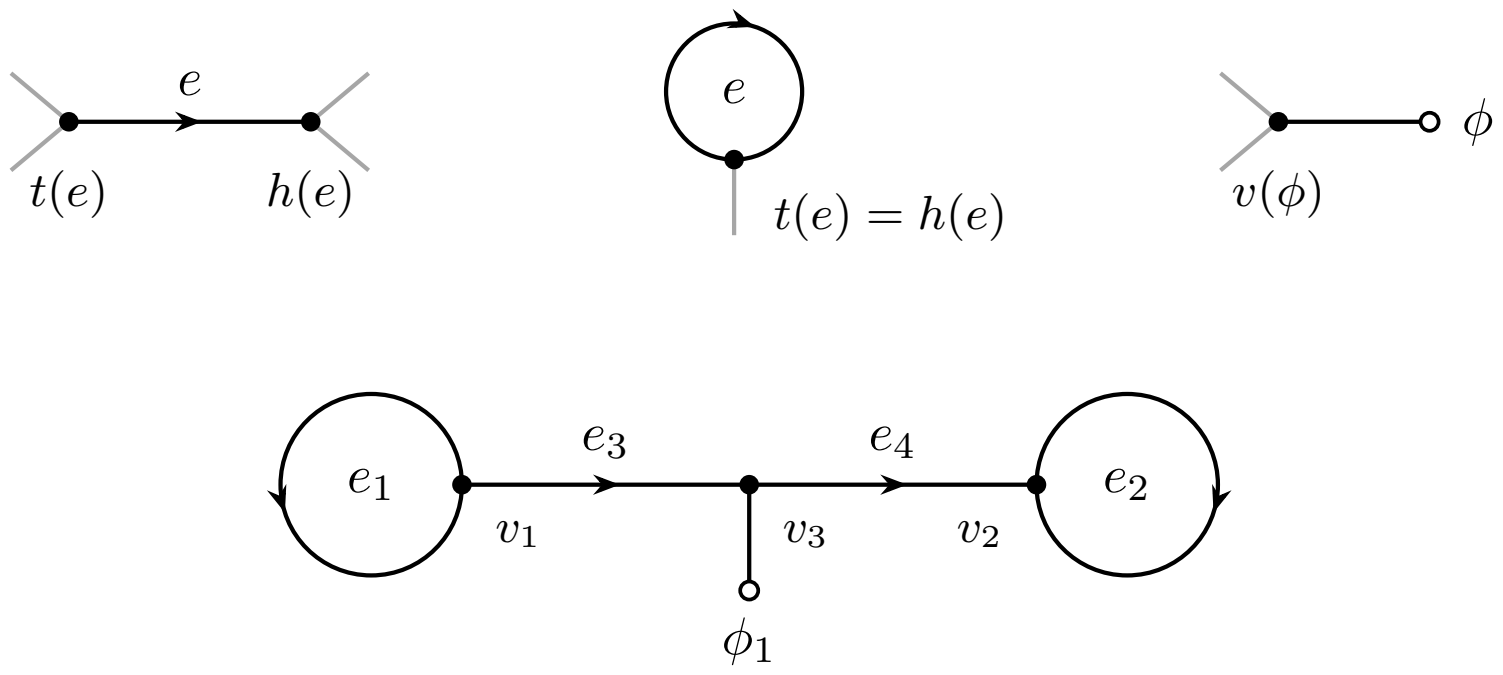

\begin{figure}[ht]
\centering
\newcommand{\surftube}[4]{
  \path[overlay, name path=ray] #2 -- ($#2+(#3:3)$);
  \path[name intersections={of=#1 and ray, by=P}];
  \begin{scope}[shift={(P)}, rotate=#3]
    \path[overlay, name path=l1] (-0.4, 0.34) -- (0.4, 0.34);
    \path[overlay, name path=l2] (-0.4, 0.30) -- (0.4, 0.30);
    \path[overlay, name path=r1] (-0.4,-0.34) -- (0.4,-0.34);
    \path[overlay, name path=r2] (-0.4,-0.30) -- (0.4,-0.30);
    \path[name intersections={of=#1 and l1, by=pL}];
    \path[name intersections={of=#1 and l2, by=qL}];
    \path[name intersections={of=#1 and r1, by=pR}];
    \path[name intersections={of=#1 and r2, by=qR}];
    \fill[white] (pL) .. controls ($(pL)!3!(qL)$) and (0.15,0.12) .. (0.33,0.12)
        -- (0.63,0.12) -- (0.63,-0.12) -- (0.33,-0.12)
        .. controls (0.15,-0.12) and ($(pR)!3!(qR)$) .. (pR) -- cycle;
    \draw (pL) .. controls ($(pL)!3!(qL)$) and (0.15,0.12) .. (0.33,0.12) -- (0.63,0.12);
    \draw (pR) .. controls ($(pR)!3!(qR)$) and (0.15,-0.12) .. (0.33,-0.12) -- (0.63,-0.12);
    \draw (0.63,0) ellipse (0.05 and 0.12);
    \node[ext] at (0.95,0) {#4};
  \end{scope}}
\begin{tikzpicture}[
    line width=0.8pt,
    ext/.style={font=\small},
    lab/.style={font=\footnotesize},
    cut/.style={dashed, line width=0.6pt}
]

\begin{scope}[yshift=-0.05cm]
  \draw[use Hobby shortcut, closed=true, name path=body1]
     (90:1.45) .. (150:1.12) .. (210:1.45) .. (270:1.12) .. (330:1.45) .. (30:1.12);
  \draw[use Hobby shortcut, closed=true]
     (90:0.68) .. (150:0.6) .. (210:0.68) .. (270:0.6) .. (330:0.68) .. (30:0.6);
  \surftube{body1}{(0,0)}{90}{$\phi_1$}
  \surftube{body1}{(0,0)}{210}{$\phi_2$}
  \surftube{body1}{(0,0)}{330}{$\phi_3$}
  \foreach \ang/\i in {270/2, 30/3, 150/1}{
    \begin{scope}[rotate=\ang]
      \draw[cut] (1.12,0) arc[start angle=0, end angle=-180, x radius=0.26, y radius=0.09];
      \node[lab] at (1.42,0) {$\mathcal{O}_{\i}$};
    \end{scope}
  }
\end{scope}

\begin{scope}[xshift=4.0cm]
  \draw[use Hobby shortcut, closed=true, name path=body2]
     (0,1.25) .. (0.75,1.0) .. (0.92,0.5) .. (0.75,0.0) .. (0.52,-0.35) .. (0.95,-0.85)
     .. (0.85,-1.28) .. (0,-1.42) .. (-0.85,-1.28) .. (-0.95,-0.85) .. (-0.52,-0.35) .. (-0.75,0.0) .. (-0.92,0.5) .. (-0.75,1.0);
  \draw (0,0.5) ellipse (0.3 and 0.36);
  \surftube{body2}{(0,0.5)}{90}{$\phi_1$}
  \surftube{body2}{(-0.48,-0.9)}{264}{$\phi_2$}
  \surftube{body2}{(0.48,-0.9)}{276}{$\phi_3$}
  \draw[cut] (-0.92,0.5) arc[start angle=180, end angle=360, x radius=0.31, y radius=0.09];
  \draw[cut] ( 0.3,0.5) arc[start angle=180, end angle=360, x radius=0.31, y radius=0.09];
  \draw[cut] (-0.52,-0.35) arc[start angle=180, end angle=360, x radius=0.52, y radius=0.09];
  \node[lab, anchor=east] at (-0.97,0.5) {$\mathcal{O}_1$};
  \node[lab, anchor=west] at ( 0.97,0.5) {$\mathcal{O}_2$};
  \node[lab, anchor=west] at ( 0.58,-0.35) {$\mathcal{O}_3$};
\end{scope}

\begin{scope}[xshift=7.3cm]
  \draw[use Hobby shortcut, closed=true, name path=body3]
     (0,1.42) .. (0.8,0.95) .. (0.52,0.45) .. (0.8,0.02) .. (0.52,-0.38) .. (0.95,-0.85)
     .. (0.85,-1.28) .. (0,-1.42) .. (-0.85,-1.28) .. (-0.95,-0.85) .. (-0.52,-0.38) .. (-0.8,0.02) .. (-0.52,0.45) .. (-0.8,0.95);
  \draw (0,0.95) ellipse (0.36 and 0.14);
  \surftube{body3}{(0,0.02)}{0}{$\phi_1$}
  \surftube{body3}{(-0.48,-0.9)}{264}{$\phi_2$}
  \surftube{body3}{(0.48,-0.9)}{276}{$\phi_3$}
  \draw[cut] (0,1.42) arc[start angle=90, end angle=270, x radius=0.08, y radius=0.165];
  \draw[cut] (-0.52,0.45) arc[start angle=180, end angle=360, x radius=0.52, y radius=0.09];
  \draw[cut] (-0.52,-0.38) arc[start angle=180, end angle=360, x radius=0.52, y radius=0.09];
  \node[lab, anchor=south] at (0,1.45) {$\mathcal{O}_1$};
  \node[lab, anchor=west] at ( 0.58,0.47) {$\mathcal{O}_2$};
  \node[lab, anchor=east] at (-0.58,-0.38) {$\mathcal{O}_3$};
\end{scope}

\begin{scope}[xshift=3.5cm, yshift=-3.9cm]
  \draw[use Hobby shortcut, closed=true, name path=body4]
     (-0.75,0.42) .. (0,0.55) .. (0.75,0.42) .. (1.55,0.85) .. (2.45,0.92) .. (3.25,0)
     .. (2.45,-0.92) .. (1.55,-0.85) .. (0.75,-0.42) .. (0,-0.47) .. (-0.75,-0.42)
     .. (-1.55,-0.85) .. (-2.45,-0.92) .. (-3.25,0) .. (-2.45,0.92) .. (-1.55,0.85);
  \draw (-2.35,0) ellipse (0.5 and 0.3);
  \draw ( 2.35,0) ellipse (0.5 and 0.3);
  \surftube{body4}{(0,0)}{270}{$\phi_1$}
  \draw[cut] (-3.25,0) arc[start angle=180, end angle=360, x radius=0.2, y radius=0.08];
  \draw[cut] ( 2.85,0) arc[start angle=180, end angle=360, x radius=0.2, y radius=0.08];
  \foreach \c in {-0.75,0.75}
    \draw[cut] (\c,0.42) arc[start angle=90, end angle=-90, x radius=0.1, y radius=0.42];
  \node[lab, anchor=east] at (-3.3,0) {$e_1$};
  \node[lab, anchor=west] at ( 3.3,0) {$e_2$};
  \node[lab] at (-0.75,0.68) {$e_3$};
  \node[lab] at ( 0.75,0.68) {$e_4$};
\end{scope}
\end{tikzpicture}
\caption{Surfaces obtained by blowing up OPE diagrams in $d=2$. Top: the torus with three punctures, cut along the edges of the three thermal channels of Figure~\ref{fig:thermal_channels}. Bottom: the genus-two surface with one puncture, obtained from the dumbbell graph with one leg of Figure~\ref{fig:graph_language}.}
\label{fig:surfaces}
\end{figure}
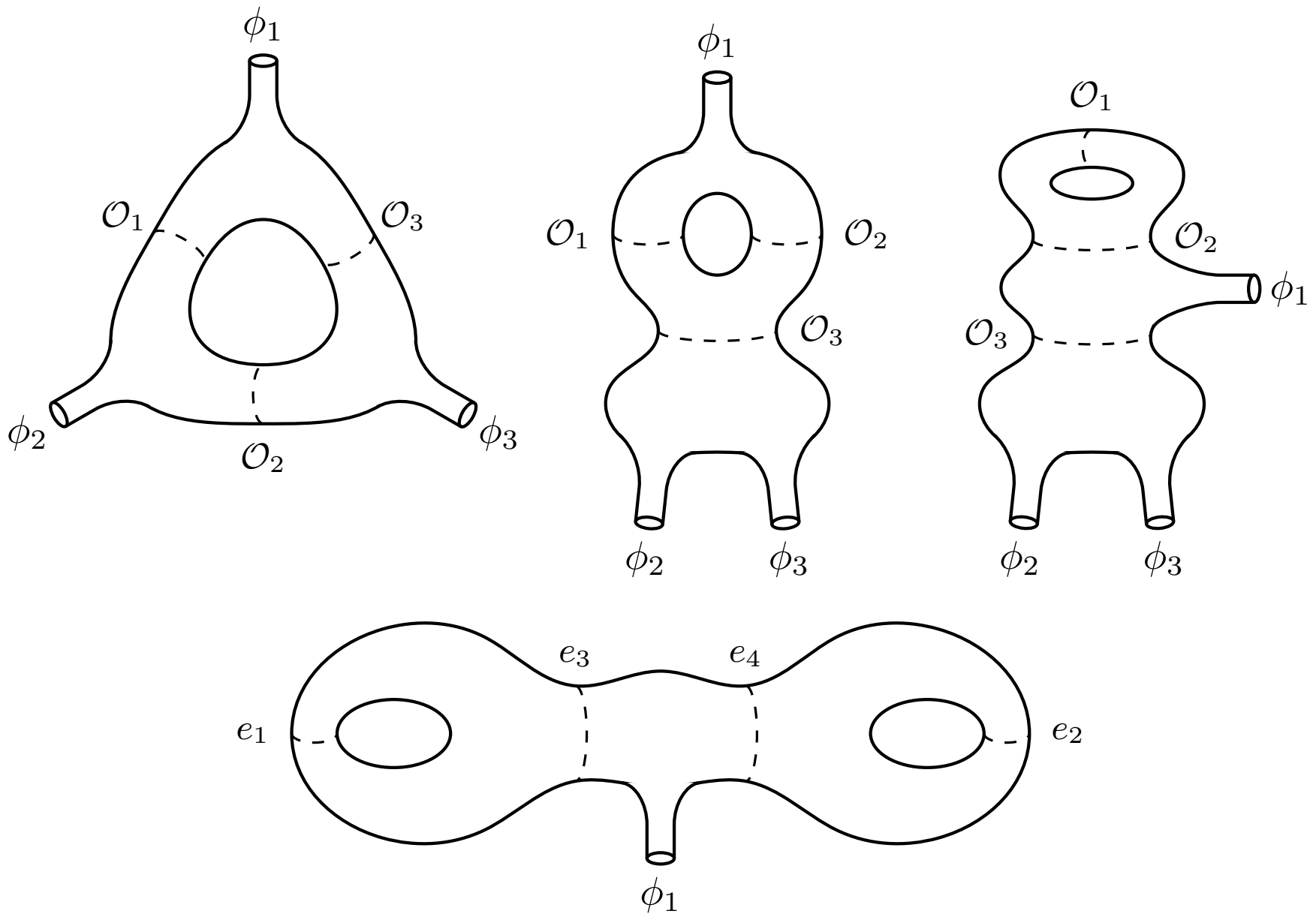

The manifolds we are about to construct are sewn together from $V$ three-holed spheres and $N$ punctured balls. A three-holed sphere is the complement in $S^d$ of three disjoint closed round balls. For $d\geq3$, Liouville's theorem states that every conformal map between connected open subsets of $S^d$ is the restriction of a global conformal transformation (in $d=2$ we impose the same restriction by hand). A three-holed sphere therefore carries no conformal structure beyond the one it inherits from $S^d$, and the only maps along which two such pieces can be glued are elements of the conformal group $G$.
\smallskip
 
This suggests the following description. For each vertex $v$ of $\Gamma$ we take a copy $S^d_v$ of the conformal sphere, which serves as a chart for the three-holed sphere $Y_v\subset S^d_v$ at that vertex, with one hole for each of the three edges or legs that meet $v$.  A change of chart at the vertex $v$ is an element $\gamma_v\in G$. It alters the data but not the manifold, so the $\gamma_v$ are gauge parameters and we call
\begin{equation}\label{eq::gauge_group}
\mathcal{G}\;=\;G^{\,V(\Gamma)} = \{ (\gamma_v)\ | \ v\in V(\Gamma)\} \,,
\end{equation}
the gauge group of the graph. It acts on the transition maps of the atlas that we need to discuss next. 
\smallskip

To each internal edge $e$ we attach the transition map $g_e\in G$ from the chart at $t(e)$ to the chart at $h(e)$. It identifies a collar of the hole of $Y_{t(e)}$ that belongs to $e$ with a collar of the corresponding hole of $Y_{h(e)}$, in such a way that the side of the seam on which $Y_{t(e)}$ lies is mapped into the hole of $Y_{h(e)}$, and vice versa. By the seam along an internal edge we mean the round $(d-1)$-sphere along which the two pieces are joined, and by a collar a neighbourhood of it, which in any chart is just a spherical shell and hence conformally equivalent to a finite cylinder $[0,\ell]\times S^{d-1}$.
\smallskip

It is worth being explicit about what a transition map encodes. Every element $g_e\in G$ that does not fix the point at infinity can be written in a unique way as
\begin{equation}\label{eq::gluing_decomposition}
g_e\;=\;e^{\,p_e\cdot P}\,e^{-\beta_e D}\,h_e\,w\,e^{-p'_e\cdot P}\,,
\end{equation}
where $e^{\,p\cdot P}$ is the translation by $p\in\mathbb{R}^d$, $e^{-\beta D}$ the dilation by $e^{-\beta}$, $h_e\in SO(d)$ a rotation and $w$ the inversion $x\mapsto x/x^2$ followed by the reflection of one coordinate, which we include so that $w$ lies in the identity component of $G$. The four factors contribute $d$, $1$, $\dim SO(d)$ and $d$ parameters, respectively, which add up to $\dim G$, of course. The points $p'_e$ and $p_e$ are the preimage and the image of the point at infinity, and the decomposition \eqref{eq::gluing_decomposition} shows that $g_e$ maps every sphere of radius $r$ around $p'_e$ in the chart at $t(e)$ onto the sphere of radius $e^{-\beta_e}/r$ around $p_e$ in the chart at $h(e)$, exchanging inside and outside and rotating by $h_e$. When the charts are chosen such that the point at infinity lies outside the two holes that are associated with the edge $e$, which is always possible, $p'_e$ and $p_e$ lie inside these holes, and $\beta_e$ and $h_e$ encode the length and the twist of the cylinder that joins them. Up to the replacement of $w$ by the inversion, the decomposition \eqref{eq::gluing_decomposition} is the form of the gluing maps in eqs.~(5.3) and (5.9) of \cite{Benjamin:2023qsc}, with $p_e=p'_e$ the centre of the corresponding ball.
\smallskip
 
The holes themselves, on the other hand, do not carry any additional data. In a given chart, any round sphere that separates $p'_e$ from the point at infinity can serve as the seam on the side of $t(e)$, its image under $g_e$ being the seam on the side of $h(e)$, as long as the holes at each vertex remain disjoint. Moving the seam changes neither the manifold nor its conformal structure. In particular, the radii of the holes are not parameters: for two holes of radius $r$ joined by a cylinder of length $\beta r$, as in eq.~(5.3) of \cite{Benjamin:2023qsc}, the parameter $\beta_e$ of the decomposition \eqref{eq::gluing_decomposition} is the difference of $\beta$ and $2\log r$, so that the radius enters only through this combination. There is therefore no need to fix the shape of the three-holed spheres in advance. The holes at a vertex are cut wherever the adjacent edges and legs require, and the only condition on the data is that this can be done with disjoint holes. 
 
To each leg $\phi$, finally, we attach the position $x_\phi$ of the marked point of the corresponding punctured ball, which is a point of the conformal sphere
\begin{equation}\label{eq::flag_manifold}
X\;=\;G/P_0\,,
\end{equation}
where $P_0$ is the stabiliser of the origin of $\mathbb{R}^d$ and $X$ is the conformal compactification of $\mathbb{R}^d$, of dimension $d$. It is at this point that we restrict to scalar fields. Spinning field insertions correspond to other (higher dimensional) coset spaces that encode not only the insertion  point of the field but also information about its polarisation. Closing a hole with a ball is a rigid operation since the hole is simply filled in again, and the only datum a leg carries is where inside that ball the operator sits, i.e. the choice of a point in $X$. 
\smallskip

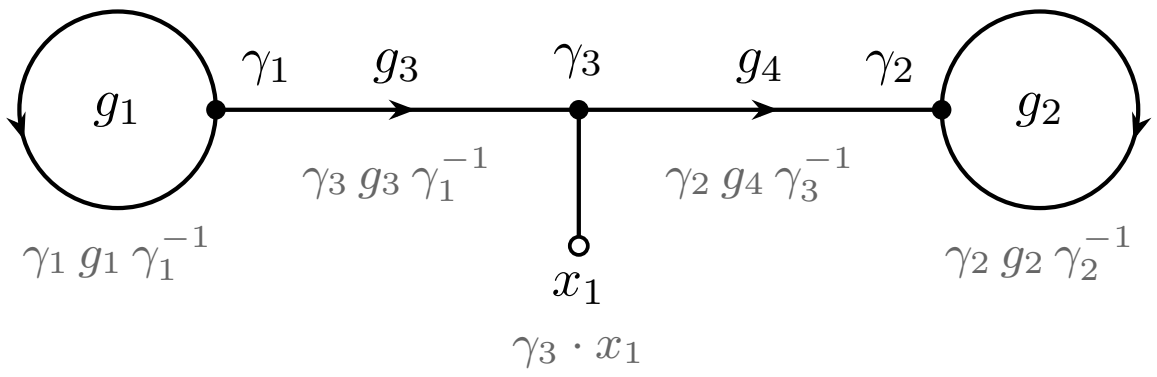
\begin{figure}[ht]
\centering
\begin{tikzpicture}[
    line width=0.8pt,
    vtx/.style={circle, fill, inner sep=1.3pt},
    pt/.style={circle, draw, fill=white, inner sep=1.2pt, line width=0.7pt},
    ext/.style={font=\small},
    lab/.style={font=\footnotesize},
    rule/.style={font=\footnotesize, text=black!60},
    mid/.style={postaction={decorate}, decoration={markings,
        mark=at position 0.55 with {\arrow{Stealth[length=5pt]}}}}
]
  \coordinate (v1) at (0,0); \coordinate (v3) at (2.4,0); \coordinate (v2) at (4.8,0);
  \draw[mid] (v1) arc[start angle=0, end angle=360, radius=0.65];
  \node[ext] at (-0.65,0) {$g_1$};
  \node[rule] at (-0.65,-0.95) {$\gamma_1\,g_1\,\gamma_1^{-1}$};
  \draw[mid] (v2) arc[start angle=180, end angle=-180, radius=0.65];
  \node[ext] at (5.45,0) {$g_2$};
  \node[rule] at (5.45,-0.95) {$\gamma_2\,g_2\,\gamma_2^{-1}$};
  \draw[mid] (v1) -- node[ext, above=1pt] {$g_3$} node[rule, below=3pt] {$\gamma_3\,g_3\,\gamma_1^{-1}$} (v3);
  \draw[mid] (v3) -- node[ext, above=1pt] {$g_4$} node[rule, below=3pt] {$\gamma_2\,g_4\,\gamma_3^{-1}$} (v2);
  \draw (v3) -- ++(0,-0.9) coordinate (a);
  \node[pt] at (a) {};
  \node[ext, below=1pt] at (a) {$x_1$};
  \node[rule] at ($(v3)+(0,-1.6)$) {$\gamma_3\cdot x_1$};
  \foreach \v in {v1,v2,v3} \node[vtx] at (\v) {};
  \node[ext, above right=1pt] at (v1) {$\gamma_1$};
  \node[ext, above left=1pt]  at (v2) {$\gamma_2$};
  \node[ext, above=2pt] at (v3) {$\gamma_3$};
\end{tikzpicture}
\caption{Description of \eqref{eq::first_coset} on the dumbbell graph with one leg. Grey labels show how each datum transforms under the gauge group.}
\label{fig:graph_dictionary}
\end{figure}

Changing the charts at the vertices acts on these data in the way the graph dictates. The transition map of an internal edge is read in the charts at both of its ends, so it is multiplied by the change of chart from the left at its head and by its inverse from the right at its tail, while the marked point of a leg is moved by the change of chart at the vertex it belongs to.
The moduli space of conformal structures is therefore the quotient
\begin{equation}\label{eq::first_coset}
\mathcal{M}_\Gamma\;=\;\Big(\,G^{\,E(\Gamma)}\times X^{\,F(\Gamma)}\Big)\Big/\,\mathcal{G}\,,
\end{equation}
by the action
\begin{equation}\label{eq::first_coset_action}
(\gamma_v)\cdot\big(g_e,\,x_\phi\big)\;=\;\Big(\gamma_{h(e)}\,g_e\,\gamma_{t(e)}^{-1}\ ,\ \ \gamma_{v(\phi)}\cdot x_\phi\Big)\ .
\end{equation}
The description \eqref{eq::first_coset} is the coset advertised in the introduction: one copy of $G$ in the numerator for every internal edge, one copy of $X=G/P_0$ for every leg, and one copy of $G$ in the denominator for every vertex, the incidence relations of the graph being encoded entirely in the assignment \eqref{eq::first_coset_action} of which factor of the denominator acts on which factor of the numerator, and from which side. In Figure \ref{fig:graph_dictionary} we illustrate the action of the gauge symmetry $\mathcal{G}$ in the case of the dumbbell graph with one leg.  
\smallskip

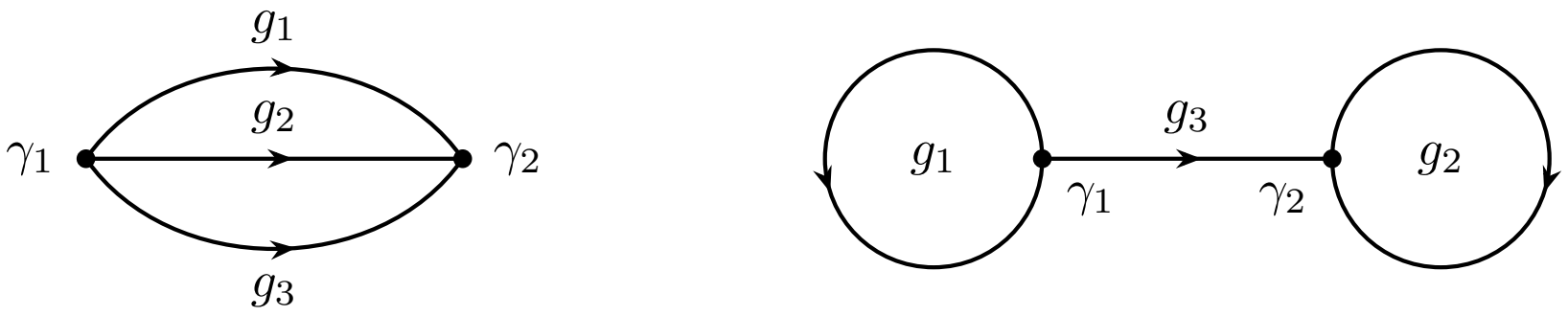
\begin{figure}[h]
\centering
\begin{tikzpicture}[
    line width=0.8pt,
    vtx/.style={circle, fill, inner sep=1.3pt},
    ext/.style={font=\small},
    mid/.style={postaction={decorate}, decoration={markings,
        mark=at position 0.55 with {\arrow{Stealth[length=5pt]}}}}
]
\begin{scope}
  \coordinate (v1) at (0,0);
  \coordinate (v2) at (2.6,0);
  \draw[mid] (v1) to[bend left=55]  node[ext, above=1pt] {$g_1$} (v2);
  \draw[mid] (v1) --                node[ext, above=1pt] {$g_2$} (v2);
  \draw[mid] (v1) to[bend right=55] node[ext, below=1pt] {$g_3$} (v2);
  \node[vtx] at (v1) {}; \node[vtx] at (v2) {};
  \node[ext, left=2pt]  at (v1) {$\gamma_1$};
  \node[ext, right=2pt] at (v2) {$\gamma_2$};
\end{scope}
\begin{scope}[xshift=6.6cm]
  \coordinate (v1) at (0,0);
  \coordinate (v2) at (2,0);
  \draw[mid] (v1) arc[start angle=0, end angle=360, radius=0.75];
  \draw[mid] (v1) -- node[ext, above=1pt] {$g_3$} (v2);
  \draw[mid] (v2) arc[start angle=180, end angle=-180, radius=0.75];
  \node[ext] at (-0.75,0)  {$g_1$};
  \node[ext] at (2.75,0)   {$g_2$};
  \node[vtx] at (v1) {}; \node[vtx] at (v2) {};
  \node[ext, below right=1pt] at (v1) {$\gamma_1$};
  \node[ext, below left=1pt]  at (v2) {$\gamma_2$};
\end{scope}
\end{tikzpicture}
\caption{The two trivalent graphs with $(g,N)=(2,0)$: the sunrise (left) and the dumbbell (right).}
\label{fig:genus_two_graphs}
\end{figure}

If we remove the leg from the graph at the bottom of Figure~\ref{fig:graph_language} and merge the edges $e_3$ and $e_4$ into a single edge, we obtain the \emph{dumbbell graph}, in which two self-loops are joined by a single edge. Together with the \emph{sunrise graph}, in which two vertices are joined by three edges, it is one of the two trivalent graphs with $(g,N)=(2,0)$, see Figure~\ref{fig:genus_two_graphs}. Both were already studied in \cite{Benjamin:2023qsc,Simmons-Duffin:2025qox}.
Following the above prescription, the gauge action in the sunrise case reads
\begin{equation}\label{eq::sunrise_action}
(g_1,g_2,g_3)\;\sim\;\big(\gamma_2\, g_1\, \gamma_1^{-1},\ \gamma_2\, g_2\, \gamma_1^{-1},\ \gamma_2\, g_3\, \gamma_1^{-1}\big)\,,
\end{equation}
while for the dumbbell it gives
\begin{equation}\label{eq::dumbbell_action}
(g_1,g_2,g_3)\;\sim\;\big(\gamma_1\, g_1\, \gamma_1^{-1},\ \gamma_2\, g_2\, \gamma_2^{-1},\ \gamma_2\, g_3\, \gamma_1^{-1}\big)\ .
\end{equation}
The two actions \eqref{eq::sunrise_action} and \eqref{eq::dumbbell_action} look quite different, and the next step is to see that the spaces they define are nevertheless the same.

\subsubsection{Reduction to a graph-independent description}
\label{Ss::Reduction to a graph independent description}

The denominator of the coset \eqref{eq::first_coset} can be almost entirely removed through gauge fixing. To this end, let us choose a spanning tree $T\subset E(\Gamma)$, i.e. a subset of internal edges that reaches every vertex without closing a loop, and a base vertex $v_0$. A connected 
graph with $V$ vertices has spanning trees with $V-1$ internal edges, so that by the counting \eqref{eq::graph_counting} the complement $E\setminus T$ consists of exactly 
\begin{equation}\label{eq::complement_count}
|E\setminus T|\;=\;E-(V-1)\;=\;g 
\end{equation}
edges, one for each independent loop of the graph. We label these by $e_1,\dots,e_g$.
\smallskip

For every vertex $v$ let $u_v\in G$ be the ordered product from right to left of the elements $g_e^{\pm1}$ encountered along the unique path in $T$ that leads from the base $v_0$ to $v$, the exponent being $+1$ when the path traverses $e$ along its orientation and $-1$ when it traverses it against. We also set the initial condition $u_{v_0}=1$. Under the gauge action \eqref{eq::first_coset_action} the factors $\gamma_v^{\pm 1}$ belonging to the intermediate vertices of the path cancel in pairs and one finds
\begin{equation}\label{eq::u_transformation}
u_v\;\longmapsto\;\gamma_v\,u_v\,\gamma_{v_0}^{-1}\ .
\end{equation}
Using the transformation \eqref{eq::u_transformation} we may now form combinations that are invariant under all gauge transformations $\gamma_v$ with $\gamma_{v_0}=1$. Indeed, let us define 
\begin{align}\label{eq::second_coset_map-1}
\hol_j&:=u_{h(e_j)}^{-1}\ g_{e_j}\ u_{t(e_j)}\,, \qquad j=1,\dots,g\,,\\[2mm]
y_i & := u_{v(\phi_i)}^{-1}\cdot x_{\phi_i}\,, \qquad i=1,\dots,N\ .\label{eq::second_coset_map-2}
\end{align}

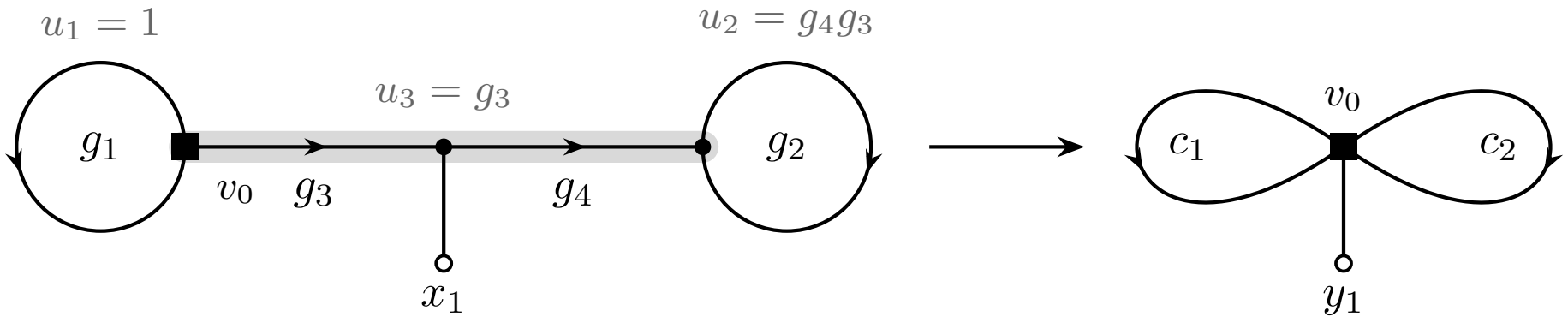
\begin{figure}[ht]
\centering
\begin{tikzpicture}[
    line width=0.8pt,
    vtx/.style={circle, fill, inner sep=1.3pt},
    base/.style={rectangle, fill, inner sep=0pt, minimum size=6pt},
    pt/.style={circle, draw, fill=white, inner sep=1.2pt, line width=0.7pt},
    ext/.style={font=\small},
    lab/.style={font=\footnotesize},
    rule/.style={font=\footnotesize, text=black!60},
    tree/.style={black!15, line width=7pt, line cap=round},
    mid/.style={postaction={decorate}, decoration={markings,
        mark=at position 0.55 with {\arrow{Stealth[length=5pt]}}}}
]

  \coordinate (v1) at (0,0); \coordinate (v3) at (2.0,0); \coordinate (v2) at (4.0,0);
 
  \draw[tree] (v1) -- (v2);
  \draw[mid] (v1) arc[start angle=0, end angle=360, radius=0.65];
  \node[ext] at (-0.65,0) {$g_1$};
  \draw[mid] (v2) arc[start angle=180, end angle=-180, radius=0.65];
  \node[ext] at (4.65,0) {$g_2$};
  \draw[mid] (v1) -- node[ext, below=3pt] {$g_3$} (v3);
  \draw[mid] (v3) -- node[ext, below=3pt] {$g_4$} (v2);
  \draw (v3) -- ++(0,-0.9) coordinate (a);
  \node[pt] at (a) {};
  \node[ext, below=1pt] at (a) {$x_1$};
  \foreach \v in {v1,v2,v3} \node[vtx] at (\v) {};
  \node[base] at (v1) {};
  \node[lab, anchor=north west] at ($(v1)+(0.1,-0.12)$) {$v_0$};
  \node[rule] at (-0.65,0.95) {$u_1=1$};
  \node[rule, above=4pt] at (v3) {$u_3=g_3$};
  \node[rule] at (4.65,0.95) {$u_2=g_4g_3$};
  \draw[-{Stealth[length=6pt]}, line width=0.8pt] (5.75,0) -- (6.95,0);
  \coordinate (c) at (8.95,0);
  \draw[mid, overlay] (c) .. controls +(145:2.6) and +(215:2.6) .. (c);
  \draw[mid, overlay] (c) .. controls +(35:2.6)  and +(-35:2.6) .. (c);
  \path ($(c)+(-1.45,-0.5)$) rectangle ($(c)+(1.45,0.5)$);
  \node[ext] at ($(c)+(-1.2,0)$) {$\hol_1$};
  \node[ext] at ($(c)+(1.2,0)$)  {$\hol_2$};
  \draw (c) -- ++(0,-0.9) coordinate (a);
  \node[pt] at (a) {};
  \node[ext, below=1pt] at (a) {$y_1$};
  \node[vtx] at (c) {}; \node[base] at (c) {};
  \node[lab, above=4pt] at (c) {$v_0$};
\end{tikzpicture}
\caption{Left: the dumbbell graph with one leg, with spanning tree $T=\{e_3,e_4\}$ (shaded) and base vertex $v_0=v_1$ (filled square). Grey labels give the transports $u_v$. Right: after setting all gluing elements along $T$ to the identity, the tree collapses to the base vertex, leaving the holonomies $\hol_1=g_1$ and $\hol_2=u_2^{-1}g_2\,u_2$ and the point $y_1=g_3^{-1}\cdot x_1$.}
\label{fig:graph-and-tree}
\end{figure}

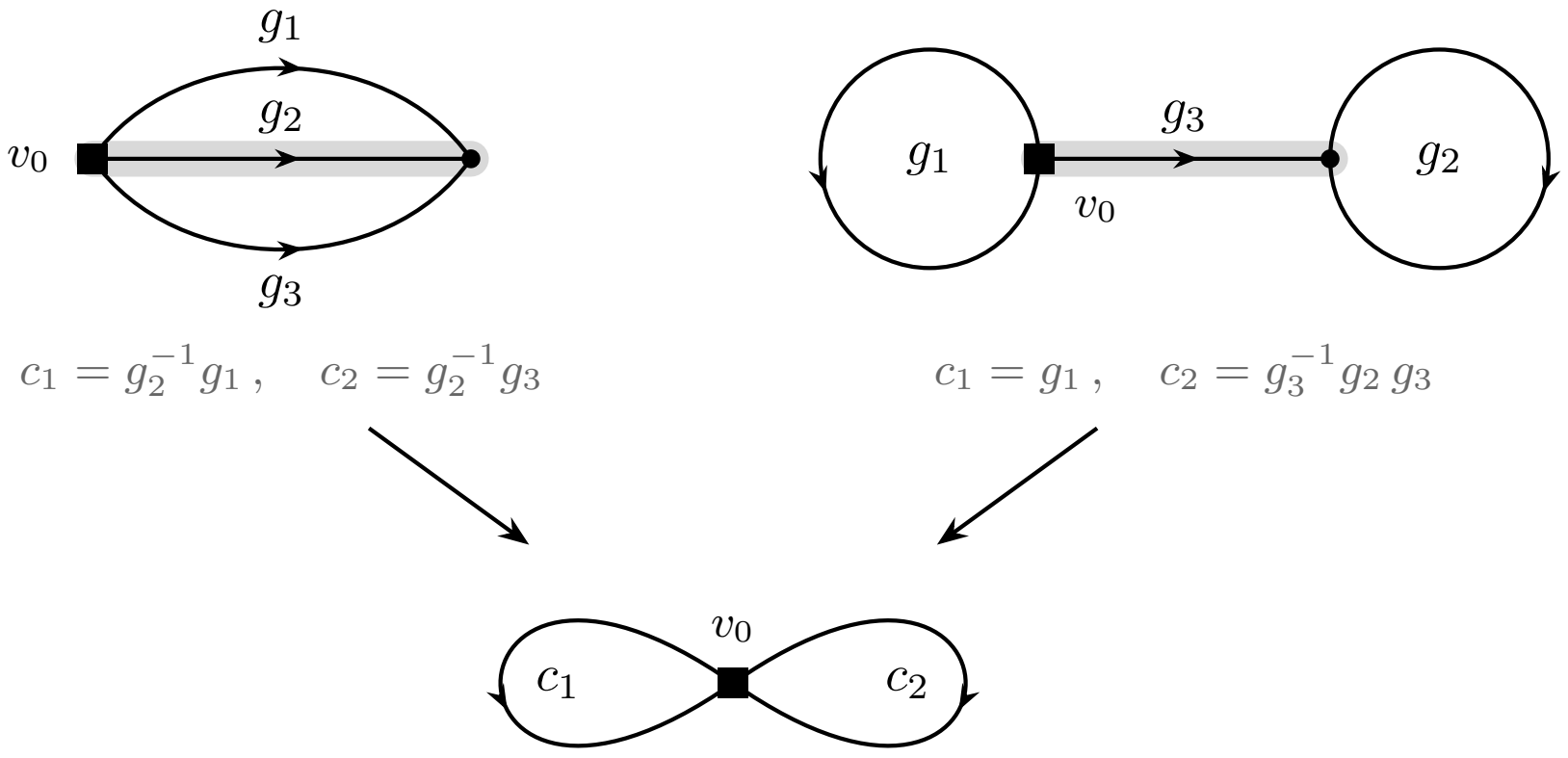
\begin{figure}[ht]
\centering
\begin{tikzpicture}[
    line width=0.8pt,
    vtx/.style={circle, fill, inner sep=1.3pt},
    base/.style={rectangle, fill, inner sep=0pt, minimum size=6pt},
    ext/.style={font=\small},
    lab/.style={font=\footnotesize},
    rule/.style={font=\footnotesize, text=black!60},
    tree/.style={black!15, line width=7pt, line cap=round},
    mid/.style={postaction={decorate}, decoration={markings,
        mark=at position 0.55 with {\arrow{Stealth[length=5pt]}}}}
]
\begin{scope}
  \coordinate (v1) at (0,0); \coordinate (v2) at (2.6,0);
  \draw[tree] (v1) -- (v2);
  \draw[mid] (v1) to[bend left=55]  node[ext, above=1pt] {$g_1$} (v2);
  \draw[mid] (v1) --                node[ext, above=1pt] {$g_2$} (v2);
  \draw[mid] (v1) to[bend right=55] node[ext, below=1pt] {$g_3$} (v2);
  \node[vtx] at (v1) {}; \node[vtx] at (v2) {};
  \node[base] at (v1) {};
  \node[lab, left=4pt] at (v1) {$v_0$};
  \node[rule] at (1.3,-1.45) {$\hol_1=g_2^{-1}g_1\,,\quad \hol_2=g_2^{-1}g_3$};
\end{scope}
\begin{scope}[xshift=6.5cm]
  \coordinate (v1) at (0,0); \coordinate (v2) at (2,0);
  \draw[tree] (v1) -- (v2);
  \draw[mid] (v1) arc[start angle=0, end angle=360, radius=0.75];
  \draw[mid] (v1) -- node[ext, above=1pt] {$g_3$} (v2);
  \draw[mid] (v2) arc[start angle=180, end angle=-180, radius=0.75];
  \node[ext] at (-0.75,0) {$g_1$};
  \node[ext] at (2.75,0)  {$g_2$};
  \node[vtx] at (v1) {}; \node[vtx] at (v2) {};
  \node[base] at (v1) {};
  \node[lab, anchor=north west] at ($(v1)+(0.1,-0.12)$) {$v_0$};
  \node[rule] at (1.0,-1.45) {$\hol_1=g_1\,,\quad \hol_2=g_3^{-1}g_2\,g_3$};
\end{scope}
\draw[-{Stealth[length=6pt]}, line width=0.8pt] (1.9,-1.85) -- (3.0,-2.65);
\draw[-{Stealth[length=6pt]}, line width=0.8pt] (6.9,-1.85) -- (5.8,-2.65);
\coordinate (c) at (4.4,-3.6);
\draw[mid, overlay] (c) .. controls +(145:2.6) and +(215:2.6) .. (c);
\draw[mid, overlay] (c) .. controls +(35:2.6)  and +(-35:2.6) .. (c);
\path ($(c)+(-1.45,-0.5)$) rectangle ($(c)+(1.45,0.5)$);
\node[ext] at ($(c)+(-1.2,0)$) {$\hol_1$};
\node[ext] at ($(c)+(1.2,0)$)  {$\hol_2$};
\node[vtx] at (c) {}; \node[base] at (c) {};
\node[lab, above=4pt] at (c) {$v_0$};
\end{tikzpicture}
\caption{The sunrise (left) and dumbbell (right) graphs with $(g,N)=(2,0)$, with spanning trees (shaded) and base vertices. After gauge fixing, both reduce to the same pair of holonomies $\hol_1,\hol_2$ (bottom), built differently from the gluing data.}
\label{fig:genus_two_reduction}
\end{figure}

For an example, see Figure \ref{fig:graph-and-tree}. The diagram on the right is not an OPE diagram, as can be seen from its single vertex not being trivalent. It should rather be read as a visual representation of the reduced space which will be introduced in \eqref{eq::second_coset}. Since all graphs with the same $(g,N)$ collapse to the same diagram, this also gives a visual way to see that the reduced space does not depend on the choice of graph, as in Figure~\ref{fig:genus_two_reduction}.
\smallskip

A short computation with the rules \eqref{eq::first_coset_action} and \eqref{eq::u_transformation} shows that the quantities \eqref{eq::second_coset_map-1}-\eqref{eq::second_coset_map-2} depend on the gauge parameters only through $\gamma= \gamma_{v_0}$, i.e. they are invariant under all gauge transformations with $\gamma_{v_0}=1$.\footnote{We write $\gamma_v$ to mean the gauge transformation $(1,\dots,1,\gamma,1,\dots,1)$ whose only non-trivial element $\gamma$ corresponds to the vertex $v$.} The gauge transformation $\gamma_{v_0}$ at the base vertex acts on them by
\begin{equation}\label{eq::residual_action}
\gamma_{v_0} \cdot \big(\hol_j,\,y_i\big)\;=\;\big(\gamma\, \hol_j\, \gamma^{-1},\ \ \gamma\cdot y_i\big)\,,
\qquad \gamma\in G\,,
\end{equation}
that is by simultaneous conjugation on the group elements and by left translation on the points. Therefore, equations \eqref{eq::second_coset_map-1}-\eqref{eq::second_coset_map-2} define a map $G^E \times X^N \to G^g\times X^N$ that descends to a map of quotients $\mathcal{M}_\Gamma \to \mathcal{M}$, where
\begin{equation}\label{eq::second_coset}
\mathcal{M}\;=\;G\,\big\backslash\,\Big(G^g\times X^N\Big)\ .
\end{equation}
This map is a bijection. The action of the denominator group $G$ in \eqref{eq::second_coset} is given in formula \eqref{eq::residual_action}. It is obvious that the map is onto: given $(\hol_j,y_i)$, one can simply set $g_e=1$ for the edges belonging to the tree $T$, so that $g_{e_j}=\hol_j$ and $x_{\phi_i}=y_i$. It is also injective. Suppose that the reduced data of two configurations, with transports $u_v$ and $u'_v$, are related by the action \eqref{eq::residual_action} of some $\gamma\in G$. Then the gauge transformation with parameters
\begin{equation}\label{eq::tree_gauge_inverse}
\gamma_v\;=\;u'_v\,\gamma\,u_v^{-1}\,,\qquad v\in V(\Gamma)\,,
\end{equation}
relates the two configurations themselves. For the tree edges, this follows from the fact that the transport to the head of a tree edge is the transport to its tail, multiplied by the gluing element of that edge. Hence the gauge transformations that preserve the condition $g_e=1$ along $T$ are precisely the diagonal ones. 
\smallskip

The reduction \eqref{eq::second_coset} is the second construction announced in the introduction. Let us stress again that in the second description the graph $\Gamma$ has disappeared: neither the number $g$ of group factors nor the number $N$ of points, nor the action \eqref{eq::residual_action}, remembers anything about $\Gamma$ beyond its genus and its number of legs. Two graphs with the same $(g,N)$ therefore lead to the same space $\mathcal{M}$, and it is only in the way the coordinates \eqref{eq::second_coset_map-1}-\eqref{eq::second_coset_map-2} are assembled from the gluing data that they differ.
\smallskip

For $(g,N)=(2,0)$, one may check this directly on the two graphs shown in Figure \ref{fig:genus_two_graphs}, as shown in Figure \ref{fig:genus_two_reduction}. For the sunrise graph, one takes $T$ to consist of the middle edge alone and the left vertex in the picture as base vertex. With this choice, $u_1=1$, $u_2=g_2$ and the variables \eqref{eq::second_coset_map-1} are
\begin{equation}\label{eq::sunrise_survivors}
\hol_1\;=\;g_2^{-1}g_1\,, \qquad \hol_2\;=\;g_2^{-1}g_3\,,
\end{equation}
each visibly invariant under $\gamma_2$ and transforming by conjugation under $\gamma_1$. For the dumbbell graph, one takes $T$ to consist of the connecting edge $e$ corresponding to the element $g_3$, and again the left vertex in the picture for the reference vertex,
\begin{equation}\label{eq::dumbbell_survivors}
\hol_1\;=\;g_1\,, \qquad \hol_2\;=\;g_3^{-1}\,g_2\,g_3\,.
\end{equation}
Again, elements $\hol_{1,2}$ are acted on trivially by $\gamma_2$ and by conjugation by $\gamma_1$.
\smallskip

From our formula \eqref{eq::second_coset} it is easy to read off the dimension of the moduli space $\mathcal{M}$. Indeed, the latter is given by 
\begin{equation}\label{eq::dim_general}
\dim\mathcal{M}\;=\;(g-1)\dim G+N d+\dim S\,,
\end{equation}
where $S$ denotes the stabiliser in $G$ of a generic configuration, which has to be added back because the residual action \eqref{eq::residual_action} need not be free. For $g\geq2$ the generic stabiliser is trivial and the last term in the count \eqref{eq::dim_general} may be dropped. At $(g,N)=(2,0)$ the formula then returns $\dim G$, which agrees with \cite{Benjamin:2023qsc}. At $g=0$, by contrast, the stabiliser term is essential: $N$ generic points of $X$ have stabiliser $SO(d-N+2)$ as long as $3\leq N\leq d+2$, so that for $N=4$ and $d=4$ the count \eqref{eq::dim_general} gives $16-15+1=2$, the two familiar cross ratios, whereas the first two terms alone would give one. At $g=1$ and $N=0$ the prescription degenerates in the way already noted: the graph has no vertex, the space \eqref{eq::second_coset} is the space of conjugacy classes of $G$, which is the Cartan torus modulo the Weyl group, and its dimension $r$ is again invisible to the first two terms of the count \eqref{eq::dim_general}. These $r$ parameters are the fugacities of the thermal partition function. For $d=2$, where $G$ is the M\"obius group $PSL(2,\mathbb{C})$ and $X=\mathbb{C}P^1$, the sewing construction produces Riemann surfaces of genus $g$ with $N$ punctures, see Figure~\ref{fig:surfaces}, and the count \eqref{eq::dim_general} gives $6g-6+2N$ real parameters, the number of moduli of such surfaces. After the reduction, the holonomies $\hol_j$ glue pairs of holes in a single copy of $\mathbb{C}P^1$ by M\"obius transformations, i.e.\ they generate a Schottky group, see Section~\ref{Ss::genus_g_integrable_model}.  

\subsection{Casimir operators on genus \texorpdfstring{$g$}{g} manifolds}
\label{Subs::graph_Casimirs}

In conformal field theory, the graphs of the previous subsection are read as OPE diagrams: legs are external fields, internal edges are intermediate fields and vertices are OPEs. To each internal edge, there should therefore correspond a family of commuting differential operators on the moduli space whose eigenvalues are the quantum numbers of the operator exchanged along that edge. We now construct these operators, first on the graph coset \eqref{eq::first_coset}, where their existence is almost a triviality, and then on the graph-independent coset \eqref{eq::second_coset}, where they are expressed in terms of cross ratios and depend on the graph only through the sets of vertices on either side of each tree edge. Throughout, we restrict to the quadratic Casimir element, which is the case we shall need; the higher ones are commented on at the end.

\subsubsection{Casimir operators on the moduli space \texorpdfstring{$\mathcal{M}_\Gamma$}{MG}}

Before we can construct the relevant Casimir operators for our genus-$g$ manifolds, we need to set up a bit of notation. As before, let $t_A$ be a basis of the conformal algebra $\mathfrak{g}=\mathfrak{so}(d+1,1)$, $\kappa_{AB}$ the Killing form and $\kappa^{AB}$ its inverse. On the space of functions $F$ of group elements $a\in G$ we use the two commuting sets of first order operators that generate left and right translations,
$$ 
\big(L_A F\big)(a)\;=\;\frac{d}{ds}\Big|_{s=0}F\big(e^{s t_A}a\big)\,,\qquad
\big(R_A F\big)(a)\;=\;\frac{d}{ds}\Big|_{s=0}F\big(a\,e^{-s t_A}\big)\ .
$$
In addition, we also need to act on functions of the insertion points $y\in X$. As before, by a slight abuse of notation, we write $t_A$ for the corresponding first order operator,
\begin{equation}\label{eq::X_generator}
\big(t_A f\big)(y)\;=\;\frac{d}{ds}\Big|_{s=0}f\big(e^{s t_A}y\big)\ .
\end{equation}
These $t_A$ are the usual differential operators that describe the action of the conformal group on scalar primaries. More precisely, for a scalar of dimension $\Delta$, the function $f$ is a section of the homogeneous line bundle over $X=G/P_0$ associated with the character of $P_0$ that $\Delta$ defines, so that the $t_A$ contain the familiar $\Delta$-dependent terms; we suppress this in our notation. If we wanted to include spinning external fields, we would need to work with sections of the associated homogeneous bundle over $X=G/P_0$, and the operators \eqref{eq::X_generator} would be replaced by the familiar first order differential operators representing the conformal generators on spinning primary fields inserted at $y$. All three sets of differential operators we defined above obey the same commutation relations, namely those of $\mathfrak{g}$ with the opposite sign. For the left translations, for instance, the relations \eqref{eq::conventions_basis} imply
\begin{equation}\label{eq::anti_representation}
[L_A,L_B]\;=\;-if_{AB}{}^C\,L_C\ ,
\end{equation}
and the same relations hold for the right translations $R_A$ and for the differential operators $t_A$ of equation \eqref{eq::X_generator}. The abuse of notation in denoting the operators \eqref{eq::X_generator} by $t_A$ hides a sign. Finally, the combination 
\begin{equation}\label{eq::ad_generator}
\mathrm{Ad}_A\;=\;L_A+R_A
\end{equation}
generates conjugations $a\mapsto \gamma a\gamma^{-1}$. Below we shall use repeatedly that the vector field \eqref{eq::ad_generator} vanishes at the identity since the identity is a fixed point of the adjoint action. Finally, the quadratic Casimir operator of a single group factor is the bi-invariant Laplacian
\begin{equation}\label{eq::group_laplacian}
\Delta_G\;=\;\kappa^{AB}L_AL_B\;=\;\kappa^{AB}R_AR_B\ . 
\end{equation}
The two expressions in terms of the generators of left and right translations agree because the Casimir element is invariant under the adjoint action.
\medskip 

We are now prepared to construct a set of commuting Casimir differential operators on the moduli space $\mathcal{M}_\Gamma$ defined in eq. \eqref{eq::first_coset}. To this end, we attach to each internal edge $e$ of $\Gamma$ the operator
\begin{equation}\label{eq::edge_casimir_first}
C^{(e)}\;=\;\kappa^{AB}L^{(e)}_A L^{(e)}_B\,,
\end{equation}
built from the generators $L_A$ of the corresponding factor of $G^{E(\Gamma)}$ in the numerator of the coset \eqref{eq::first_coset}. Two properties 
of the operators \eqref{eq::edge_casimir_first} are immediate and they are all we need. Firstly, by the equality of the two forms \eqref{eq::group_laplacian} the operator $C^{(e)}$ commutes with left and with right translations of $g_e$, hence with the whole gauge action \eqref{eq::first_coset_action}. Consequently, it descends to the quotient \eqref{eq::first_coset} and thereby defines a well defined second order  differential operator on the space $\mathcal{M}_\Gamma$ of cross ratios. Secondly, distinct edges carry distinct factors of the numerator, so that
\begin{equation}\label{eq::edge_commutativity}
\big[\,C^{(e)},\,C^{(e')}\,\big]\;=\;0\,, \qquad e,e'\in E(\Gamma)\ .
\end{equation}
Each graph $\Gamma$ thus supplies $E=3g-3+N$ commuting operators on its moduli space, one for every internal edge, and this is the set that will be matched in Section \ref{S:Hitchin} to the Hitchin Hamiltonians.
\smallskip

Before we conclude this subsection, we want to formalise the reduction to the coset space a bit more. Let $F$ be a function on the numerator $G^E\times 
X^N$ of the coset \eqref{eq::first_coset}. In order for $F$ to descend to the quotient, it must be invariant under the action \eqref{eq::first_coset_action}, i.e. it needs to obey the following set of ``Gauss law'' constraints 
\begin{equation}\label{eq::gauss_law}
\mathcal{J}^{(v)}_A\,F\;=\;0\quad  \textrm{with} \quad
\mathcal{J}^{(v)}_A\;=\!\!\sum_{e:\,h(e)=v}\! 
L^{(e)}_A\;+ \!\!\sum_{e:\,t(e)=v}\!R^{(e)}_A\;+
\!\!\sum_{\phi:\,v(\phi)=v}\! t^{(\phi)}_A\ ,
\end{equation}
one such constraint for every vertex of the graph. For a self-loop at $v$, the first two sums both contribute and produce the conjugation generator
\eqref{eq::ad_generator}. In terms of the CFT, the constraints \eqref{eq::gauss_law} impose that all OPEs that are performed in the evaluation of the correlation functions respect conformal symmetry. 

\subsubsection{Reduction to the graph-independent coset \texorpdfstring{$\mathcal{M}$}{M}}
\label{Ss::Casimirs_reduction_to_coset}

Our final goal now is to express the Casimir operators we constructed in the previous subsection in terms of differential operators that act on the 
numerator of the coset \eqref{eq::second_coset}, supplemented with a single invariance condition that comes with the denominator $G$. Recall that our descent procedure requires us to pick some spanning tree $T$ involving a subset of edges of $\Gamma$. In addition, we had to pick some 
base vertex $v_0$. Then we used the gauge freedom to set $g_e=1$ for every tree edge $e \in T$, so that the surviving coordinates are the $g$ group
elements $\hol_1,\dots,\hol_g$ and the $N$ points $y_1,\dots,y_N$ of the coset \eqref{eq::second_coset}. We must express each of the $E$ operators
\eqref{eq::edge_casimir_first} in these variables. There are two cases to consider. 
\smallskip

For an edge $e \in E(\Gamma)$ that is not part of the tree $T$ there is nothing to do. By the definition \eqref{eq::second_coset_map-1}, the edge 
$e_j\in E\setminus T$ carries, after the gauge fixing, the group element $\hol_j$ itself, and the operator \eqref{eq::edge_casimir_first} becomes the 
bi-invariant Laplacian \eqref{eq::group_laplacian} of the $j$-th factor,
\begin{equation}\label{eq::handle_casimir}
C^{(e_j)}\;=\;\Delta_G^{(j)}\;=\;\kappa^{AB}L^{(j)}_AL^{(j)}_B\ ,
\qquad j=1,\dots,g\ .
\end{equation}
These $g$ operators \eqref{eq::handle_casimir} are manifestly independent of the graph; they are one Laplacian per handle, and they act on the group coordinates alone.
\smallskip

For an edge belonging to the tree, $e\in T$, the gauge fixing removes the associated coordinates and the corresponding generator must be traded with the help of \eqref{eq::gauss_law} for the generators that act on $\hol_j$ and $y_i$. When we remove an edge $e\in T$ from the graph, the tree splits into two disconnected components $T_1(e)$ and $T_2(e)$ such that $T = T_1(e) \cup \{e\} \cup T_2(e)$. Let us agree that $T_2(e)$ is the component that contains the vertex $h(e)$. Furthermore, we denote by $V_1(e)$ and $V_2(e)$ the sets of vertices of $T_1(e)$ and $T_2(e)$, respectively. Summing the constraints \eqref{eq::gauss_law} over all vertices of $V_2(e)$, every edge with both ends in $V_2(e)$ contributes its conjugation generator \eqref{eq::ad_generator}, every edge with exactly one end in $V_2(e)$ contributes a single one-sided generator, and the edge $e$ itself contributes $L^{(e)}_A$. The tree edges $e' \in T_2(e)$ that have both ends in $V_2(e)$ drop out since we set the corresponding elements $g_{e'}$ to the identity, which is fixed by the adjoint action. Hence, we are left with 
\begin{equation}\label{eq::edge_generator}
- L^{(e)}_A\;= \sum_{j=1}^g\Big(\chi_e\big(h(e_j)\big)
\,L^{(j)}_A +\chi_e\big(t(e_j)\big)\,R^{(j)}_A\Big)\;+\!\!\!\!\!\!
\sum_{\phi:\,v(\phi)\in V_2(e)}\!\!\!\!t^{(\phi)}_A =: \mathcal{T}^{(e)}_A\ .
\end{equation}
Here $\chi_e$ is the indicator function of the vertex set $V_2(e)$, i.e. $\chi_e(v)=1$, if $v\in V_2(e)$, and $\chi_e(v)=0$ otherwise. Equation \eqref{eq::edge_generator} holds on gauge invariant functions, restricted to 
the slice on which $g_e=1$ for all $e\in T$. It implies that for edges $e \in T$ we can express the Casimir 
operators $C^{(e)}$ as 
\begin{equation}\label{eq::tree_casimir}
C^{(e)}\;=\;\kappa^{AB}\,\mathcal{T}^{(e)}_A\,\mathcal{T}^{(e)}_B\,, \qquad e\in T\,,
\end{equation}
in terms of the generators $\mathcal{T}^{(e)}_A$ we defined in eq. \eqref{eq::edge_generator}. The formulas \eqref{eq::handle_casimir} and \eqref{eq::tree_casimir} are the result we were after: the $g+(V-1)=E$ commuting 
quadratic Casimir operators on the coset \eqref{eq::second_coset}, one for every internal edge of $\Gamma$, written entirely in terms of left and right translations of the $g$ group factors and left translations of the $N$ copies of $X$. The whole dependence on the graph is carried by the sets $V_2(e)$ and by the incidence pattern that enters through the indicator functions in the definition \eqref{eq::edge_generator}.
\smallskip

In order to illustrate the general construction let us briefly spell out the operators that act on the 
numerator of the space $\mathcal{M}$ corresponding to the dumbbell with one leg, i.e. 
to the graph in Figure \ref{fig:graph-and-tree}. These are given by 
\begin{equation}\label{eq:dumbbell_plus_leg_Casimirs}
\begin{split}
    & C^{(e_1)} = \kappa^{AB} L^{(1)}_A L^{(1)}_B\,, \qquad C^{(e_2)} = \kappa^{AB} L^{(2)}_A L^{(2)}_B\,,
    \\[2mm]
    & C^{(e_3)} = \kappa^{AB} \big(\mathrm{Ad}^{(2)}_A + t^{(1)}_A\big)\big(\mathrm{Ad}^{(2)}_B + t^{(1)}_B\big)\,, \qquad C^{(e_4)} = \kappa^{AB}\, \mathrm{Ad}^{(2)}_A\, \mathrm{Ad}^{(2)}_B\ .    
\end{split}
\end{equation}
We have constructed four operators, one for each of the internal edges of the graph. Independently of 
their origin, one may check that the operators descend to the quotient \eqref{eq::second_coset}. For 
Casimirs $C^{(e_1,e_2)}$ this is evident. For $C^{(e_4)}$, we can write
\begin{equation}
    C^{(e_4)} - 2\, C^{(e_2)} = 2\, \kappa^{AB} L^{(2)}_A R^{(2)}_B\,,
\end{equation}
for which invariance under the diagonal adjoint action is easily verified. Similar comments apply to the Casimir operator $C^{(e_3)}$.
\smallskip

In order to make contact with the expressions coming from integrable models in later sections, it is useful to encode our final result in a diagrammatic fashion analogous to that discussed in Section \ref{Ss::Casimir_operators_genus_0} for the particular case of genus zero. Given a choice of an oriented trivalent graph $\Gamma$ together with a spanning tree $T$, which leads to the description \eqref{eq::second_coset} of the moduli space of conformal structures, we may think of performing a surgery procedure on $\Gamma$ by cutting all its internal edges that are not in $T$ (i.e. the $g$ edges that are associated to the group elements $\hol_j$). This generates a graph $\Gamma_\text{cut}$ with no loops and $N+2g$ legs. The $N$ legs that were already present in $\Gamma$ are associated to insertion points of fields in the genus $g$ manifold, and thus naturally carry an action $t_A^{(\phi)}$. To each couple $j$ ($j=1,\dots, g$) of additional legs that we generated after cutting, we may conventionally assign the action $L_A^{(j)}$ to the leg which is oriented towards the vertex it is attached to in $\Gamma_\text{cut}$ and $R_A^{(j)}$ to the other leg, which is necessarily oriented away from its vertex in $\Gamma_\text{cut}$. The auxiliary graph $\Gamma_\text{cut}$ we have thus built can be used to write all the quadratic Casimir equations \eqref{eq::handle_casimir}, \eqref{eq::tree_casimir} associated to an arbitrary genus $g$ manifold in a way that is a direct generalisation of the genus zero case:
\begin{itemize}
    \item to each of the $g$ legs in $\Gamma_\text{cut}$ that carry an action $L_A^{(j)}$ we associate one of the $g$ Casimir equations \eqref{eq::handle_casimir}
    \item to each internal edge $e$ of $\Gamma_\text{cut}$ we associate a generator using the same rule described in Section \ref{Ss::Casimir_operators_genus_0} for the genus zero case, i.e. we take the sum of the actions $\{L_A^{(j)},R_A^{(j)},t_A^{(\phi)}\}$ corresponding to all legs that in $\Gamma_\text{cut}$ are either to the left or to the right of $e$. This prescription recovers the $\mathcal{T}^{(e)}$ as in \eqref{eq::edge_generator}, and thus allows to build the remaining Casimirs \eqref{eq::tree_casimir}.
\end{itemize}

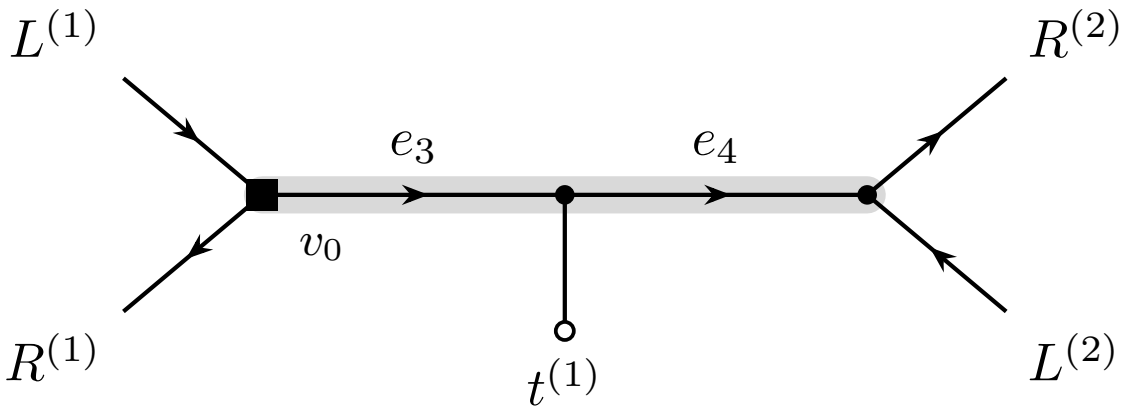
\begin{figure}[ht]
\centering
\begin{tikzpicture}[
    line width=0.8pt,
    vtx/.style={circle, fill, inner sep=1.3pt},
    base/.style={rectangle, fill, inner sep=0pt, minimum size=6pt},
    pt/.style={circle, draw, fill=white, inner sep=1.2pt, line width=0.7pt},
    ext/.style={font=\small},
    lab/.style={font=\footnotesize},
    tree/.style={black!15, line width=7pt, line cap=round},
    mid/.style={postaction={decorate}, decoration={markings,
        mark=at position 0.55 with {\arrow{Stealth[length=5pt]}}}}
]
  \coordinate (v1) at (0,0); \coordinate (v3) at (2.0,0); \coordinate (v2) at (4.0,0);
  \draw[tree] (v1) -- (v2);
  \draw[mid] (v1) -- node[ext, above=2pt] {$e_3$} (v3);
  \draw[mid] (v3) -- node[ext, above=2pt] {$e_4$} (v2);
  \draw[mid] ($(v1)+(140:1.2)$) node[ext, anchor=south east] {$L^{(1)}$} -- (v1);
  \draw[mid] (v1) -- ($(v1)+(220:1.2)$) node[ext, anchor=north east] {$R^{(1)}$};
  \draw[mid] ($(v2)+(-40:1.2)$) node[ext, anchor=north west] {$L^{(2)}$} -- (v2);
  \draw[mid] (v2) -- ($(v2)+(40:1.2)$) node[ext, anchor=south west] {$R^{(2)}$};
  \draw (v3) -- ++(0,-0.9) coordinate (a);
  \node[pt] at (a) {};
  \node[ext, below=1pt] at (a) {$t^{(1)}$};
  \foreach \v in {v1,v2,v3} \node[vtx] at (\v) {};
  \node[base] at (v1) {};
  \node[lab, anchor=north west] at ($(v1)+(0.1,-0.12)$) {$v_0$};
\end{tikzpicture}
\caption{The graph $\Gamma_{\rm cut}$ obtained from the dumbbell graph with one leg by cutting the edges $e_1$ and $e_2$ that are not in the spanning tree (shaded).}
\label{fig:cut-graph}
\end{figure}

For the dumbbell graph with one leg, $\Gamma_{\rm cut}$ is shown in Figure~\ref{fig:cut-graph}. Cutting the self-loops $e_1$ and $e_2$ gives a planar five-point diagram, whose new legs carry $L^{(j)}_A$ (incoming) and $R^{(j)}_A$ (outgoing). Summing the generators on the legs to the right of each tree edge reproduces the operators $C^{(e_3)}$ and $C^{(e_4)}$ given above, which are the usual Casimirs of a five-point OPE diagram. The only difference with genus zero is that the cut legs carry reducible representations, so $C^{(e_1)}$ and $C^{(e_2)}$ are non-trivial operators.
\smallskip

Before we bring the discussion back to the thermal case, let us briefly comment on Casimir elements of higher degree $p$. Since every invariant element of the universal enveloping algebra defines a bi-invariant differential operator, the descent to the quotient \eqref{eq::first_coset}, the commutativity \eqref{eq::edge_commutativity} and the reduction to the graph-independent coset go through unchanged. For the edges $e_j\notin T$, the Casimir operator of degree $p$ is built from the left translations of $\hol_j$ exactly as in equation \eqref{eq::handle_casimir}. For a tree edge $e\in T$, the generator $L^{(e)}_A$ commutes with $\mathcal{T}^{(e)}_B$, so that the constraints \eqref{eq::gauss_law} can be used once for every factor in a product of $p$ generators $L^{(e)}$, while the conjugation generators of the tree edges inside $V_2(e)$ drop out on the gauge slice as in the quadratic case. Hence
\begin{equation}\label{eq::tree_casimir_higher}
C^{(e)}_{(p)}\;=\;(-1)^p\,\kappa_{(p)}^{A_1\cdots A_p}\,\mathcal{T}^{(e)}_{A_1}\cdots\mathcal{T}^{(e)}_{A_p}\ ,\qquad e\in T\ ,
\end{equation}
where the sign only matters for Casimir elements of odd degree, such as the cubic one of $\mathfrak{so}(6)$ in $d=4$. The degree does matter once the residual group $G$ is fixed as well, e.g.\ by bringing the holonomy to the Cartan subgroup: the resulting first order operators, such as the operators \eqref{eq::thermal_generators_action}, are correct only on $G$-invariant functions, and their products differ from the reduced Casimir operators by terms of lower order. For the quadratic Casimir these are removed, up to a constant, by the conjugation with $\delta(\mu)$ in equation \eqref{eq::D2_explicit}. For the higher ones, they include further terms, already for $N=0$, where they are the shifts by the Weyl vector in Harish-Chandra's isomorphism, and we have not determined them in general.
\medskip 

The operators \eqref{eq::handle_casimir} and \eqref{eq::tree_casimir} are the $d$-dimensional side of the correspondence we are after. In Section \ref{S:Hitchin} the same operators will be produced by taking limits of a Hitchin integrable model. Hitchin systems naturally emerge within the study of 2D WZNW models, by going to the critical level. This is what we will review in the next section before we come back to the Casimir operators we constructed above.

\subsubsection{Back to thermal Casimir equations}\label{Ss::Back to thermal Casimir equations}

Now that we have developed the general formalism to construct the $E=3g-3+N$ commuting Casimir operators \eqref{eq::handle_casimir} and \eqref{eq::tree_casimir} on the moduli space \eqref{eq::second_coset} of conformal cross ratios for $N$-point functions of scalar primaries on a genus-$g$ manifold, we want to go back to the examples we discussed in the first subsection using more traditional methods. At genus $g=0$, i.e. for conformal correlators on the sphere $S^d$, the numerator of the coset \eqref{eq::second_coset} contains no factors $G$. The graph $\Gamma$ is the usual tree diagram that describes the OPE channel we consider and every (internal) edge is part of the unique tree $T \subset \Gamma$. Hence, the construction of the $E= N-3$ Casimir operators involves the generators \eqref{eq::edge_generator} which now collapse to the sums of the generators over the external fields on one side of the cut, in precise agreement with \eqref{eq::genus_0_generators}; the Casimir \eqref{eq::tree_casimir} is then the plane Casimir operator \eqref{eq::genus_0_Casimirs} with $p=2$. 
\medskip

Let us now turn to the thermal correlation functions on $S^1 \times S^{d-1}$. We start with the somewhat degenerate case of the thermal partition function. At $g=1$ and $N=0$ the space \eqref{eq::second_coset} is the space of conjugacy classes of $G$ and the single operator is the Laplacian \eqref{eq::handle_casimir} restricted to class functions. Its radial part in the Cartan gauge $\hol_1=\exp(\mu\cdot H)$ is, by the classical formula of Harish-Chandra, the Weyl-denominator conjugate of the flat Laplacian on the Cartan
subalgebra (up to an additive constant). Hence, thermal blocks at $N=0$ are characters and live on the space of fugacities.
\medskip

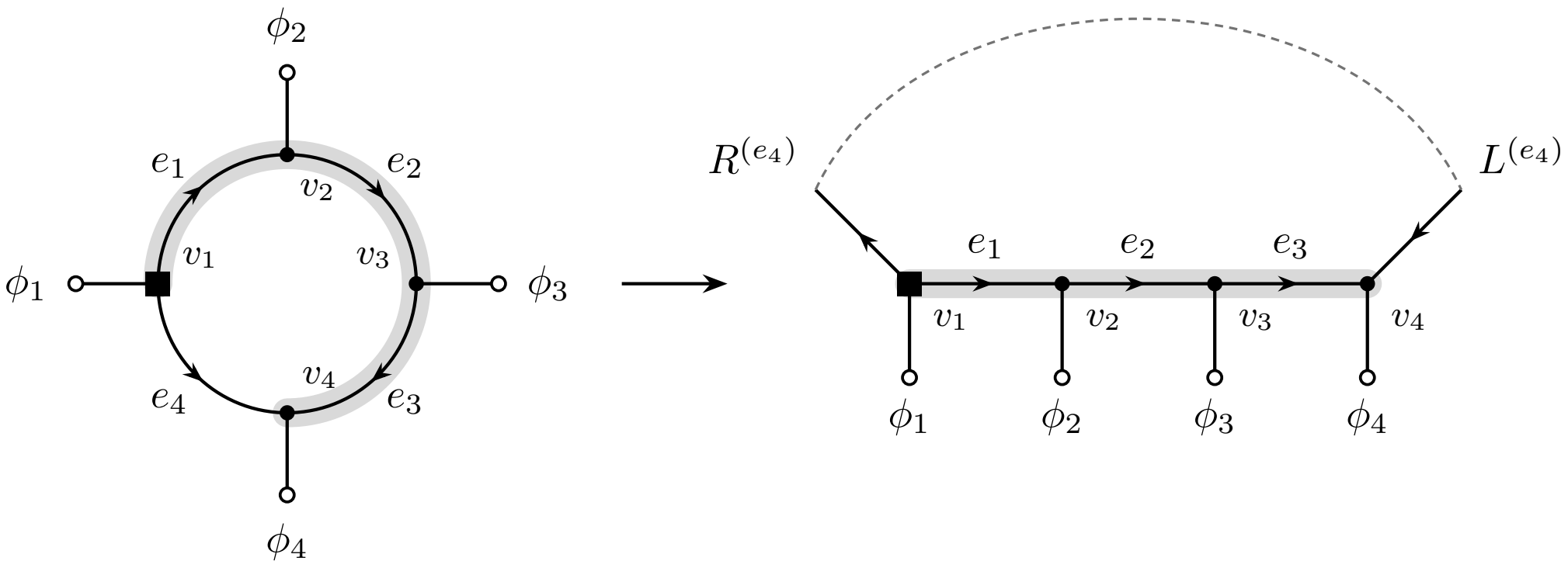
\begin{figure}[ht]
\centering
\begin{tikzpicture}[
    line width=0.8pt,
    vtx/.style={circle, fill, inner sep=1.3pt},
    base/.style={rectangle, fill, inner sep=0pt, minimum size=6pt},
    pt/.style={circle, draw, fill=white, inner sep=1.2pt, line width=0.7pt},
    ext/.style={font=\small},
    lab/.style={font=\footnotesize},
    tree/.style={black!15, line width=7pt, line cap=round},
    cut/.style={line width=0.6pt, dash pattern=on 2pt off 1.5pt, black!55},
    mid/.style={postaction={decorate}, decoration={markings,
        mark=at position 0.55 with {\arrow{Stealth[length=5pt]}}}}
]
\begin{scope}
  \def\R{1.1}
  \draw[tree] (180:\R) arc[start angle=180, end angle=-90, radius=\R];
  \draw[mid] (180:\R) arc[start angle=180, end angle=90,  radius=\R];
  \draw[mid] (90:\R)  arc[start angle=90,  end angle=0,   radius=\R];
  \draw[mid] (0:\R)   arc[start angle=0,   end angle=-90, radius=\R];
  \draw[mid] (180:\R) arc[start angle=180, end angle=270, radius=\R];
  \node[ext] at (135:\R+0.32) {$e_1$};
  \node[ext] at (45:\R+0.32)  {$e_2$};
  \node[ext] at (-45:\R+0.32) {$e_3$};
  \node[ext] at (225:\R+0.32) {$e_4$};
  \foreach \ang/\i in {180/1, 90/2, 0/3, 270/4}{
    \draw (\ang:\R) -- (\ang:\R+0.7) coordinate (l\i);
    \node[pt] at (l\i) {};
  }
  \node[ext, anchor=east]  at ($(l1)+(-0.1,0)$) {$\phi_1$};
  \node[ext, anchor=south] at ($(l2)+(0,0.1)$)  {$\phi_2$};
  \node[ext, anchor=west]  at ($(l3)+(0.1,0)$)  {$\phi_3$};
  \node[ext, anchor=north] at ($(l4)+(0,-0.1)$) {$\phi_4$};
  \foreach \ang in {90,0,270} \node[vtx] at (\ang:\R) {};
  \node[base] at (180:\R) {};
  \node[lab] at ($(180:\R)+(0.36,0.22)$)  {$v_1$};
  \node[lab] at ($(90:\R)+(0.26,-0.3)$)   {$v_2$};
  \node[lab] at ($(0:\R)+(-0.36,0.22)$)   {$v_3$};
  \node[lab] at ($(270:\R)+(0.28,0.3)$)   {$v_4$};
\end{scope}
\draw[-{Stealth[length=6pt]}, line width=0.8pt] (2.85,0) -- (3.75,0);

\begin{scope}[xshift=5.3cm]
  \coordinate (u1) at (0,0);   \coordinate (u2) at (1.3,0);
  \coordinate (u3) at (2.6,0); \coordinate (u4) at (3.9,0);
  \draw[tree] (u1) -- (u4);
  \draw[mid] (u1) -- node[ext, above=2pt] {$e_1$} (u2);
  \draw[mid] (u2) -- node[ext, above=2pt] {$e_2$} (u3);
  \draw[mid] (u3) -- node[ext, above=2pt] {$e_3$} (u4);

  \draw[mid] (u1) -- (-0.8,0.8) coordinate (c1);
  \draw[mid] (4.7,0.8) coordinate (c4) -- (u4);
  \node[ext, anchor=south east] at (c1) {$R^{(e_4)}$};
  \node[ext, anchor=south west] at (c4) {$L^{(e_4)}$};
  \draw[cut] (c1) to[out=65, in=115] (c4);

  \foreach \i in {1,2,3,4}{
    \draw (u\i) -- ++(0,-0.8) coordinate (m\i);
    \node[pt] at (m\i) {};
    \node[ext, below=1pt] at (m\i) {$\phi_{\i}$};
    \node[lab, anchor=north west] at ($(u\i)+(0.06,-0.08)$) {$v_{\i}$};
  }
  \foreach \v in {u2,u3,u4} \node[vtx] at (\v) {};
  \node[base] at (u1) {};
\end{scope}
\end{tikzpicture}
\caption{Left: the necklace graph for $N=4$, with $e_m$ oriented from $v_m$ to $v_{m+1}$ and $e_4$ from $v_1$ to $v_4$, the spanning tree $T=\{e_1,e_2,e_3\}$ (shaded) and the base vertex $v_1$ (filled square). Right: the cut diagram $\Gamma_{\rm cut}$ obtained by cutting $e_4$, whose holonomy is $\hol_1$. The dashed line connects the two halves of the cut edge. The generator $\mathcal{T}^{(e_m)}_A$ in equation \eqref{eq::necklace_generator_abstract} is the sum of the generators carried by the legs to the right of $e_m$.}
\label{fig:necklace_tree}
\end{figure}

The genus-one necklace channel with $N$ punctures is the key example that motivated much of this work. In this case, we reviewed explicit formulas for the Casimir operators in the first subsection, which we can now compare with our general formalism in more detail. Take for $\Gamma$ a cycle of $N$ vertices $v_1,\dots,v_N$, the vertex $v_i$ carrying the leg of the field $\phi_i$. Orient the edge $e_m$ from $v_m$ to $v_{m+1}$ for $m=1,\dots,N-1$, and orient the remaining edge $e_N$, which closes the cycle, from $v_1$ to $v_N$. This graph has $V=N$ vertices and $E=N$ internal edges, in accordance with the counting \eqref{eq::graph_counting} at $g=1$. Take for spanning tree the chain $T=\{e_1,\dots,e_{N-1}\}$ and $v_1$ for the base vertex, see Figure~\ref{fig:necklace_tree}. The complement consists of the single edge $e_N$, whose holonomy we call $\hol_1$. Removing the edge $e_m$ from the tree
leaves the two components
\begin{equation}\label{eq::necklace_cut}
\begin{split}
V_1(e_m)\;&=\;\{v_1,\dots,v_m\}\,,\\[1ex]
V_2(e_m)\;&=\;\{v_{m+1},\dots,v_N\}\,,
\end{split}
\qquad\qquad 1\leq m\leq N-1\ .
\end{equation}
The two ends of the edge $e_N$ lie on opposite sides of every one of the cuts \eqref{eq::necklace_cut}, its head $v_N$ always in the component $V_2$ and its tail $v_1$ always in the component $V_1$. According to the general formula \eqref{eq::edge_generator}, the handle therefore enters every tree edge through the left translation alone, never through the right one and never through the conjugation generator, so that
\begin{equation}\label{eq::necklace_generator_abstract}
\mathcal{T}^{(e_m)}_A\;=\;L_A^{(e_N)}\;+\;\sum_{i=m+1}^N t^{(i)}_A\ .
\end{equation}
The same result can be obtained also using the cut version of the OPE diagram introduced at the end of Section~\ref{Ss::Casimirs_reduction_to_coset}: cutting the edge $e_N$ turns the necklace into the comb diagram $\Gamma_{\rm cut}$ shown on the right of Figure~\ref{fig:necklace_tree}, whose two new legs carry $R^{(e_N)}_A$ at $v_1$ and $L^{(e_N)}_A$ at $v_N$, and the generator \eqref{eq::necklace_generator_abstract} is the sum of the generators carried by the legs to the right of $e_m$. Everything that follows is the evaluation of the expression \eqref{eq::necklace_generator_abstract} in coordinates on the space $\mathcal{M}$ of cross ratios.

After the gauge fixing of the tree, a function on the moduli space $\mathcal{M}$ is a function $F$ of the holonomy $\hol_1$ and of the $N$ insertion points, subject to
\begin{equation}\label{eq::necklace_invariance}
F\big(\gamma\, \hol_1 \gamma^{-1};\ \gamma y_1,\dots,\gamma y_N\big)\;=\; F\big(\hol_1;\ y_1,\dots,y_N\big)\,, \qquad \gamma\in G\,,
\end{equation}
which is the residual action \eqref{eq::residual_action} at $g=1$. A generic group element is conjugate to an element of the Cartan subgroup, so the invariance \eqref{eq::necklace_invariance} may be used a second time to bring the holonomy to the form
\begin{equation}\label{eq::cartan_gauge}
\hol_1\;=\;\exp\big(\mu\cdot H\big)\,, \qquad \mu\cdot H\;=\;\sum_{a=1}^r \mu_a H_a\ .
\end{equation}
What survives of the group $G$ in the denominator of \eqref{eq::second_coset} after the choice \eqref{eq::cartan_gauge} is the Cartan subgroup itself, together with the Weyl group, and it acts on the insertion points alone. Invariance of $F$ under that residual torus is the statement
\begin{equation}\label{eq::cartan_ward_check}
\sum_{i=1}^N H^{(i)}_a\,F\;=\;0\ ,\qquad a=1,\dots,r\,,
\end{equation}
in which one recognises the unbroken Cartan Ward identities of the thermal correlator. The fugacities of Section \ref{Subs::genus_1_manifolds} are thus nothing but the coordinates of the handle holonomy in the gauge \eqref{eq::cartan_gauge}, and with that identification the function $F$ is the unnormalised correlator $G_N$ of that section. Indeed, once the transition maps of the tree edges are set to the identity, inserting complete sets of states on the seams of the internal edges, as in Section~5.3 of \cite{Benjamin:2023qsc}, produces a trace over the space of states in which the operator that represents the holonomy $\hol_1$ is inserted between $\phi_N$ 
and $\phi_1$, and in the gauge \eqref{eq::cartan_gauge} this operator is the density matrix 
$e^{\mu\cdot H}$ of the trace \eqref{eq::thermal_correlator}.
\smallskip

The Cartan components of the generator \eqref{eq::necklace_generator_abstract} are now immediate. A left translation along a Cartan direction preserves the gauge \eqref{eq::cartan_gauge} and merely shifts its parameters, so that
\begin{equation}\label{eq::L_cartan}
L_a\;=\;\partial_{\mu_a}\,,
\end{equation}
and the first line of the operator \eqref{eq::thermal_generators_action} of Section \ref{Subs::genus_1_manifolds} is reproduced on the nose. Let us note in passing that the Cartan Ward identity \eqref{eq::cartan_ward_check} is what makes the two sides of the cut give the same answer, since it allows the sum over the component $V_2$ in the expression \eqref{eq::necklace_generator_abstract} to be traded for minus the sum over the component $V_1$.
\smallskip

The root components are slightly more involved. A left translation along a root direction does not preserve the gauge \eqref{eq::cartan_gauge}, and to compare with the gauge-fixed function
the translation has to be undone by a conjugation. The conjugation needed is supplied by the
elementary identity
\begin{equation}\label{eq::conjugation_identity}
e^{c\,e_\alpha}\ e^{\mu\cdot H}\ e^{-c\,e_\alpha}\;=\;
\exp\Big(c\,\big(1-e^{\alpha\cdot\mu}\big)e_\alpha\Big)\ e^{\mu\cdot H}\ ,
\end{equation}
which is a particular case of the Baker-Campbell-Hausdorff formula. This identity says that conjugating
the Cartan element by a root direction is the same as translating it from the left by that same
direction, with the strength rescaled. Choosing therefore
\begin{equation}\label{eq::c_choice}
c = \frac{s}{1-e^{\alpha\cdot\mu}}\,,
\end{equation}
the left translation of the holonomy by the amount $s$ along the root direction is exactly the conjugation by the group element built from the parameter \eqref{eq::c_choice}, and the invariance \eqref{eq::necklace_invariance} converts it into the inverse conjugation acting on the $N$ insertion
points. Differentiating at $s=0$ gives
\begin{equation}\label{eq::L_root}
L_\alpha\;=\;-\,\frac{1}{1-e^{\alpha\cdot\mu}}\sum_{i=1}^N e^{(i)}_\alpha \;=\;\frac{e^{-\alpha\cdot\mu}}{1-e^{-\alpha\cdot\mu}}\sum_{i=1}^N e^{(i)}_\alpha\ .
\end{equation}
Substituting the result \eqref{eq::L_root} into the generator \eqref{eq::necklace_generator_abstract}, one obtains
$$
\mathcal{T}^{(e_m)}_a\;=\;\partial_{\mu_a}+\sum_{i=m+1}^{N}H^{(i)}_a\,, \qquad \mathcal{T}^{(e_m)}_\alpha\;=\;\frac{e^{-\alpha\cdot\mu}\sum_{i=1}^m e^{(i)}_\alpha +\sum_{i=m+1}^N e^{(i)}_\alpha}{1-e^{-\alpha\cdot\mu}}\,,
$$ 
which is precisely the pair of operators \eqref{eq::thermal_generators_action} derived in Section
\ref{Subs::genus_1_manifolds} from the cyclicity of the thermal trace. As in Section~\ref{Subs::genus_1_manifolds}, the associated Casimir operator itself is given by $\kappa^{AB}\mathcal{T}^{(e_m)}_A\mathcal{T}^{(e_m)}_B$ (plus a constant term) only after conjugation by the Weyl denominator \eqref{eq::weyl_denominator}: evaluated on functions of the
Cartan parameters $\mu$, the second order operator $C^{(e_m)}$ contains first order terms in
$\partial_{\mu_a}$, which arise because the intermediate function $L_BF$ is not gauge invariant and
which are removed by the conjugation with $\delta(\mu)$. In this way one recovers
eq.~\eqref{eq::D2_explicit}. The Casimir operator \eqref{eq::handle_casimir} of the remaining edge
$e_N$ is the Laplacian on the holonomy $\hol_1$. Since $L_A=\mathcal{T}^{(e_N)}_A$ coincides with the
generator \eqref{eq::thermal_generators_action} for $m=N$, it reproduces eq.~\eqref{eq::D2_explicit}
for $m=N$, i.e.\ the Casimir operator for an insertion between $\phi_N$ and the twist.
\smallskip
 
The two derivations explain the same structure in different ways. In Section
\ref{Subs::genus_1_manifolds}, the asymmetric numerator of the second operator in
\eqref{eq::thermal_generators_action} arose from moving a generator around the trace: the fields to
the left of the insertion are passed through the density matrix $e^{\mu\cdot H}$ and pick up the
factor $e^{-\alpha\cdot\mu}$, while those to its right do not. Here, the same asymmetry arises because the fields at the vertices in $V_2(e_m)$ contribute to the generator \eqref{eq::necklace_generator_abstract} both directly and through the left translation of the holonomy, whereas those in $V_1(e_m)$ only contribute through the latter. Seen from the edge $e_m$, the vertices in $V_1(e_m)$ can only be reached by traversing the handle $e_N$, which amounts to the conjugation \eqref{eq::conjugation_identity}. Cyclicity of the trace and the conjugation invariance \eqref{eq::necklace_invariance} of the holonomy thus express one and the same constraint.
\smallskip

\section{WZNW Models and Critical Level Integrable Systems}
\label{S:WZNW Models and Critical Level Integrable Systems}

In this section, we present the other side of the correspondence we are establishing, namely a particular instance of quantum Hitchin integrable systems. These systems are associated to a choice of an $N$-punctured, genus $g$ Riemann surface $\Sigma_{g,N}$, a complex Lie group $G$ and a representation of its Lie algebra $\mathfrak{g}$ at each puncture. As already anticipated, one context in which these models naturally arise is that of the two-dimensional WZNW model defined on the same Riemann surface $\Sigma_{g,N}$, with affine algebra $\hat{\mathfrak{g}}$ and the puncture data carried by vertex operator insertions. While not strictly necessary for the correspondence derived in this paper, we find the WZNW perspective a convenient way to present the integrable models we are after, allowing to describe them in the language of conformal field theory, which the reader might be more familiar with, and also establishing a further layer of the correspondence that links two- to higher-dimensional CFTs and might be useful for future applications.
\smallskip

Similarly to the previous section, we will start by discussing the WZNW model and the associated integrable system for the sphere. This setting is very well-known, and we use it to introduce the main ingredients that also appear in the more general case. We then explain how the construction generalises to higher genus, first by considering the model on the torus, for which rather explicit formulas can be written, and then on an arbitrary Riemann surface.

\subsection{WZNW models at genus zero}

WZNW models represent one of the most important classes of two-dimensional conformal field theories. Their action involves a field $g(z,\bar z)$ that takes values in a Lie group $G$ and is defined on some two-dimensional Riemann surface $\Sigma_{g,N}$. For our purposes of connecting with the theory of $d$-dimensional conformal blocks, we let $G$ be the higher-dimensional conformal group. Throughout this subsection, we shall specialise $\Sigma_{g,N}$ to be the $N$-punctured two-sphere $\mathbb{C}P^1$.  In order for the theory to be conformal, one needs to include in the action a topological Wess--Zumino term with some coefficient $k$ that is referred to as the level, see e.g. \cite{DiFrancesco:1997nk} for a more extensive explanation. Throughout our discussion we 
shall focus on one chiral half of the theory, i.e. we suppress the dependence of vertex operators on $\bar z$. 

\subsubsection{Ward identities and Knizhnik--Zamolodchikov equations}

As a consequence of the equations of motion, the model possesses a holomorphic conserved current $J(z) = -k\, \partial_z g\, g^{-1}$ which takes values in the conformal algebra $\mathfrak{so}(d+1,1)$. Expanding the current as $J(z) = \sum_A t^A J_A(z)$, where $t^A$ denote the dual generators of the
conformal algebra in the fundamental matrix representation, its components satisfy the OPE
\begin{equation}\label{eq::OPE_currents} 
J_A(z) J_B(w) \sim \frac{k\, \kappa_{AB}}{(z - w)^2} + \frac{i f_{AB}{}^C J_C(w)}{z - w} + \text{regular terms}\,,
\end{equation} 
where $\kappa_{AB}$ is the Killing form, and $f_{AB}{}^C$ are the structure constants of the conformal algebra in the basis we chose. From this OPE relation it follows that the modes $J_{A,n}$ of the current generate an affine Kac-Moody algebra at level $k$, and in particular the zero modes $J_{A,0}$ span a copy of the $d$-dimensional conformal algebra. Vertex operators\footnote{Throughout this work, we shall refer to the fields of the 2D CFT as vertex operators to distinguish them from the primary fields of the higher dimensional CFT.} $V(z)$ of the theory are taken to be affine primaries and transform in some representations $\pi_V$ of the zero mode algebra. Their OPEs with the current read
\begin{equation} \label{eq:vertex}
J_A(z) V(w) \sim \frac{t_A^{(V)}}{z-w} V(w) + \text{regular terms}\,,
\end{equation}
where $t_A^{(V)}$ denote the representation matrices of $\pi_V$ (more precisely, they form an anti-representation, as discussed above). We choose the vertex operator $V$ to transform in the representation $\pi = (\Delta,\lambda)$ of a primary field of the higher-dimensional CFT, so that the operators $t^{(V)}_A$ agree with the operators \eqref{eq::X_generator} describing the action of the higher-dimensional conformal generators on a primary.
\smallskip

The current plays a central role in the theory, as the stress tensor of the model can be built from its components through the famous Sugawara construction
\begin{equation}\label{eq::Sugawara}
T(z) = \frac{1}{2(k+h^\vee)} \sum_{A,B} \kappa^{AB} :J_A(z) J_B(z):\,,
\end{equation}
where $h^\vee=d$ is the dual Coxeter number of $\mathfrak{so}(d+1,1)$. For our analysis, it is relevant to consider Ward identities for current insertions. On the sphere, the OPE \eqref{eq:vertex} completely determines
\begin{equation}\label{eq:JWI}
\Big< J(z) \prod_{i=1}^N V_i(z_i)\Big> = \mathcal{L}(z,z_i) \Big< \prod_{i=1}^N V_i(z_i) \Big> \,,
\end{equation} 
where
\begin{equation} \label{eq:Laxgenus0}
\mathcal{L}(z,z_i) = \sum_{i=1}^N \frac{ t^A t_A^{(i)}}{z-z_i} \equiv \sum_A t^A \mathcal{L}_A (z,z_i)\,,
\end{equation}
is an operator that will play a crucial role when discussing the integrable model associated to the theory. A similar Ward identity holds for the case of two current insertions, which can be derived using both of the OPEs \eqref{eq::OPE_currents} and \eqref{eq:vertex}. Thanks to the Sugawara construction \eqref{eq::Sugawara}, this allows to write the Ward identity for the stress tensor insertion in terms of the operators $\mathcal{L}_A (z,z_i)$ just introduced. For the case of the WZNW model on the sphere, the resulting expression is particularly simple
\begin{equation}\label{eq::T-Lax}
  \Big\langle T(z) \prod_{i=1}^N V_i(z_i) \Big\rangle
  = \frac{1}{2(k+h^\vee)}\, \kappa^{AB} \mathcal{L}_A (z,z_i) \mathcal{L}_B (z,z_i) \Big\langle \prod_{i=1}^N V_i(z_i) \Big\rangle \ .
\end{equation}
On the other hand, the stress tensor has a geometric meaning: when inserted in correlation functions, it implements changes of the moduli of the surface $\Sigma_{g,N}$. Under an infinitesimal deformation induced by a coordinate transformation $z\rightarrow z+\varepsilon(z,\bar{z})$, described by a Beltrami differential $\mu^{LB}=\bar{\partial}\varepsilon$, correlation functions change as
\begin{equation}\label{eq:T-moduli}
  \delta_\mu \Big\langle \prod_{i=1}^N V_i(z_i) \Big\rangle
  =\frac{1}{2\pi i} \int_\Sigma dz\wedge d\bar{z}\, \mu^{LB}(z,\bar z) \Big\langle T(z) \prod_{i=1}^N V_i(z_i) \Big\rangle \ .
\end{equation}
Combining \eqref{eq::T-Lax} and \eqref{eq:T-moduli} gives rise to a connection over the moduli space of the surface with respect to which the WZNW correlators are horizontal. In the genus zero case of this subsection, the only surface moduli are the puncture locations (i.e. the insertion points $z_i$). The resulting Knizhnik--Zamolodchikov (KZ) connection $\nabla$ has the components
\begin{equation}\label{eq::KZ}
    \nabla_i=\partial_i - \frac{1}{k+h^\vee}\Ham_i \,, \qquad \Ham_i=\sum_{j \neq i=1}^N\frac{\kappa^{AB}t_A^{(i)} t_B^{(j)}} {z_i - z_j}\ .
\end{equation}
The associated horizontality conditions $\nabla_j \langle\prod_{i=1}^N V_i(z_i)\rangle= 0\,, j=1,\dots,N$, for the correlators are the famous Knizhnik--Zamolodchikov equations \cite{Knizhnik:1984nr}, for which an extensive solution theory has been developed, see \cite{DiFrancesco:1997nk} for references.

\subsubsection{Critical level limit and the Gaudin model}
\label{Subs::Critical level limit and the Gaudin model}

The results of the previous subsection indeed hint at a relation to integrability. In order for the KZ 
equations in eq.~\eqref{eq::KZ} to be compatible, the operators $\Ham_i$ must be pairwise commuting, i.e. 
\begin{equation}
  [\Ham_i, \Ham_j] = 0 \,, \qquad i,j = 1, \dots, N \, . 
\end{equation}
It is not difficult to verify this property using the explicit expressions we provided in eq.\ 
\eqref{eq::KZ}. The commuting operators $\Ham_i$ may indeed be recognised as the Hamiltonians of a very 
well-known quantum integrable model which was first written down by Gaudin, \cite{Gaudin:1976sv}. This model 
describes a system of spins located at the positions $z_i$ whose spin-spin interaction $\kappa^{AB}t_A^{(i)} t_B^{(j)}$ decreases with the distance $z_i - z_j$. The coordinates $z_i$ may be regarded as external parameters of the system. Wavefunctions of the Gaudin model are functions of spin configurations of $N$ spins. Given 
$z_i$, the wave functions form a vector space that is obtained by taking the tensor product of the 
individual representations of the underlying symmetry algebra. In the more traditional setup, the spins 
would take values in finite dimensional representations but nothing prevents us from having spins in 
infinite dimensional representations instead. The representations need not be highest weight either -- 
even principal series representations are permitted.
\smallskip

Gaudin noticed that this setup gives rise to an integrable system that possesses as many commuting Hamiltonians as it has degrees of freedom. If the symmetry group is SU$(2)$, a single spin contributes a single degree of freedom, corresponding to the single spin raising operator in the algebra $\mathfrak{su}(2)$. For higher-dimensional conformal groups, this number grows with $d$, e.g. in $d=3$ a single spin in a generic representation contributes four degrees of freedom. This number reduces to three for representations that are associated to scalar primary fields since these admit only three non-trivial raising operators, namely the three translation generators $P_\nu$ of the conformal algebra. Key to the integrable structure is to realise that the family $\mathcal{L}(z,z_i)$ of matrix-valued first order differential operators that we read off in eq. \eqref{eq:Laxgenus0} from insertions of currents in the WZNW model serves as a Lax matrix for the Gaudin model. Using standard methods from the theory of integrable systems, one can use the components $\mathcal{L}_A$ to build a collection of Hamiltonians, depending on the insertion points $z_i$ and on a spectral parameter $z$,
\begin{equation}\label{eq::Hitchin_Hamiltonians}
\mathcal{H}_{(p)}\left(z,z_i\right)=\kappa_{(p)}^{A_1 \cdots A_p} \mathcal{L}_{A_1} \cdots \mathcal{L}_{A_p} + \dots\ .
\end{equation}
The dots on the right hand side of the expression represent possible `quantum corrections' that involve a 
smaller number of Lax matrix components compared to the term we have written. It is indeed possible to show 
that $\mathcal{H}_{(p)}$ commute \cite{Feigin:1994in}, i.e.
\begin{equation}
    [\mathcal{H}_{(p)}(z, z_i),\mathcal{H}_{(q)}(z^\prime, z_i)] = 0\,,
\end{equation}
for all $p,q=2, \dots$ and $z,z^\prime \in \mathbb{C}$. Moreover, the Hamiltonians also commute with the symmetry generators,   
\begin{equation} 
[\sum_{j=1}^N t_A^{(j)},\mathcal{H}_{(p)}(z,z_i)] = 0\ .
\end{equation} 
This implies that the Hamiltonians can be restricted to act on the space of invariants $(\pi_1\otimes\dots\otimes\pi_N)^G$ under the diagonal action of $G$. Due to their commutativity, the Hamiltonians $\mathcal{H}_{(p)}$ provide us with several families of commuting operators, of which only a finite number is independent. There are many ways to extract these commuting operators, such as, for example, taking residues at the insertion points $z_i$ on the surface $\Sigma$. In the case of the quadratic Hamiltonian $\mathcal{H}_{(2)}$, which is associated to the stress tensor insertion \eqref{eq::T-Lax} in the WZNW model, this procedure recovers the operators $\Ham_i$ entering the KZ connection \eqref{eq::KZ}.
\smallskip

Before concluding this section, let us make more precise the relation between WZNW correlation functions and wavefunctions of the Gaudin model. When comparing the two, the main difference lies in the fact that in the former the insertion points $z_i$ are dynamical, while in the latter they are fixed. This is evident in the KZ equations through the presence of the derivatives $\partial_i$, in addition to the terms containing the Gaudin Hamiltonians. In order to descend from correlation functions to the wavefunctions, one therefore has to ``freeze'' their dependence on the insertion points $z_i$. Intuitively, one should thus make the derivative term in the KZ equation be subdominant compared to the rest. This can be achieved by taking the so-called critical level limit of the model, where we send $k \to - h^\vee$. This limiting process is somewhat singular, and to make it precise, one can introduce a small parameter $\epsilon = k + h^\vee$ and multiply the KZ equation by this parameter to obtain
\begin{equation} 
\left( \epsilon \partial_i - \Ham_i \right) \Psi(z_i) = 0 \ .
\end{equation}
Here we have written $\Psi(z_i)$ to denote the WZNW correlation functions, i.e. the solutions to the KZ differential equations. We then look for solutions of the form 
\begin{equation}
\Psi(z_i) = e^{\frac{1}{\epsilon} S(z_i)} \psi(z_i)\ .
\end{equation} 
Insertion into the KZ equation then gives, in the $\epsilon\to 0$ limit,
\begin{equation} \label{eq:Gaudineveq}
\Ham_i \psi(z_i) =  E_i \psi(z_i)   \quad \textrm{ where }  \quad E_i = \partial_i S \ .
\end{equation}
Hence, the factors $\psi$ that multiply the `semi-classical' factor $\exp (S/\epsilon)$ are joint eigenfunctions of the Gaudin Hamiltonians $\Ham_i$, with the corresponding eigenvalues $E_i$ being derivatives of the function $S$ that captures the ‘semi-classical' dependence of the WZNW block. These eigenvalues depend on the parameters of the setup, e.g. on the choice of vertex operators $V_i$ and their insertion points $z_i$.

\subsection{WZNW models at higher genus}

Let us now adapt the discussion of the previous subsection to the case where the surface on which the WZNW model and the associated integrable system are defined is a Riemann surface of higher genus. As on the sphere, the integrable system we are after arises at the critical level limit of the WZNW model, and its Lax matrix $\mathcal{L}$ is given by the differential operator encoding the insertion of a current in the correlation function of vertex operators. Furthermore, the quadratic Hamiltonian $\mathcal{H}_{(2)}$ can be read off from the stress tensor insertion in the $2d$ CFT. The current and stress tensor Ward identities are thus the objects we are after in our presentation of the WZNW model.
\smallskip

We will not discuss here the higher order Hamiltonians of the integrable model, as they are not needed in order to connect with the results obtained for conformal blocks in the previous section, where we restricted to the quadratic Casimirs for simplicity. For more details on the theory of quantum Hitchin systems, and references to the relevant literature, one may refer to \cite{Etingof:2024swh}.
\medskip

In our presentation, we choose to first focus on the genus one case of the torus, and then explain the extension to any Riemann surface. The torus is the simplest example of a higher genus surface, and also the most studied. It is worth discussing it separately from the case of arbitrary genus as it allows us to showcase the main features that distinguish the higher genus cases from that of the sphere while keeping the notation rather explicit. Before moving into the details however, let us briefly anticipate such features.
\medskip

The local properties of the WZNW model do not depend on the choice of Riemann surface, and thus remain the same as on the sphere. In particular, the OPE relations \eqref{eq::OPE_currents} and \eqref{eq:vertex} still hold, in any choice of local holomorphic coordinate, and so does the Sugawara construction of the stress tensor. The number of moduli that characterise the surface increases to $3g-3+N$ at higher genus (for $2g-2+N>0$), but the stress tensor still encodes how their variation affects correlation functions through the relation \eqref{eq:T-moduli}, which is general.
\smallskip

The main new feature at higher genus is that, in order to express the insertion of a current in correlation functions as a differential operator, we need to consider \textit{twisted correlation functions}. A correlation function with a current insertion $J(z)$ is a 1-form in $z$, as $J(z)$ is a primary of holomorphic conformal weight one. On the sphere, such a 1-form can be reconstructed just from its singularities, i.e. from the OPE, but this is no longer true on higher genus surfaces, where there exist global holomorphic 1-forms. The additional information is encoded in the integrals of the 1-form along the a-cycles of the surface, which in our case correspond to the contribution of the current zero modes to the correlator.

\smallskip
In the current Ward identities for usual (untwisted) correlation functions, these zero-mode insertions would thus remain as a residual contribution from the current.
To overcome this problem, Bernard \cite{Bernard:1987df,Bernard:1988yv} had the idea to introduce a $G$-bundle on the Riemann surface defined such that the fields of the model get twisted by a group element each time they cross an $a$-cycle of the surface. The correlation functions then also depend on these $g$ twists, which makes them more complicated, but at the same time it allows us to write the zero mode insertions as a Lie derivative, and completely express the current insertion as a differential operator $\mathcal{L}$.

\subsubsection{WZNW models on the torus}
\label{Ss::genus_1_integrable_model}

In this section, we review the Lax connection and the quadratic Hamiltonians of the genus one Hitchin integrable system through the connection with the WZNW model on the torus. As already anticipated, these differential operators can be read off from the $2d$ CFT by writing the current and stress tensor Ward identities for twisted correlation functions of the model. In our presentation, we will mostly follow \cite{Bernard:1987df}.

\medskip
In view of the generalisation to arbitrary genus of the next section, it is convenient to think of the torus as the annulus $|q|\leq|z|\leq 1$ in the complex plane, with the identification $z\sim qz$, $q=e^{2\pi i\tau}$. On the other hand, the formulas we are about to write become simpler if we switch to the coordinate $w\in\mathbb{C}/(\mathbb{Z}+\tau\mathbb{Z})$, with $z=e^{2\pi i w}$, as this is a common choice at genus one. Operators in the two coordinates are related as
\begin{equation}
V_i(w)=(2\pi i z)^{h_i}\,V_i(z)\,,\qquad J(w)=2\pi i z\,J(z)\,,\qquad T(w)=(2\pi i z)^2\,T(z)\ .
\end{equation}
Note that we transform $T$ as a quadratic differential, $T(w)\,dw^2=T(z)\,dz^2$, without the Schwarzian term $\pi^2c/6$ (here, $c$ is the central charge of the $2d$ CFT). Our $T(w)$ thus differs by this constant from the usual stress tensor on the torus.
\smallskip

At genus one, twisted correlation functions are easy to write explicitly, thanks to the property that Euclidean correlators can be expressed as traces over the Hilbert space $\mathcal{H}$ of the theory. Given a group element $g=\exp{\xi}, \;\xi\in \mathfrak{g}$, the corresponding (unnormalised) twisted correlation functions read
\begin{equation}\label{eq::genus1_correlator_def}
\mathcal{G}_N(w_i,g,\tau)\equiv\tr_\mathcal{H}\left(V_1(w_1)\dots V_N(w_N)\, g\, q^{L_0}\right)\,,
\end{equation}
where $L_0=\frac{1}{2\pi i}\oint zT(z)dz$ is the zero mode of the stress tensor, and $q^{L_0}$ implements the translation $w\rightarrow w+\tau$ along the b-cycle, $q^{L_0}V_i(w)q^{-L_0}=V_i(w+\tau)$.
\smallskip

The twist element $g$ defines a holomorphic $G$-bundle on the torus: vertex operators, and thus correlation functions, are periodic under $a$-cycle translations $w_i\to w_i+1$, while along the $b$-cycle, $w_i\to w_i+\tau$, they pick up the action of $g$
\begin{equation}
  \mathcal{G}_N(\dots,w_{i-1},w_i+\tau,w_{i+1},\dots;g,\tau)=e^{-\xi^A t_A^{(i)}}\,\mathcal{G}_N(\dots,w_{i-1},w_i,w_{i+1},\dots;g,\tau)\,,
\end{equation}
as can be explicitly checked from the definition \eqref{eq::genus1_correlator_def} by commuting the vertex operators through the trace. The covariance property of the correlator under a change of twist $g\to hgh^{-1}, \,h=\exp \nu$ gives the global Ward identity for the action of $G$
\begin{equation}\label{eq::WZNW_torus_global_Ward}
  \mathcal{G}_N(w_i,hgh^{-1},\tau)  = e^{-\sum_{i=1}^N\nu^At_A^{(i)}}\mathcal{G}_N(w_i,g,\tau)\ .
\end{equation}
Using the commutation relations of $J(w)$, one can then derive the Ward identities for a current insertion
\begin{equation}\label{torus_Ward_general}
\begin{split}
    \tr\left(J_A(w)\,V_1(w_1)\dots V_N(w_N)\, g\, q^{L_0}\right) &=\\[1ex]
    2\pi i\left(-R_A +\sum_{i=1}^{N}\Omega(w-w_i,g,\tau)_A{}^B \,t_B^{(i)}\right)&\mathcal{G}_N(w_i,g,\tau)\ .
\end{split}
\end{equation}
Here, $R_A$ is, as in Section \ref{Subs::graph_Casimirs}, the right translation on the group manifold of the twist element
\begin{equation}
    R_A\, \mathcal{G}_N(w_i,g,\tau) \equiv \frac{d}{ds}\Big|_{s=0}\mathcal{G}_N(w_i,g \,e^{-st_A},\tau)\,,
\end{equation}
while $\Omega$ is the component of a one-form valued in $\text{End}({\mathfrak{g}})$, given by
\begin{equation}\label{Elliptic_kernel}
    \Omega(w,g,\tau)=\frac{1}{e^{2\pi i w}-1}+\sum_{n=1}^\infty \left(\frac{q^n}{e^{-\text{ad}\,\xi}-q^n}e^{-2\pi i n w}-\frac{q^n}{e^{\text{ad}\,\xi}-q^n}e^{2\pi i nw}\right)\ .
\end{equation}
The notation $\Omega_A{}^B$ in \eqref{torus_Ward_general} should be read as $\kappa(t_A,\Omega \,t^B$). The Lie derivative term in \eqref{torus_Ward_general} is the one encoding the insertion of the zero modes $J_{A,0}=\frac{1}{2\pi i}\oint J_A(z)dz$ of the current in the correlation function. As already anticipated, the reason that led Bernard \cite{Bernard:1987df} to consider twisted correlation functions was precisely to be able to write this zero mode contribution as a derivative of the correlator with no current insertion.
\smallskip 

In analogy to the case of thermal correlation functions, it is possible (and customary in the integrability literature) to use the covariance \eqref{eq::WZNW_torus_global_Ward} under a change of twist to restrict $\xi$ to the Cartan subalgebra, i.e. $\xi=\sum_{a=1}^r\mu_a H_a, \;r\equiv\operatorname{rank}(G)$. This reduces the global Ward identities \eqref{eq::WZNW_torus_global_Ward} to just the Cartan elements (here written in infinitesimal form)
\begin{equation}\label{eq::torus_Cartan_Ward}
    \sum_{i=1}^N H_a^{(i)} \,\mathcal{G}_N(w_i,g=e^{\mu\cdot H},\tau)=0\,, \qquad a=1,\dots,r\,,
\end{equation}
but allows to write in a simple way the translation $R_A$ on the group manifold. In the Cartan-Weyl basis, we have
\begin{equation}
\begin{split}
      R_a\,\mathcal{G}_N(w_i,e^{\mu\cdot H},\tau)&=-\partial_{\mu_a}\mathcal{G}_N(w_i,e^{\mu\cdot H},\tau)\,,\\[1ex]
      R_\alpha \,\mathcal{G}_N(w_i,e^{\mu\cdot H},\tau)&=-\frac{\sum_{i=1}^N e_{\alpha}^{(i)}}{1-e^{-\alpha\cdot\mu}}\mathcal{G}_N(w_i,e^{\mu\cdot H},\tau)\ .
\end{split}
\end{equation}
Specialising also \eqref{Elliptic_kernel}, we get only the following non-vanishing components
\begin{equation*}
\begin{split}
    \Omega_{H}{}^H(w,e^{\mu\cdot H},\tau)&=\frac{1}{e^{2\pi i w}-1}+\sum_{n=1}^\infty \frac{q^n}{1-q^n}\left(e^{-2\pi i nw}-e^{2\pi i nw}\right)=\frac{1}{2\pi i}\rho(w;\tau)-\frac12\,,\\[2ex]
    \Omega_\alpha{}^\alpha(w,e^{\mu\cdot H},\tau)&=\frac{1}{e^{2\pi i w}-1}+\sum_{n=1}^\infty \left(\frac{q^n}{e^{\alpha\cdot\mu}-q^n}e^{-2\pi i nw}-\frac{q^n}{e^{-\alpha\cdot\mu}-q^n}e^{2\pi i nw}\right)\\
    &=\frac{1}{2\pi i}\sigma_{-\alpha\cdot\mu}(w;\tau)-\frac{1}{1-e^{-\alpha\cdot\mu}}\,,
\end{split}
\end{equation*}
where we have introduced the functions
\begin{equation}
    \sigma_\eta (w;\tau)=\frac{\Theta(\frac{i\eta}{2\pi}+w;\tau)\Theta'(0;\tau)}{\Theta(\frac{i\eta}{2\pi};\tau)\Theta(w;\tau)}\,, \qquad \rho(w;\tau)=\frac{\Theta'(w;\tau)}{\Theta(w;\tau)}\,,
\end{equation}
and $\Theta(w;\tau)$ denotes the Jacobi theta function.\footnote{The convention we use for the definition of the theta function is
\begin{equation}
    \Theta(w;\tau)=\sum_{n=-\infty}^\infty (-1)^n e^{\pi i\tau(n+\frac12)^2}e^{2\pi iw(n+\frac12)}\ .
\end{equation}} Overall, the Ward identities can thus be rephrased as (dropping terms that are zero due to global Ward identities \eqref{eq::torus_Cartan_Ward})
\begin{equation}
    \tr\left(J(w)\,V_1(w_1)\dots V_N(w_N)\, e^{\mu\cdot H}\, q^{L_0}\right) =\mathcal{L}(w,w_i,\mu_a,\tau) \,\mathcal{G}_N\,,
\end{equation}
where
{\small\begin{equation}\label{eq::genus_1_Lax}
    \mathcal{L}\left(w , w_i,\mu_a, \tau\right)=\sum_{a=1}^r H_a \left(2\pi i\,\partial_{\mu_a}+\sum_{i=1}^N \rho(w-w_i ; \tau)H_a^{(i)}\right)+\sum_{\alpha\in R} e_\alpha \left(\sum_{i=1}^N \sigma_{\alpha\cdot\mu}(w-w_i ; \tau) e_{-\alpha}^{(i)}\right)\ .
\end{equation}}

As in the case of the WZNW model on the sphere, the differential operator $\mathcal{L}$ can be regarded as a Lax matrix for a Hitchin integrable system, now defined on the punctured torus. In particular, one can build a collection of commuting Hamiltonians as
\begin{equation}
\mathcal{H}_{(p)}\left(w, w_i ; \tau\right)=\kappa_{(p)}^{A_1 \cdots A_p} \mathcal{L}_{A_1} \cdots \mathcal{L}_{A_p} + \dots \,,
\end{equation}
where, as before, $\kappa_{(p)}$ is a conformally invariant tensor of degree $p$, and the $\dots$ on the right hand side of the expression represent possible quantum corrections. These Hamiltonians commute also with the generators $\sum_{i=1}^N H_a^{(i)}$ of the global Ward identities \eqref{eq::torus_Cartan_Ward}, and can thus be restricted to act on invariants.
\smallskip

The existence of such a family of commuting operators is ensured by the theory of quantum Hitchin systems (see e.g. \cite{Etingof:2024swh, Frenkel:2005pa, Nekrasov:1995nq}), but completely determining their expressions by fixing the quantum correction terms is a non-trivial task\footnote{For the choice $\mathfrak{g}=\mathfrak{so}(6,\mathbb{C})\simeq \mathfrak{sl}(4,\mathbb{C})$ that connects to the theory of $4d$ thermal blocks, explicit formulas for the higher order Hamiltonians can be found in \cite{Rubtsov2009}. We thank Sylvain Lacroix for pointing us to this reference.}. As already mentioned, however, the simplest case of the quadratic Hamiltonian, which we restrict to, can be obtained from the critical level limit of the stress tensor Ward identity in the WZNW model
\begin{equation}
    2(k+h^\vee) T(w)\underset{k\rightarrow -h^\vee}{\longrightarrow} \mathcal{H}_{(2)}\,,
\end{equation}
where the stress tensor here stands for the differential operator obtained after its insertion in the correlation function of vertex operators. In this way one gets \cite{Bernard:1987df,Etingof:1993lame}
\begin{equation}\label{eq:WZNW_torus_quadratic_hamiltonian}
    \Pi\,\mathcal{H}_{(2)}\Pi^{-1}=\kappa_{(2)}^{AB} \mathcal{L}_{A}\mathcal{L}_{B}-4\pi^2 K_G\,,
\end{equation}
where $K_G=-h^\vee\dim G/12$ is the constant that has already appeared in \eqref{eq::D2_explicit}, and we have conjugated the Hamiltonian by the factor
\begin{equation}\label{eq:Pi_factor}
    \Pi(\mu;\tau)=\delta(\mu)\prod_{n=1}^\infty(1-q^n)^r\prod_{\alpha\in R}(1-q^ne^{\alpha\cdot\mu})\,,
\end{equation}
with $\delta(\mu)$ as defined in \eqref{eq::weyl_denominator}. Conjugation in this case allows to remove the quantum correction terms that otherwise would be present, up to a constant shift.
\smallskip

On the torus, by combining the stress tensor Ward identities with the relation \eqref{eq:T-moduli} one gets the Knizhnik--Zamolodchikov-Bernard (KZB) connection that generalises the KZ connection to the genus one setting. Compared to the latter, it has an additional component along the modulus $\tau$ of the surface\footnote{Note that the KZB connection written here acts on the rescaled correlators $\Pi\mathcal{G}_N$.} \cite{Falceto,Falceto1994,Felder}
\begin{equation}
    \nabla_\tau = \partial_\tau - \frac{1}{k+h^\vee}\Ham_0(w_i,\mu,\tau)\,, \qquad \nabla_i=\partial_i-\frac{1}{k+h^\vee}\Ham_i(w_i,\mu,\tau)\,,
\end{equation}
and, naturally, the expressions for the operators $\Ham_0,\Ham_i$ involve now (quasi-)doubly-periodic functions rather than rational ones
\begin{equation}
\begin{split}
\Ham_0(w_{i},\mu;\tau)&=\sum_{a=1}^r i\pi\,\partial_{\mu_a}^2 - \frac12\sum_{i=1}^N \sum_{j=1}^N \bigg(\sum_{\alpha\in R}\partial_\eta\sigma_\eta(w_i-w_j;\tau)\big|_{\eta=\alpha\cdot\mu}e_{\alpha}^{(i)} e_{-\alpha}^{(j)}\\
&\qquad-\frac{1}{4\pi i}\sum_{a=1}^r \left(\rho(w_i-w_j;\tau)^2+\rho^\prime(w_i-w_j;\tau)\right)H_a^{(i)}H_a^{(j)}\bigg)+i\pi K_G\,,\\[1ex]
\Ham_i(w_{j},\mu;\tau)&=\sum_{a=1}^r H_a^{(i)}2\pi i\,\partial_{\mu_{a}}+\sum_{\substack{j=1\\j\neq i}}^{N}\bigg(\sum_{\alpha\in R}\sigma_{\alpha\cdot\mu}(w_i-w_j;\tau)e_\alpha^{(i)} e_{-\alpha}^{(j)}\\[-1ex]
    &\qquad\qquad+\sum_{a=1}^r \rho(w_i-w_j;\tau)H_a^{(i)}H_a^{(j)}\bigg)\ .
\end{split}
\end{equation}
Commutativity of the integrable Hamiltonian $\mathcal{H}_{(2)}(w,w_i;\tau)$ can be rephrased as flatness of the KZB connection, as the operators $\Ham_0,\Ham_i$ are obtained from $\Pi\mathcal{H}_{(2)}\Pi^{-1}$ by integrating it in $w$ along the surface. Our claim in Section~\ref{S:Hitchin} is that the differential operators appearing in the quadratic Casimir equations for the thermal blocks can also be derived from $\mathcal{H}_{(2)}$.

\subsubsection{WZNW models at arbitrary genus}
\label{Ss::genus_g_integrable_model}

We present here the minimal elements we need of the quantum Hitchin system on a Riemann surface of arbitrary genus. The discussion of the previous sections is recovered as a special case of this general construction. As before, we present the integrable system by looking at the critical level limit of a WZNW model defined on the same $2d$ surface.
\smallskip

Following \cite{Bernard:1988yv,Ivanov:1994ab}, we describe the genus $g$ surface, with its $3g-3$ complex moduli, via a Schottky parametrisation. Before discussing formulas for correlation functions of the WZNW model on the surface, we briefly recall the essential points of the Schottky parametrisation of Riemann surfaces. This will also serve the purpose of setting up the required notation.
\medskip

\textbf{Schottky parametrisation of Riemann surfaces}

\medskip
In the Schottky parametrisation, a compact Riemann surface is described as a quotient of the Riemann sphere $\mathbb{C}P^1$ by a discrete subgroup $\SchottkyG \subset\text{PSL}(2,\mathbb{C})$, called Schottky group. The elements $\gamma$ of $\text{PSL}(2,\mathbb{C})$ are the M\"obius transformations $z\mapsto\gamma(z)$, usually parametrised as
\begin{equation}
    \gamma(z)=\frac{az+b}{cz+d}\,, \qquad a,b,c,d\in\mathbb{C}\,, \quad ad-bc=1\ .
\end{equation}
In this setting, one focuses in particular on the subclass of so-called loxodromic M\"obius transformations $\gamma$, which have an attracting fixed point $P_\gamma$ and a repelling one $P^\prime_\gamma$, defined as $P_\gamma:=\lim_{n\to\infty}\gamma^nz$, $P^\prime_\gamma:=\lim_{n\to\infty}\gamma^{-n}z$ for any $z$ not a fixed point. These transformations admit an alternative parametrisation, which will prove useful later on, given in terms of their fixed points $P_\gamma,P^\prime_\gamma$ and a multiplier $q_\gamma,\,0<|q_\gamma|< 1$, such that
\begin{equation}
    \frac{\gamma(z)-P_\gamma}{\gamma(z)-P^\prime_\gamma}=q_\gamma\frac{z-P_\gamma}{z-P^\prime_\gamma}\ .
\end{equation}
To each (loxodromic) M\"obius transformation $\gamma$ we can associate, in many different ways, two circles $a_\gamma,a^\prime_\gamma$ bounding two disjoint open disks $D_\gamma,D_{\gamma}^\prime$ on the Riemann sphere such that $\gamma$ maps $a_\gamma$ to $a_\gamma^\prime$, and the exterior\footnote{The exterior of $a_\gamma$ is the open disk bounded by $a_\gamma$ that contains $a_\gamma^\prime$, while its interior is $D_\gamma$.} of $a_\gamma$ to the interior of $a^\prime_\gamma$. Given a set of $g$ M\"obius transformations $\gamma_j,\,j=1,\dots,g$, whose circles can be chosen so that the corresponding $2g$ disks are all disjoint, its Schottky group is defined as $\SchottkyG =\langle\gamma_1,\dots,\gamma_g\rangle$, i.e. the set of all transformations obtained by composing positive and negative powers of the $\gamma_j$'s. By taking the quotient $\Sigma_g=(\mathbb{C}P^1\setminus \Lambda)/\SchottkyG $, where $\Lambda$ is the limit set of $\SchottkyG $, we obtain a Riemann surface of genus $g$. Through this relation, the space $\mathbb{C}P^1\setminus \Lambda$ is a covering space for the Riemann surface, which we will refer to as Schottky cover. When writing formulas for the WZNW model below, we will always work with coordinates on this cover.
\smallskip

\begin{figure}[ht]
\centering
\begin{tikzpicture}[
    line width=0.8pt,
    lab/.style={font=\footnotesize},
    fp/.style={font=\scriptsize},
    acyc/.style={line width=1.3pt, postaction={decorate}, decoration={markings,
        mark=at position 0.62 with {\arrow{Stealth[length=5pt]}}}},
    bcyc/.style={line width=1.1pt, dash pattern=on 3pt off 2pt, postaction={decorate}, decoration={markings,
        mark=at position 0.55 with {\arrow[solid]{Stealth[length=5pt]}}}},
    glue/.style={thin, black!55, -{Stealth[length=4pt]}}
]

\begin{scope}
  \def\r{0.5}
  \fill[black!8, rounded corners=12pt] (-2.5,-2.0) rectangle (2.5,2.0);
  \foreach \s/\j in {-1/1, 1/2}{
    \coordinate (c\j)  at (\s*1.3, 0.9);
    \coordinate (cp\j) at (\s*1.3,-0.9);
    \fill[white] (c\j) circle (\r) (cp\j) circle (\r);
    \node[fp] at ($(c\j)+(0,0.12)$)  {$\times$}; \node[fp] at ($(c\j)+(0,-0.15)$)  {$P'_{\gamma_\j}$};
    \node[fp] at ($(cp\j)+(0,0.12)$) {$\times$}; \node[fp] at ($(cp\j)+(0,-0.15)$) {$P_{\gamma_\j}$};
    \draw (cp\j) circle (\r);
    \draw[acyc] (c\j) ++(90:\r) arc[start angle=90, end angle=-270, radius=\r];
    \node[lab, anchor=south] at ($(c\j)+(0,\r)$)  {$a_{\gamma_\j}$};
    \node[lab, anchor=north] at ($(cp\j)+(0,-\r)$) {$a'_{\gamma_\j}$};
    \coordinate (z\j)  at ($(c\j)+(270-\s*40:\r)$);
    \coordinate (gz\j) at ($(cp\j)+(90+\s*40:\r)$);
    \draw[bcyc] (z\j) to[out=270-\s*40, in=90+\s*40] (gz\j);
    \fill (z\j) circle (1.4pt); \fill (gz\j) circle (1.4pt);
    \node[lab] at ($(\s*1.3,0)+(-\s*0.72,0)$) {$b_{\j}$};
  }
  \draw[glue] ($(c1)+(205:\r+0.07)$) to[bend right=40] node[fp, midway, left, text=black!60] {$\gamma_1$} ($(cp1)+(155:\r+0.07)$);
  \draw[glue] ($(c2)+(-25:\r+0.07)$) to[bend left=40] node[fp, midway, right, text=black!60] {$\gamma_2$} ($(cp2)+(25:\r+0.07)$);
\end{scope}

\begin{scope}[xshift=6.2cm, scale=0.8, every node/.append style={transform shape=false}]
  \draw[use Hobby shortcut, closed=true]
     (-0.75,0.42) .. (0,0.5) .. (0.75,0.42) .. (1.55,0.85) .. (2.45,0.92) .. (3.25,0)
     .. (2.45,-0.92) .. (1.55,-0.85) .. (0.75,-0.42) .. (0,-0.5) .. (-0.75,-0.42)
     .. (-1.55,-0.85) .. (-2.45,-0.92) .. (-3.25,0) .. (-2.45,0.92) .. (-1.55,0.85);
  \foreach \s/\j in {-1/1, 1/2}{
    \draw (\s*2.35,0) ellipse (0.5 and 0.3);
    \draw[bcyc] (\s*2.35,0) ++(0,-0.6) arc[start angle=-90, end angle=270, x radius=0.82, y radius=0.6];
    \node[lab] at (\s*1.3,0) {$b_{\j}$};
    \draw[densely dotted, line width=0.6pt] (\s*2.35,0.3) arc[start angle=-90, end angle=90, x radius=0.1, y radius=0.31];
    \draw[acyc, decoration={markings, mark=at position 0.3 with {\arrow{Stealth[length=4pt]}}}] (\s*2.35,0.92) arc[start angle=90, end angle=270, x radius=0.1, y radius=0.31];
    \node[lab, above] at (\s*2.35,0.92) {$a_{\gamma_\j}$};
  }
\end{scope}
\draw[glue] (2.75,0) -- (3.3,0);
\end{tikzpicture}
\caption{Schottky parametrisation of a genus-two surface. Left: the fundamental domain (shaded, extending to $z=\infty$), with the circles $a_{\gamma_j}$ and $a'_{\gamma_j}$ identified by $\gamma_j$, and the b-cycles $b_j$. Right: the resulting surface with its a- and b-cycles.}
\label{fig:schottky}
\end{figure}
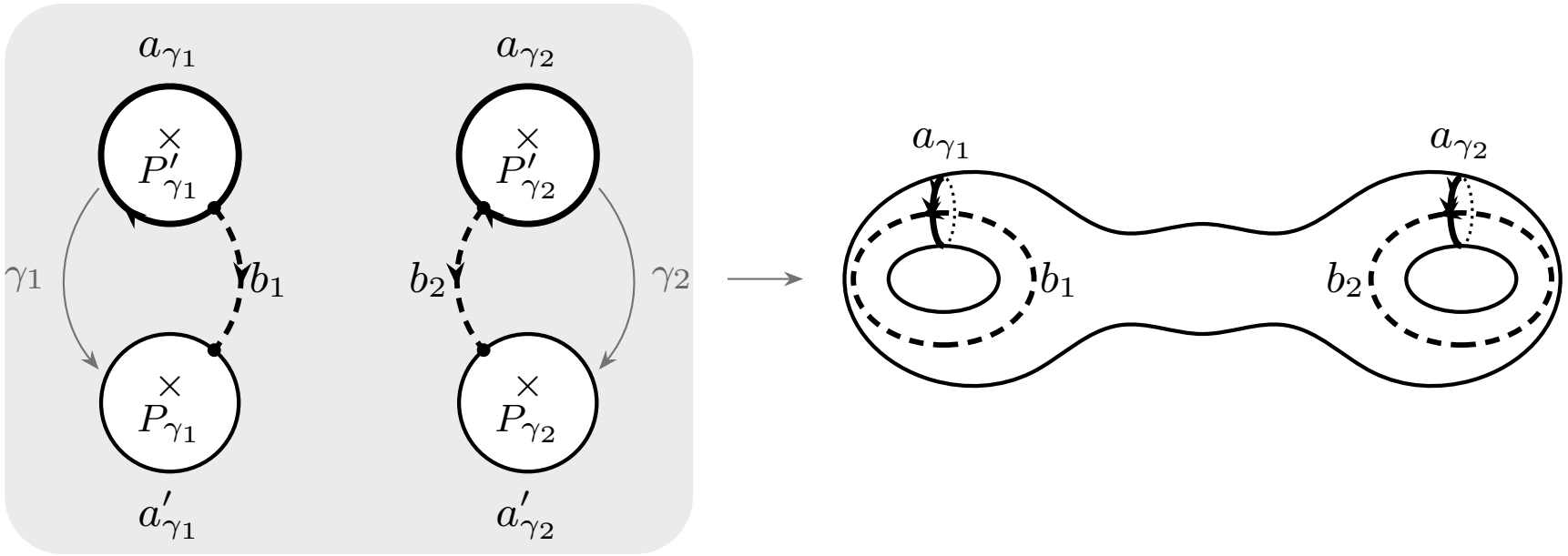

Equivalently, one can imagine removing from $\mathbb{C}P^1$ the disks $D_{\gamma_j},D_{\gamma_j}^\prime$ associated to the Schottky group generators, and then gluing together their boundaries $a_{\gamma_j},a^\prime_{\gamma_j}$ to form a handle by identifying points on the circles through the M\"obius map $\gamma_j$, see Figure~\ref{fig:schottky} for $g=2$. The region $\mathbb{C}P^1\setminus\bigcup_j(D_{\gamma_j}\cup D'_{\gamma_j})$ of the Riemann sphere is called the fundamental domain.

Since Schottky groups conjugated by a M\"obius transformation give the same surface, it is immediate to check that the total number of parameters in the Schottky parametrisation matches the expected $3g-3$ complex moduli for a Riemann surface of genus $g$. As canonical homology basis for $\Sigma_g$ we may choose the $a_{\gamma_j}$ as a-cycles, while, as b-cycles, pairwise non-intersecting paths in the fundamental domain connecting a point $z$ in $a_{\gamma_j}$ to its image $\gamma_j(z)$ in $a^\prime_{\gamma_j}$. In what follows, we will suppose the point $z=\infty$ to be in the fundamental domain, and we will orient the cycles $a_{\gamma_j}$ counter-clockwise with respect to it (i.e.\ with $D_{\gamma_j}$ to their right).

\medskip

\textbf{Genus $g$ Hitchin integrable system from the WZNW model}

\medskip
Like in the case of the torus, when studying the WZNW model on higher genus surfaces, we are interested in considering twisted correlation functions. The addition of the twist is, in fact, what allows us to completely express the insertion of a current in correlation functions of vertex operators as a differential operator, including also the action of the current zero modes
\begin{equation}
    J_{0,j}=\frac{1}{2\pi i}\oint_{a_j}J(z) dz\ ,\quad j=1,\dots, g \ .
\end{equation}
We recall that the differential operator appearing in the current Ward identities plays an important role for us, as it is the Lax operator of the (genus $g$) Hitchin integrable system we are after.
\medskip

To be more precise about the definition of twisted correlation functions, we introduce a particular choice of a flat $G$-bundle on $\Sigma_g$ by fixing the following homomorphism $g_\text{twist}:\pi_1(\Sigma_g)\rightarrow G$
\begin{equation}\label{eq:twisting_map}
    g_\text{twist}(a_j)=e\,, \quad g_\text{twist}(b_j)\equiv g_j\,, \qquad j=1,\dots,g\,, 
\end{equation}
namely we twist only along the b-cycles, with an overall redundancy $hg_\text{twist}h^{-1},\,h\in G$. Exploiting the 1-1 correspondence between the b-cycles and the generators of the Schottky group, we may then alternatively write $g_j=g_\text{twist}(\gamma_j)$, with $g_\text{twist}(\gamma\,\circ\mu)=g_\text{twist}(\gamma)g_\text{twist}(\mu)$. Since $G$ is complex and the transition functions $g_j$ are constants, this flat bundle is in particular holomorphic, and the twists $g_j$ provide local coordinates on an open subset of the moduli space of holomorphic $G$-bundles on $\Sigma_g$.
\smallskip

The holomorphic current and the vertex operators $V_i(z)$ are then twisted as
\begin{equation}
\begin{split}
    \gamma^\prime(z)J^A(\gamma(z))&=\text{Ad}\,g_\text{twist}(\gamma)^A{}_D \,J^D(z)\,,\\
    \gamma^\prime(z)^{h_i}V_i(\gamma(z))&=\eta_i(\gamma)\,e^{-\xi^A_{\text{twist}}(\gamma)\, t_A^{(i)}}V_i(z)\,,
\end{split}
\end{equation}
where the prime denotes the derivative with respect to $z$. In the second line, we have expressed $g_\text{twist}(\gamma)=\exp{\xi_{\text{twist}}(\gamma)}$, and $\eta_i(\gamma)$ is a character of the Schottky group $\SchottkyG $. The OPE relations remain the same as in the genus zero case \eqref{eq::OPE_currents}-\eqref{eq:vertex}. All correlation functions depend on the choice of twist elements $g_j$, modulo the aforementioned redundancy $hg_\text{twist}h^{-1}, \, h=\exp{\nu}$, which translates into the covariance property
\begin{equation}\label{eq::genus_g_WZW_global_Ward}
    \langle V_1(z_1)\dots V_N(z_N)\rangle_{hg_\text{twist}h^{-1}}=e^{-\sum_{i=1}^N\nu^At_A^{(i)}}\langle V_1(z_1)\dots V_N(z_N)\rangle_{g_\text{twist}}\,,
\end{equation}
and, crucially, we may write the action of the current zero modes in a (unnormalised) correlator as
\begin{equation}
    \langle J^A_{0,j}\, V_1(z_1)\dots V_N(z_N)\rangle_{g_\text{twist}}=- R^A_{(j)} \,\langle  V_1(z_1)\dots V_N(z_N)\rangle_{g_\text{twist}}\,,
\end{equation}
where the Lie derivative $R^A_{(j)}$ is acting on the twist element $g_j$.
\smallskip

In order to spell out the Ward identity associated to a current insertion, we introduce two sets of functions. The first is a twisted Poincaré series (here $^\prime$ stands for the derivative)
\begin{equation}\label{eq::Poincare_series}
    \Theta(z,w|g_\text{twist})=\sum_{\gamma\in\SchottkyG }\frac{\gamma^\prime(z)}{\gamma(z)-w}\text{Ad}\,g_\text{twist}^{-1}(\gamma)\ .
\end{equation}
This series converges, except when $z$ is conjugate to $w$, \cite{Bernard:1988yv}. By using the rewriting
\begin{equation}\label{eq::partial_fraction_Moebius}
    \frac{\gamma^\prime(z)}{\gamma(z)-w}=\frac{1}{z-\gamma^{-1}(w)}-\frac{1}{z-\gamma^{-1}(\infty)}\,,
\end{equation}
it is manifest that the series has a simple pole at $z=w$, together with its images $\gamma^{-1}(w)$, and at the images $\gamma^{-1}(\infty)$ of the point at infinity. Furthermore, it is a twisted automorphic 1-form\footnote{A function $f$ is called a \textit{twisted automorphic k-form} if
\begin{equation}
    \gamma^\prime(z)^k f(\gamma(z))=\text{Ad}\,g(\gamma)\,f(z)\,, \quad \forall\gamma\in\SchottkyG \ .
\end{equation}} in $z$. The other series we introduce are specialisations of \eqref{eq::Poincare_series} by fixing $w$ in terms of a particular generator $\gamma_j$
\begin{equation}\label{eq:poincare_series_omega}
    \omega_j(z|g_\text{twist})=\Theta(z,\gamma_j^{-1}(\infty)|g_\text{twist})\,, \qquad j=1,\dots,g\ .
\end{equation}
In terms of these objects, the Ward identities for a current insertion in a twisted correlator read
\begin{equation}
    \qquad\quad\langle J^A(z)\, V_1(z_1)\dots V_N(z_N)\rangle_{g_\text{twist}}=\mathcal{L}_{[g]}^A\langle V_1(z_1)\dots V_N(z_N)\rangle_{g_\text{twist}}\,,
\end{equation}
where
\begin{equation}\label{eq::genus_g_WZW_Ward_identities}
\mathcal{L}_{[g]}^A=\sum_{j=1}^{g}\omega_j(z|g_\text{twist})^A{}_B\,R^B_{(j)}+\sum_{i=1}^N\Theta(z,z_i|g_\text{twist})^A{}_B\,t^B_{(i)}\,,
\end{equation}
see \cite{Bernard:1988yv} for a derivation. Similarly to the cases of genus zero and genus one, this differential operator $\mathcal{L}_{[g]}^A$ may be taken as the Lax matrix for the Hitchin system defined on the Riemann surface on which the WZNW model lives. Reading off the expression for the quadratic Hamiltonian from the stress tensor Ward identity, as we did in the previous sections, one gets, \cite{Ivanov:1994ab,Felder:1996rf},
\begin{equation}\label{eq::genus_g_Hamiltonian}
    \mathcal{H}_{[g]}(z,z_i|g_\text{twist})=\kappa_{AB}\mathcal{L}_{[g]}^A\mathcal{L}_{[g]}^B-if_{ABC}\Theta^{\text{reg}}(z|g_\text{twist})^{BC}\mathcal{L}_{[g]}^A-h^\vee Q (z|g_\text{twist})\,,
\end{equation}
where $f_{ABC}$ are the structure constants of the Lie algebra, and we have introduced the functions
\begin{equation}\label{eq:Theta_reg_and_Q}
\begin{split}
    \Theta^{\text{reg}}(z|g_\text{twist})&=\sum_{\substack{\gamma\in\SchottkyG \\ \gamma\neq 1}}\frac{\gamma^\prime(z)}{\gamma(z)-z}\text{Ad}\,g_\text{twist}^{-1}(\gamma)\,,\\
    Q(z|g_\text{twist})&=\sum_{\substack{\gamma\in\SchottkyG \\ \gamma\neq 1}}
  \frac{\gamma'(z)}{\big(\gamma(z)-z\big)^{2}}\tr_{\mathrm{Ad}}\big(g_\text{twist}^{-1}(\gamma)\big)\ .
\end{split}
\end{equation}
This expression generalises to arbitrary genus the operators $\mathcal{H}_{(2)}$ already discussed at $g=0,1$. The two ``correction" terms (linear and constant in $\mathcal{L}^A)$ present in the genus $g$ expression \eqref{eq::genus_g_Hamiltonian} are clearly absent for $g=0$, as $\Theta^{\text{reg}}$ and $Q$ trivialise, and for $g=1$ they can be removed by conjugation via a specific factor, as already mentioned in the previous section. The same is, however, not generically possible at higher genus, \cite{Ivanov:1994ab}.
\medskip 

\noindent 
\textbf{Specialisation to $g=1$ and comparison with Section \ref{Ss::genus_1_integrable_model}.}
\medskip

Let us briefly comment on the specialisation of the previous discussion to the case of genus one, and show that we reproduce the results of Section \ref{Ss::genus_1_integrable_model}. In order to make contact with the Schottky parametrisation used in the arbitrary genus case, it is convenient to adopt the description of the torus as the annulus $|q|\leq|z|\leq 1$, with $z\sim q z$. This is indeed a genuine Schottky parametrisation of the torus, along the lines of what we discussed above, commonly referred to as the concentric cover. The single Schottky generator needed at genus one here is $\gamma(z)=q z$, with fixed points $P=0,P^\prime=\infty$ and as associated circles $a,a^\prime$ those with $|z|=1$ and $|z|=|q|$, respectively. The only subtlety when comparing to the assumptions we used in writing the genus $g$ results, is that the point $z=\infty$ is not in the fundamental domain $|q|\leq|z|\leq 1$, and furthermore it coincides with one of the fixed points of the Schottky generator. To avoid convergence problems when reducing the genus $g$ formulas to genus one, we should specialise to the concentric cover only after a change of Schottky parametrisation.
\smallskip

The Poincaré series $\Theta(z,w|g_\text{twist})$ as written is not manifestly invariant under a change of Schottky parametrisation. If we define a related series, depending now on a generic reference point $w_0$ (the original series is the specialisation of this one for $w_0=\infty$)
\begin{equation}\label{eq::Poincare_series_v2}
\Theta(z,w;w_0|g_{\rm twist})\equiv\sum_{\gamma\in\SchottkyG }\gamma'(z)\left(\frac{1}{\gamma(z)-w}-\frac{1}{\gamma(z)-w_0}\right)\mathrm{Ad}\,g^{-1}_{\rm twist}(\gamma)\,,
\end{equation}
we can express the change of $\Theta(z,w|g_\text{twist})$ under a change of Schottky parametrisation $z\mapsto \sigma z\equiv \hat{z},\: \sigma \in PSL(2,\mathbb{C})$ as
\begin{equation}
    \Theta(z,w|g_{\rm twist})\,dz=\Theta\big(\hat z,\hat w;\sigma(\infty)\big|\hat g_{\rm twist}\big)\,d\hat z\,,
\end{equation}
where $\hat{g}_\text{twist}(\sigma \gamma\sigma^{-1})=g_\text{twist}(\gamma)$. After the re-parametrisation, the Poincaré series is thus of the more general form \eqref{eq::Poincare_series_v2}, with reference point $\hat{w}_0=\sigma(\infty)$. If we specialise then to the concentric cover, we get, dropping the hats in the notation (here $w_0$ is a point in the annulus)
\begin{equation}
\begin{aligned}
\Theta(z,w; w_0|g_\text{twist})\,dz&=\sum_{n\in\mathbb{Z}}q^n\left(\frac{1}{q^nz-w}-\frac{1}{q^nz-w_0}\right)\text{Ad}\,g_\text{twist}^{-n}\,dz\\
   &=[\Omega(\zeta-\upsilon,g_\text{twist},\tau)-\Omega(\zeta-\upsilon_0,g_\text{twist},\tau)]\,2\pi id\zeta\ .
\end{aligned}
\end{equation}
In the second line, we have moved from the coordinates $z,w$ on the annulus to the torus via $z=\exp 2\pi i \zeta,\, w=\exp 2\pi i \upsilon$, to make contact with Section \ref{Ss::genus_1_integrable_model}. The function $\Omega$ here is the one defined in \eqref{Elliptic_kernel}. From this relation one can also show
\begin{equation}
\begin{aligned}
    \omega(z;w_0|g_\text{twist})\,dz&=\Theta(z,\gamma^{-1}(w_0)|g_\text{twist})\,dz=\\[2mm]
   &=\left[\Omega(\zeta-\upsilon_0,g_\text{twist},\tau)(\text{Ad}\,g_\text{twist}-1)-1 \right]2\pi id\zeta\,,
\end{aligned}
\end{equation}
where we have also adapted the definition of $\omega$ to the choice of reference point $w_0$. Combining these two results, it is then immediate to verify that the Ward identities \eqref{eq::genus_g_WZW_Ward_identities} which hold at arbitrary genus reduce to eq~\eqref{torus_Ward_general} described when discussing the specific case of the torus
\begin{equation*}
\begin{split}
\mathcal{L}_{[g=1]}^A(z) \,dz&=\left(\omega(z;w_0|g_\text{twist})^A{}_B\,R^B+\sum_{i=1}^N\Theta(z,z_i;w_0|g_\text{twist})^A{}_B\,t^B_{(i)} \,\right) dz\\
&=2\pi i\left(-R^A+\sum_{i=1}^N\Omega(\zeta-\upsilon_i,g_\text{twist},\tau)^A{}_B\,t^B_{(i)}\right)\,d\zeta\,,
\end{split}
\end{equation*}
where in the second step we have dropped all the terms depending on the reference point $w_0$ thanks to the infinitesimal version of the global Ward identities \eqref{eq::genus_g_WZW_global_Ward}
\begin{equation}
  \left((1-\text{Ad}\,g_\text{twist})^A{}_B\,R^B +\sum_{i=1}^N t^A_{(i)}\right)\langle V_1(z_1)\dots V_N(z_N)\rangle_{g_\text{twist}}=0\ .
\end{equation}
The other equations which hold for the case of generic genus can be reduced to the torus setting of Section \ref{Ss::genus_1_integrable_model} in a similar way.

\section{Hitchin Integrability of Conformal Blocks} 
\label{S:Hitchin}
 
Combining the material presented in the previous two sections, we are now ready to explicitly demonstrate our main claim: conformal blocks on the higher genus manifolds discussed in Section \ref{S:Sewing Conformally Flat Manifolds} are eigenfunctions, in an appropriate degeneration limit, of the Hitchin integrable systems associated to the WZNW model. For $g=0$, the statement reproduces the result of \cite{Buric:2021ywo} that multipoint blocks are limits of eigenfunctions of the Gaudin model. Instead of matching the functions themselves, the strategy we will use is to match the differential operators that characterise them, namely the Hamiltonians of the integrable models on one side and the Casimir (and vertex) operators on the other. In what follows, we will focus in particular only on the quadratic operators, but the relation is expected to hold in the same limit for the higher order operators as well.
\smallskip

After briefly reviewing the genus zero case in the first subsection, we explain how the results generalise to the higher genus setting. Following the presentation style of the previous sections, we dedicate a separate and more extended discussion to the case of $g=1$, which links the Hitchin system on the torus to the thermal Casimir equations. This case presents some minor differences compared to that of generic genus due to our choice of restricting the twist (both in the integrable model and in the CFT side) to the Cartan slice, and to the specific choice of parametrisation of the torus adopted in Section \ref{Ss::genus_1_integrable_model}.

\subsection{Conformal blocks for genus-zero manifolds}
\label{Subs::genus_0_limiting_procedure}

In this subsection, following \cite{Buric:2021ywo}, we review the limiting procedure that allows one to recover the flat space Casimir equations \eqref{eq::genus_0_Casimirs} starting from the integrable Gaudin model introduced in Section \ref{Subs::Critical level limit and the Gaudin model}. As the Casimir equations depend on the choice of an OPE channel, so does the limiting procedure that we are going to describe.\footnote{Special cases of OPE limits include the so-called bending flow and caterpillar limits that have previously appeared in the mathematical literature, \cite{Chervov:2007dn,Chervov:2009,rybnikov2016cactus}.}
\smallskip

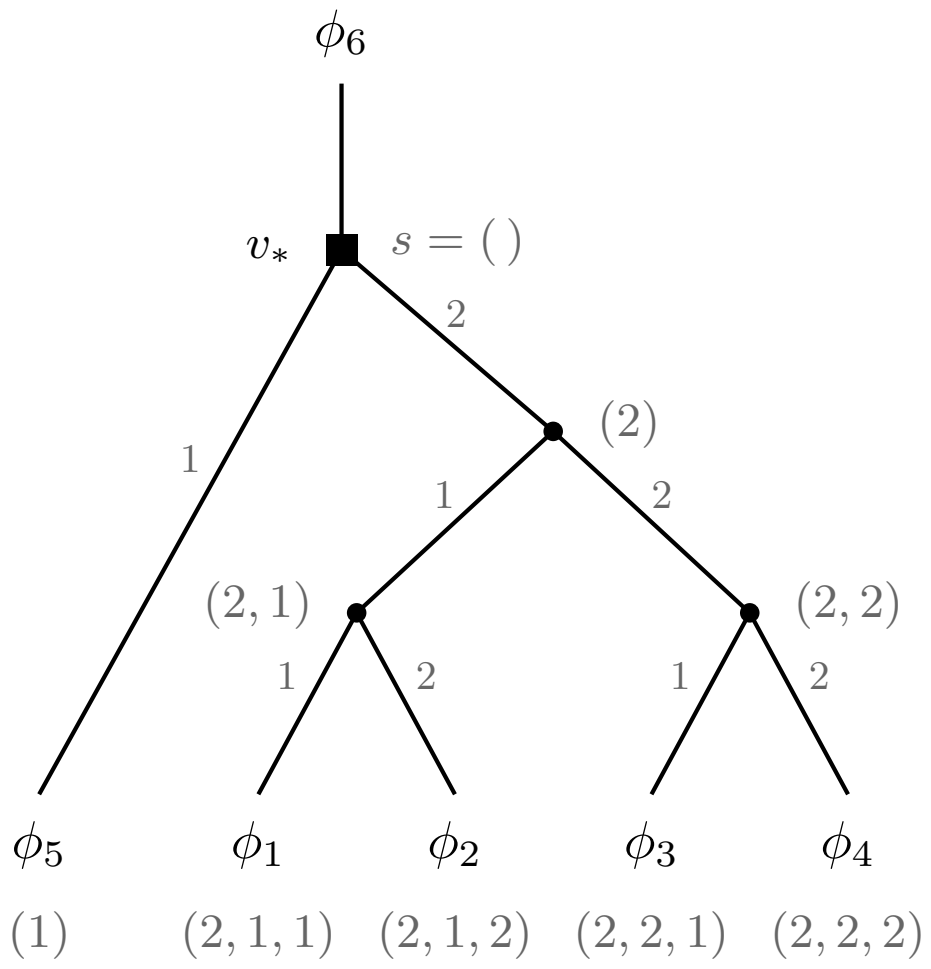
\begin{figure}[ht]
\centering
\begin{tikzpicture}[
    line width=0.8pt,
    vtx/.style={circle, fill, inner sep=1.3pt},
    base/.style={rectangle, fill, inner sep=0pt, minimum size=6pt},
    ext/.style={font=\small},
    lab/.style={font=\footnotesize},
    rule/.style={font=\footnotesize, text=black!60}
]
  \coordinate (r0) at (0,0);      
  \coordinate (r1) at (1.4,-1.2); 
  \coordinate (r2) at (0.1,-2.4); 
  \coordinate (r3) at (2.7,-2.4); 

  \coordinate (l6) at (0,1.1);
  \coordinate (l5) at (-2.0,-3.6);
  \coordinate (l1) at (-0.55,-3.6);
  \coordinate (l2) at ( 0.75,-3.6);
  \coordinate (l3) at ( 2.05,-3.6);
  \coordinate (l4) at ( 3.35,-3.6);

  \draw (r0) -- (l6);
  \draw (r0) -- (l5);
  \draw (r0) -- (r1);
  \draw (r1) -- (r2);  \draw (r1) -- (r3);
  \draw (r2) -- (l1);  \draw (r2) -- (l2);
  \draw (r3) -- (l3);  \draw (r3) -- (l4);

  \foreach \p/\a/\b in {r0/l5/r1, r1/r2/r3, r2/l1/l2, r3/l3/l4}{
    \node[rule, scale=0.85] at ($(\p)!0.4!(\a)+(-0.2,0.06)$) {$1$};
    \node[rule, scale=0.85] at ($(\p)!0.4!(\b)+(0.2,0.06)$) {$2$};
  }

  \foreach \v in {r1,r2,r3} \node[vtx] at (\v) {};
  \node[vtx] at (r0) {}; \node[base] at (r0) {};

  \node[ext, above=1pt] at (l6) {$\phi_6$};
  \foreach \l/\i in {l5/5, l1/1, l2/2, l3/3, l4/4}
    \node[ext, below=1pt] at (\l) (n\i) {$\phi_{\i}$};

  \node[lab, anchor=east]  at ($(r0)+(-0.18,0)$)  {$v_*$};
  \node[rule, anchor=west] at ($(r0)+(0.18,0.05)$) {$s=(\,)$};
  \node[rule, anchor=west] at ($(r1)+(0.15,0.05)$) {$(2)$};
  \node[rule, anchor=east] at ($(r2)+(-0.15,0.05)$) {$(2,1)$};
  \node[rule, anchor=west] at ($(r3)+(0.15,0.05)$) {$(2,2)$};

  \foreach \i/\s in {5/{(1)}, 1/{(2,1,1)}, 2/{(2,1,2)}, 3/{(2,2,1)}, 4/{(2,2,2)}}
    \node[rule, below=0pt] at (n\i.south) {$\s$};
\end{tikzpicture}
\caption{Plane representation of the snowflake channel of Figure~\ref{fig:6pt_channels}, with $\phi_6$ as reference leg. Grey labels give the sequences $s^v$ of the vertices and $s^i$ of the external legs ($1$: down to the left, $2$: down to the right).}
\label{fig:plane-tree}
\end{figure}

In order to encode the information about a particular choice of a channel, we represent the associated tree OPE diagram via a plane (or ordered) representation.
 We pick an arbitrary external edge in the diagram as a reference point, label it as $N$, and call $v_*$ the vertex it is attached to. We then draw the OPE diagram on a plane, with the vertex $v_*$ at the top, the edge $N$ pointing upwards from it, and each vertex having two downward edges attached. Such a representation forces us to make an arbitrary choice at each vertex of which of the two downwards edges is pointing towards the left and which to the right. We may then associate to each vertex $v$ a sequence $s^v=(s_1^v,s_2^v,\dots,s_{n_v}^v)$ of numbers $s_a^v\in\{1,2\}$ that tells us how to reach the vertex $v$ starting from the reference one $v_*$, where $s_a^v= 1$ means moving one step downwards to the left along the tree, and $s_a^v= 2$ to the right. The length $n_v$ of a sequence may be called the depth of the vertex, with the reference vertex $v_*$ having depth zero. Similarly, we may associate binary sequences $s^i=(s_1^i,s_2^i,\dots,s_{n_i}^i)$ to external edges in the diagram, and we may refer to $n_i$ as the depth of an edge. For an illustration, see Figure \ref{fig:plane-tree}. Having encoded the shape of the OPE diagram into these sequences of numbers, we use them to build a collection of polynomials, one for each vertex and one for each external edge of the diagram. In particular, to a vertex $v$ we associate the polynomial
\begin{equation}\label{eq:vertex_polynomial}
    g_v(\varepsilon)=\sum_{a=1}^{n_v}\varepsilon^{a-1}\delta_{s_a^v,2}\,,
\end{equation}
with the reference vertex having $g_{v_*}(\varepsilon)=0$, while to an external edge $i$ we associate
\begin{equation}\label{eq:edge_polynomial}
    f_i(\varepsilon)=\sum_{a=1}^{n_i}\varepsilon^{a-1}\delta_{s_a^i,2}+\varepsilon^{n_i}\delta_{s_{n_i}^i,1}\,,
\end{equation}
with the reference external edge (that with $i=N$) associated to $f_N(\varepsilon)=\varepsilon^{-1}$.
\smallskip

These polynomials are used to send the punctures of the Gaudin model to the boundary of the moduli space of the $N$-punctured sphere in a way that mimics the chosen OPE channel. We place the punctures at $z_i=f_i(\varepsilon)$ and send $\varepsilon$ to zero. To see what happens near a vertex $v$, we zoom in on the neighbourhood of the point $g_v(\varepsilon)$ at the scale $\varepsilon^{n_v}$, i.e.\ we replace the spectral parameter by $\varepsilon^{n_v}z+g_v(\varepsilon)$. In terms of the new variable $z$, the punctures of the branch that develops from $v$ downwards to the left approach $z=0$, those of the branch to the right approach $z=1$, and all other punctures move to $z=\infty$. In the limit, the $N$-punctured sphere thus falls apart into a chain of three-punctured spheres, one for every vertex $v$, whose three punctures correspond to the three edges that meet at $v$, and the Lax matrix seen through the rescaled variable becomes a Lax matrix on the three-punctured sphere. Since the Lax matrix is a one-form in the spectral parameter, it has to be multiplied by $\varepsilon^{n_v}$ in the process.
More precisely, the Lax matrix associated to a vertex $v$ is obtained as
\begin{equation}\label{eq:genus_zero_limit}
    \mathcal{L}_A^v(z) = \,\lim_{\varepsilon\to 0}\, \varepsilon^{n_v}\mathcal{L}_A\left(\varepsilon^{n_v}z+g_v(\varepsilon),z_i=f_i(\varepsilon)\right) = \frac{\mathcal{T}_A^{(I_{v,1})}}{z}+\frac{\mathcal{T}_A^{(I_{v,2})}}{z-1} \,,
\end{equation}
where $I_{v,1},I_{v,2}$ are the sets of external fields which in the plane representation of the OPE diagram belong to the branch attached to $v$ and developing from it downwards to the left or to the right, respectively. The notation $\mathcal{T}^{(I)}_A$ was introduced in equation \eqref{eq::genus_0_generators}, and we see that $\mathcal{T}^{(I_{v,i})}_A$ are obtained as the residues of $\mathcal{L}_A^v(z)$ at $z=0$ and $z=1$.
\smallskip

As the quadratic Gaudin Hamiltonian is built from the Lax matrix by contraction with the inverse Killing form, $\mathcal{H}_{(2)}(z)=\kappa^{AB}\mathcal{L}_A(z)\mathcal{L}_B(z)$, the quadratic Casimir operators \eqref{eq::genus_0_Casimirs} are obtained from it in the same limit by taking coefficients of double poles at $z=0$ and $z=1$, e.g. 
\begin{equation}
    C_{(2)}^{(I_{v,1})} = \kappa_{(2)}^{AB}\mathcal{T}_A^{(I_{v,1})}\mathcal{T}_B^{(I_{v,1})}=\left[\,\lim_{\varepsilon\to 0}\, \varepsilon^{2 n_v}\mathcal{H}_{(2)}\left(\varepsilon^{n_v}z+g_v(\varepsilon),z_i=f_i(\varepsilon)\right)\right] _{z^{-2}}\ ,
\end{equation}
is the Casimir associated to the set of fields $I_{v,1}$. By repeating this procedure for all the vertices in the OPE diagram, one gets the full set of quadratic Casimir operators associated to the chosen channel.

\subsection{Conformal blocks on the thermal manifold}
\label{Subs::genus_1_limiting_procedure}

The procedure to obtain the thermal (quadratic) Casimir equations starting from the genus one Hitchin system follows a similar strategy to that described in the previous subsection for the genus zero case. We degenerate the integrable quadratic Hamiltonian from the surface on which it is defined, in this case the punctured torus, to a set of Hamiltonians defined on three-punctured spheres. The choice of limit is dictated by the OPE channel: each sphere corresponds to a vertex in the OPE diagram, and its punctures to the operators (external or exchanged) meeting at that vertex. Taking the double pole coefficient of a vertex Hamiltonian at a puncture associated to an exchanged operator one finds its Casimir operator. In Section \ref{Subs::genus_1_manifolds}, we wrote the Casimir equations explicitly only for the necklace channel, and just briefly described the type of Casimirs one has in a generic case. Here we will be more general and discuss the case of a generic thermal OPE channel.
\medskip

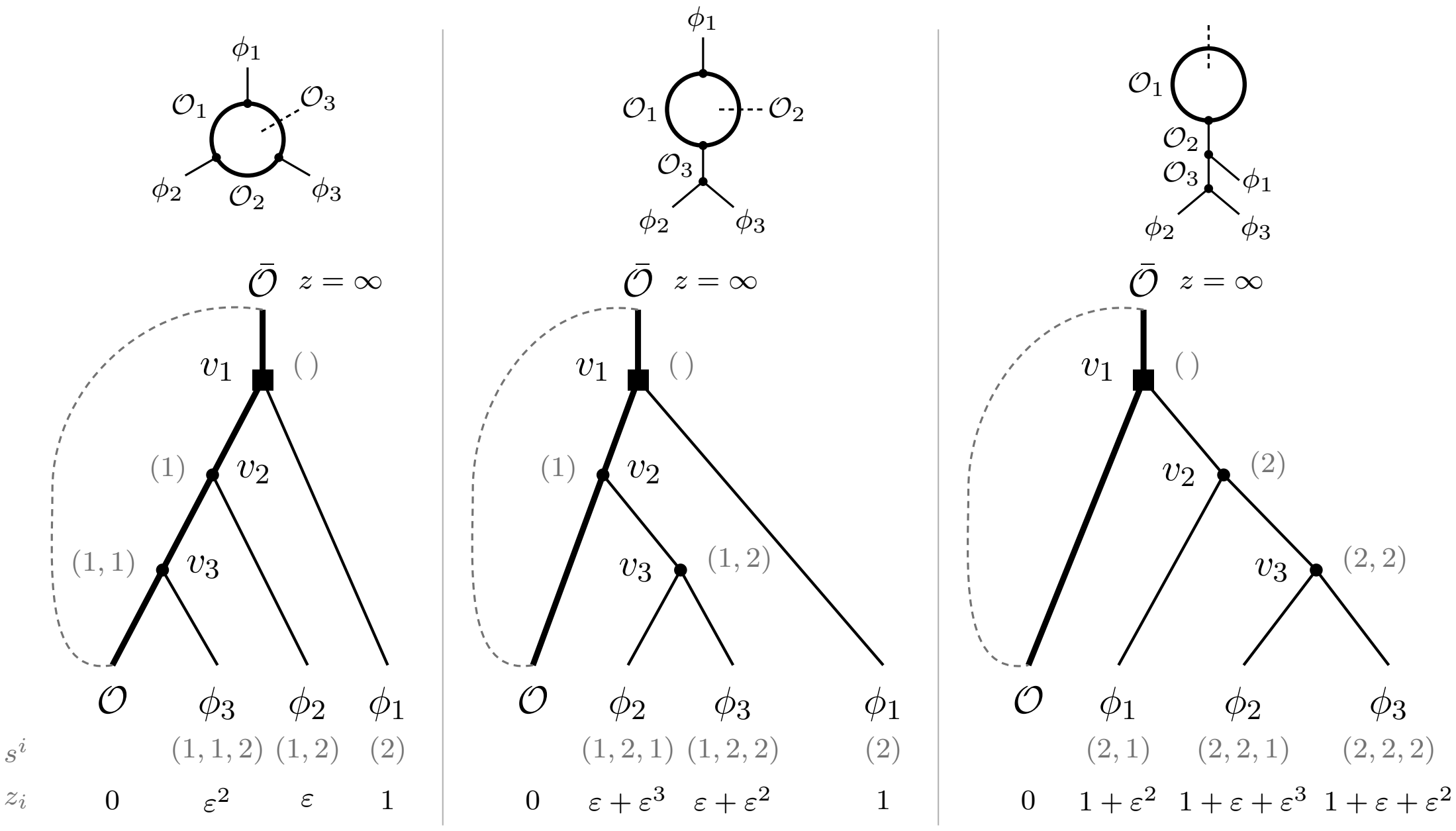
\begin{figure}
    \centering
\begin{tikzpicture}[
    ext/.style={line width=0.8pt},
    neck/.style={line width=1.7pt},
    vtx/.style={circle,fill,inner sep=1.3pt},
    base/.style={rectangle,fill,inner sep=0pt,minimum size=6pt},
    lab/.style={font=\scriptsize,text=black!55},
    zpos/.style={font=\scriptsize},
    cut/.style={line width=0.6pt,dash pattern=on 2pt off 1.5pt,black!55},
    sep/.style={line width=0.4pt,black!30},
    mext/.style={line width=0.6pt},
    mneck/.style={line width=1.2pt},
    mvtx/.style={circle,fill,inner sep=0.9pt},
    mlab/.style={font=\scriptsize,inner sep=1.5pt},
    mcut/.style={line width=0.6pt,dash pattern=on 1.5pt off 1.2pt},
  ]
  \def\yphi{-0.08}   
  \def\yseq{-0.85}   
  \def\ypos{-1.35}   
  \def\ymini{5.25}   

  \begin{scope}[shift={(0,0)}]
    \coordinate (O)  at (0,0);
    \coordinate (f3) at (1.05,0);
    \coordinate (f2) at (1.95,0);
    \coordinate (f1) at (2.75,0);
    \coordinate (r3) at (0.5,0.95);
    \coordinate (r2) at (1.0,1.9);
    \coordinate (r1) at (1.5,2.85);
    \coordinate (top) at (1.5,3.55);
    \draw[neck] (top) -- (r1) -- (r2) -- (r3) -- (O);
    \draw[ext] (r1) -- (f1) (r2) -- (f2) (r3) -- (f3);
    \foreach \p in {r2,r3} \node[vtx] at (\p) {};
    \node[base] at (r1) {};
    \draw[cut] (top) to[out=170,in=90] (-0.6,1.75) to[out=-90,in=190] (O);
    \node[above] at (top) {$\bar{\mathcal{O}}$};
    \node[zpos,anchor=west] at ($(top)+(0.22,0.27)$) {$z=\infty$};
    \node[lab,anchor=west] at ($(r1)+(0.16,0.14)$) {$(\,)$};
    \node[anchor=east] at ($(r1)+(-0.14,0.1)$) {$v_1$};
    \node[lab,anchor=east] at ($(r2)+(-0.12,0.06)$) {$(1)$};
    \node[lab,anchor=east] at ($(r3)+(-0.12,0.06)$) {$(1,1)$};
    \node[anchor=west] at ($(r2)+(0.1,0.03)$) {$v_2$};
    \node[anchor=west] at ($(r3)+(0.1,0.03)$) {$v_3$};
    \node[below] at (O|-0,\yphi) {$\mathcal{O}$};
    \node[below] at (f3|-0,\yphi) {$\phi_3$};
    \node[below] at (f2|-0,\yphi) {$\phi_2$};
    \node[below] at (f1|-0,\yphi) {$\phi_1$};
    \node[lab] at (f3|-0,\yseq) {$(1,1,2)$};
    \node[lab] at (f2|-0,\yseq) {$(1,2)$};
    \node[lab] at (f1|-0,\yseq) {$(2)$};
    \node[zpos] at (O|-0,\ypos)  {$0$};
    \node[zpos] at (f3|-0,\ypos) {$\varepsilon^2$};
    \node[zpos] at (f2|-0,\ypos) {$\varepsilon$};
    \node[zpos] at (f1|-0,\ypos) {$1$};

    \node[lab,anchor=east] at (-0.7,\yseq) {$s^i$};
    \node[lab,anchor=east] at (-0.7,\ypos) {$z_i$};

    \begin{scope}[shift={(1.35,\ymini)}]
      \def\r{0.36}
      \draw[mneck] (0,0) circle (\r);
      \draw[mext] (90:\r)  -- (90:\r+0.36)  node[mlab,above] {$\phi_1$};
      \draw[mext] (210:\r) -- (210:\r+0.36) node[mlab,below left=-2pt] {$\phi_2$};
      \draw[mext] (330:\r) -- (330:\r+0.36) node[mlab,below right=-2pt] {$\phi_3$};
      \foreach \a in {90,210,330} \node[mvtx] at (\a:\r) {};
      \draw[mcut] (30:\r-0.2) -- (30:\r+0.24);
      \node[mlab] at (150:\r+0.3) {$\mathcal{O}_1$};
      \node[mlab] at (270:\r+0.22) {$\mathcal{O}_2$};
      \node[mlab] at (30:\r+0.46)  {$\mathcal{O}_3$};
    \end{scope}
  \end{scope}

  \draw[sep] (3.3,-1.6) -- (3.3,6.35);

  \begin{scope}[shift={(4.2,0)}]
    \coordinate (O)  at (0,0);
    \coordinate (f2) at (0.95,0);
    \coordinate (f3) at (2.0,0);
    \coordinate (f1) at (3.5,0);
    \coordinate (r2) at (0.7,1.9);
    \coordinate (r1) at (1.05,2.85);
    \coordinate (s1) at (1.475,0.95);
    \coordinate (top) at (1.05,3.55);
    \draw[neck] (top) -- (r1) -- (r2) -- (O);
    \draw[ext] (r1) -- (f1) (r2) -- (s1) (s1) -- (f2) (s1) -- (f3);
    \foreach \p in {r2,s1} \node[vtx] at (\p) {};
    \node[base] at (r1) {};
    \draw[cut] (top) to[out=170,in=90] (-0.6,1.75) to[out=-90,in=190] (O);
    \node[above] at (top) {$\bar{\mathcal{O}}$};
    \node[zpos,anchor=west] at ($(top)+(0.22,0.27)$) {$z=\infty$};
    \node[lab,anchor=west] at ($(r1)+(0.16,0.14)$) {$(\,)$};
    \node[anchor=east] at ($(r1)+(-0.14,0.1)$) {$v_1$};
    \node[lab,anchor=east] at ($(r2)+(-0.12,0.06)$) {$(1)$};
    \node[lab,anchor=west] at ($(s1)+(0.12,0.1)$) {$(1,2)$};
    \node[anchor=west] at ($(r2)+(0.1,0.03)$) {$v_2$};
    \node[anchor=east] at ($(s1)+(-0.13,0.0)$) {$v_3$};
    \node[below] at (O|-0,\yphi) {$\mathcal{O}$};
    \node[below] at (f2|-0,\yphi) {$\phi_2$};
    \node[below] at (f3|-0,\yphi) {$\phi_3$};
    \node[below] at (f1|-0,\yphi) {$\phi_1$};
    \node[lab] at (f2|-0,\yseq) {$(1,2,1)$};
    \node[lab] at (f3|-0,\yseq) {$(1,2,2)$};
    \node[lab] at (f1|-0,\yseq) {$(2)$};
    \node[zpos] at (O|-0,\ypos)  {$0$};
    \node[zpos] at (f2|-0,\ypos) {$\varepsilon+\varepsilon^3$};
    \node[zpos] at (f3|-0,\ypos) {$\varepsilon+\varepsilon^2$};
    \node[zpos] at (f1|-0,\ypos) {$1$};

    \begin{scope}[shift={(1.7,\ymini+0.3)}]
      \def\r{0.36}
      \draw[mneck] (0,0) circle (\r);
      \draw[mext] (90:\r) -- (90:\r+0.36) node[mlab,above] {$\phi_1$};
      \draw[mext] (270:\r) -- ++(0,-0.36) coordinate (m);
      \draw[mext] (m) -- ++(220:0.4) node[mlab,below left=-2pt] {$\phi_2$};
      \draw[mext] (m) -- ++(320:0.4) node[mlab,below right=-2pt] {$\phi_3$};
      \foreach \p in {(90:\r),(270:\r),(m)} \node[mvtx] at \p {};
      \draw[mcut] (0:\r-0.2) -- (0:\r+0.24);
      \node[mlab] at (180:\r+0.26) {$\mathcal{O}_1$};
      \node[mlab] at (0:\r+0.48)   {$\mathcal{O}_2$};
      \node[mlab,anchor=east] at ($(270:\r)+(-0.02,-0.2)$) {$\mathcal{O}_3$};
    \end{scope}
  \end{scope}

  \draw[sep] (8.25,-1.6) -- (8.25,6.35);

  \begin{scope}[shift={(9.15,0)}]
    \coordinate (O)  at (0,0);
    \coordinate (f1) at (0.9,0);
    \coordinate (f2) at (2.15,0);
    \coordinate (f3) at (3.6,0);
    \coordinate (r1) at (1.15,2.85);
    \coordinate (s1) at (1.95,1.9);
    \coordinate (s2) at (2.875,0.95);
    \coordinate (top) at (1.15,3.55);
    \draw[neck] (top) -- (r1) -- (O);
    \draw[ext] (r1) -- (s1) (s1) -- (f1) (s1) -- (s2) (s2) -- (f2) (s2) -- (f3);
    \foreach \p in {s1,s2} \node[vtx] at (\p) {};
    \node[base] at (r1) {};
    \draw[cut] (top) to[out=170,in=90] (-0.6,1.75) to[out=-90,in=190] (O);
    \node[above] at (top) {$\bar{\mathcal{O}}$};
    \node[zpos,anchor=west] at ($(top)+(0.22,0.27)$) {$z=\infty$};
    \node[lab,anchor=west] at ($(r1)+(0.16,0.14)$) {$(\,)$};
    \node[anchor=east] at ($(r1)+(-0.14,0.1)$) {$v_1$};
    \node[lab,anchor=west] at ($(s1)+(0.12,0.1)$) {$(2)$};
    \node[lab,anchor=west] at ($(s2)+(0.12,0.1)$) {$(2,2)$};
    \node[anchor=east] at ($(s1)+(-0.13,0.0)$) {$v_2$};
    \node[anchor=east] at ($(s2)+(-0.13,0.0)$) {$v_3$};
    \node[below] at (O|-0,\yphi) {$\mathcal{O}$};
    \node[below] at (f1|-0,\yphi) {$\phi_1$};
    \node[below] at (f2|-0,\yphi) {$\phi_2$};
    \node[below] at (f3|-0,\yphi) {$\phi_3$};
    \node[lab] at (f1|-0,\yseq) {$(2,1)$};
    \node[lab] at (f2|-0,\yseq) {$(2,2,1)$};
    \node[lab] at (f3|-0,\yseq) {$(2,2,2)$};
    \node[zpos] at (O|-0,\ypos)  {$0$};
    \node[zpos] at (f1|-0,\ypos) {$1+\varepsilon^2$};
    \node[zpos] at (f2|-0,\ypos) {$1+\varepsilon+\varepsilon^3$};
    \node[zpos] at (f3|-0,\ypos) {$1+\varepsilon+\varepsilon^2$};

    \begin{scope}[shift={(1.8,\ymini+0.55)}]
      \def\r{0.36}
      \draw[mneck] (0,0) circle (\r);
      \draw[mext] (270:\r) -- ++(0,-0.34) coordinate (m1);
      \draw[mext] (m1) -- ++(320:0.4) node[mlab,right=-1pt] {$\phi_1$};
      \draw[mext] (m1) -- ++(0,-0.34) coordinate (m2);
      \draw[mext] (m2) -- ++(220:0.4) node[mlab,below left=-2pt] {$\phi_2$};
      \draw[mext] (m2) -- ++(320:0.4) node[mlab,below right=-2pt] {$\phi_3$};
      \foreach \p in {(270:\r),(m1),(m2)} \node[mvtx] at \p {};
      \draw[mcut] (90:\r-0.2) -- (90:\r+0.24);
      \node[mlab] at (180:\r+0.26) {$\mathcal{O}_1$};
      \node[mlab,anchor=east] at ($(270:\r)+(-0.02,-0.19)$) {$\mathcal{O}_2$};
      \node[mlab,anchor=east] at ($(m1)+(-0.02,-0.19)$) {$\mathcal{O}_3$};
    \end{scope}
  \end{scope}
\end{tikzpicture}
    \caption{OPE diagrams for the three possible channels of a thermal three-point function. On the top, the diagrams are drawn in their usual form, as already depicted in Figure \ref{fig:thermal_channels}. On the bottom, we show their plane representation after cutting, according to the conventions described in the main text. Slightly thicker lines correspond to the internal lines of the necklace, which in the plane representation form the leftmost branch of the diagram.}
    \label{fig:genus_1_examples_plane_trees}
\end{figure}

As in the genus zero setting, it is more convenient to show the reduction procedure first at the level of the Lax matrix. From this one, that of the quadratic Hamiltonian immediately follows.\\
To start, let us rewrite the genus one Lax $\mathcal{L}\left(w , w_i,\mu_a, \tau\right)$, given in \eqref{eq::genus_1_Lax} in torus coordinates $w,w_i$, in terms of the coordinates $z=e^{2\pi i w},z_i=e^{2\pi i w_i}$ on the plane. Recalling that the Lax transforms as a 1-form in the spectral parameter $w$, we have (in the following we leave implicit the dependence of $\mathcal{L}$ on the twists $\mu_a$)
\begin{equation}\label{eq:genus_one_Lax_section4}
  \mathcal{L}(z,z_i;\tau)=\sum_{a=1}^{r}H_a\left(\frac{\partial_{\mu_a}}{z}
  +\sum_{i=1}^{N}\rho(z,z_i;\tau)\,H_a^{(i)}\right)
  +\sum_{\alpha\in R}e_\alpha\left(\sum_{i=1}^{N}\sigma_{\alpha\cdot\mu}(z,z_i;\tau)\,e_{-\alpha}^{(i)}\right)\,,
\end{equation}
where we have introduced
\begin{align*}
  \rho(z,z_i;\tau) &\equiv \frac{\rho(w-w_i;\tau)}{2\pi iz}=\frac{1}{z-z_i}-\frac{1}{2z}
  +\frac{1}{z}\sum_{n\geq1}\frac{q^n}{1-q^n}
  \left[\Big(\frac{z_i}{z}\Big)^{n}-\Big(\frac{z}{z_i}\Big)^{n}\right] \ ,
  \\[4pt]
  \sigma_{\alpha\cdot\mu}(z,z_i;\tau) &\equiv \frac{\sigma_{\alpha\cdot\mu}(w-w_i;\tau)}{2\pi iz}\\[2pt]
  &= \frac{1}{z-z_i}+\frac{1}{z}\,\frac{e^{\alpha\cdot\mu}}{1-e^{\alpha\cdot\mu}}
  +\frac{1}{z}\sum_{n\geq1}
  \left[\frac{q^n}{e^{-\alpha\cdot\mu}-q^n}\Big(\frac{z_i}{z}\Big)^{n}
  -\frac{q^n}{e^{\alpha\cdot\mu}-q^n}\Big(\frac{z}{z_i}\Big)^{n}\right] \ .
\end{align*}
In order to reduce the Lax to a set of Lax matrices on three-punctured spheres, we start by degenerating the torus to a cylinder, by sending $\tau\to i\infty$, i.e. $q\rightarrow0$. The result of the limit is easily seen from the above expressions for $\rho$ and $\sigma_{\alpha\cdot\mu}$. Dropping terms that are zero by the global Ward identity \eqref{eq::torus_Cartan_Ward}, we have
\begin{equation}\label{eq::Lax_genus_1_first_limit}
    \lim_{\tau\to i\infty}\mathcal{L}(z,z_i;\tau) = \sum_{a=1}^r H_a\left(\frac{\partial_{\mu_a}}{z}+\sum_{i=1}^N \frac{H_a^{(i)}}{z-z_i}\right)+\sum_{\alpha\in R}e_{-\alpha}\sum_{i=1}^N \left(\frac{1}{z-z_i}+\frac1z\frac{e^{-\alpha\cdot\mu}}{1-e^{-\alpha\cdot\mu}}\right)e_\alpha^{(i)}\ .
\end{equation}
We can recognise this as the Lax matrix of a Gaudin system with $N+2$ punctures, located at the $N$ insertion points $z_i$ and the two ends of the cylinder $z=0,\infty$. Indeed, using the notation introduced in Section \ref{Subs::genus_1_manifolds}, we can rewrite the components of \eqref{eq::Lax_genus_1_first_limit} in the compact form
\begin{equation}\label{eq:LaxN+2}
  \lim_{\tau\to i\infty}\mathcal{L}_A(z,z_i;\tau) \;=\; \frac{\mathcal{T}_A^{(1\dots N|)}}{z} \;+\; \sum_{i=1}^N \frac{t_A^{(i)}}{z-z_i}\,,
\end{equation}
where $\mathcal{T}_A^{(1\dots N|)}$ is the operator in \eqref{eq::thermal_generators_action} with $m=N$, i.e.
\begin{equation}
   \mathcal{T}_a^{(1\dots N|)}=\partial_{\mu_a}\,, \qquad  \mathcal{T}_\alpha^{(1\dots N|)}=\frac{e^{-\alpha\cdot\mu}}{1-e^{-\alpha\cdot\mu}}\sum_i e_\alpha^{(i)}\ .
\end{equation}
The next limit we take, in which we degenerate to three-punctured spheres, depends on the choice of OPE channel. A generic thermal $N$-point channel is formed by a necklace with $p\le N$ vertices $v_1,\dots,v_p$, each carrying a pendant (possibly a single external leg). We call $I_n$ the set of external fields in the pendant attached to $v_n$, and we label the vertices according to the order in which the corresponding external fields appear in the thermal trace.\\
As for the genus zero case, a convenient way to describe the limiting procedure is to use a plane representation of the OPE diagram. To achieve it, we open up the thermal OPE diagram by cutting the internal edge connecting the vertices $v_1$ and $v_p$ of the necklace (this mimics the genus $g$ diagrammatic procedure to build the Casimirs described at the end of Section \ref{Ss::Casimirs_reduction_to_coset}, and will nicely extend to higher genus). Cutting produces two new legs, and mirrors the fact that, on the integrability side, the Lax \eqref{eq:LaxN+2} has $N+2$ punctures. We give the name $\mathcal{O}$ to the leg attached to $v_p$ and call $\bar{\mathcal{O}}$ the one attached to $v_1$. We now draw the cut diagram on a plane exactly as in Section \ref{Subs::genus_0_limiting_procedure}, with $\bar{\mathcal{O}}$ as the reference leg, so that $v_*=v_1$, but with one additional rule: at each necklace vertex, the necklace continues downwards to the left, while the pendant to the right. Inside the pendants, the choice of left and right at each vertex remains arbitrary, as it was at genus zero. The necklace thus becomes the leftmost branch of the tree, running from the reference leg down to $\mathcal{O}$. For some examples, see Figure \ref{fig:genus_1_examples_plane_trees}, depicting the diagrams with $N=3$.
\smallskip

We can then associate to vertices and to the $N$ legs corresponding to the external fields $\phi_i$ the sequences $s^v,s^i$ and depths $n_v$, $n_i$ as before, and the same polynomials $g_v(\varepsilon)$ and $f_i(\varepsilon)$ of \eqref{eq:vertex_polynomial} and \eqref{eq:edge_polynomial}. The two legs coming from the cut are not assigned a polynomial, as the corresponding puncture positions in the Lax matrix are already fixed at 0 and $\infty$.
\smallskip

With these conventions, we can then take the same limiting procedure \eqref{eq:genus_zero_limit} of genus zero to produce a Lax matrix defined on a three-punctured sphere for every vertex $v$ of the thermal OPE diagram
\begin{equation}\label{eq:genus_one_final_limit}
  \mathcal{L}^{v}_A(z)\;=\;\lim_{\varepsilon\to0}\,\varepsilon^{n_v}\,
  \mathcal{L}_A\big(\varepsilon^{n_v}z+g_v(\varepsilon),\,z_i=f_i(\varepsilon);\,\tau=i\infty\big)
  \;=\;\frac{\mathcal{T}_A^{(v,1)}}{z}+\frac{\mathcal{T}_A^{(v,2)}}{z-1}\,,
\end{equation}
where $\mathcal{T}_A^{(v,2)}=\sum_{i\in I_{v,2}}t_A^{(i)}$ for all vertices, like in the genus zero case, while
\begin{equation}\label{eq:genus_one_left_residue}
  \mathcal{T}_A^{(v,1)}=
  \begin{cases}
    \;\mathcal{T}_A^{(I_1\dots I_n|I_{n+1}\dots I_p)} & \text{if }v=v_n\text{ is a necklace vertex,}\\[4pt]
    \;\sum_{i\in I_{v,1}}t_A^{(i)} & \text{if }v\text{ is inside a pendant,}
  \end{cases}
\end{equation}
with $I_{v,1}$, $I_{v,2}$ the sets of external fields in the branches that develop from $v$ downwards to the left and to the right, respectively. Here, we introduced the symbol $\mathcal{T}_A^{(I_1\dots I_n|I_{n+1}\dots I_p)}$ to describe the differential operators that generalise the necklace ones $\mathcal{T}_A^{(1\dots n|n+1\dots N)}$ of eq. \eqref{eq::thermal_generators_action} to the case of non-trivial pendants
\begin{equation}\label{eq:necklace_generators_generalised}
\begin{split}
 \mathcal{T}_a^{(I_1\dots I_n|I_{n+1}\dots I_p)}
        &= \partial_{\mu_a} + \sum_{i\in I_k \mid k>n} H^{(i)}_a\,,\\[1ex]
 \mathcal{T}_\alpha^{(I_1\dots I_n|I_{n+1}\dots I_p)}
       &= \frac{e^{-\alpha\cdot\mu}\sum_{i\in I_k \mid k\leq n}e_\alpha^{(i)} + \sum_{i\in I_k \mid k>n}e_\alpha^{(i)}}{1-e^{-\alpha\cdot\mu}}\ .
\end{split}
\end{equation}
The degeneration limit is thus able to reproduce the action of the conformal generators on every exchanged operator in the thermal OPE channel, both those propagating along the necklace and those inside a pendant.
\smallskip

Let us stress that the two limits are taken one after the other. We first send $\tau\to i\infty$ (i.e. $q\to 0$), which leads to the Lax matrix \eqref{eq:LaxN+2}, and only then take the limit $\varepsilon\to0$, as indicated by the argument $\tau=i\infty$ in equation \eqref{eq:genus_one_final_limit}. Naturally, starting from the elliptic Lax matrix \eqref{eq:genus_one_Lax_section4}, one may also take both limits simultaneously, provided $q$ is sent to zero sufficiently fast. In particular, looking at the expressions for $\rho(z,z_i;\tau)$ and $\sigma_{\alpha\cdot\mu}(z,z_i;\tau)$, one can directly see that the final result \eqref{eq:genus_one_final_limit} is recovered as long as $q$ vanishes faster than $\varepsilon^{D}$, where $D$ is the largest depth of the legs in the plane representation of the channel. Geometrically, the handle of the torus is pinched before the punctures are sent to the boundary of the moduli space. Analogous considerations apply to the two-step procedure at arbitrary genus described in the next subsection.

\medskip

Given the genus zero result \eqref{eq:genus_zero_limit}, the proof of equation \eqref{eq:genus_one_final_limit} is straightforward. Recall that the starting point is the Lax \eqref{eq:LaxN+2} after the $\tau\rightarrow i\infty$ degeneration, which has the same form as the genus zero Lax with $N+2$ punctures, $N$ of which at the positions $z_i$ and two fixed at $0,\infty$. The punctures $z_i$ carry the same residues $t_A^{(i)}$ as the genus zero Lax, while the punctures at zero and infinity have residues respectively $\mathcal{T}_A^{(1\dots N|)}$ and $-\mathcal{T}_A^{(|1\dots N)}$, in the notation of \eqref{eq::thermal_generators_action}. After cutting the thermal OPE diagram, we assign to all vertices and legs the same polynomials as if we had a genus zero $(N+2)$-point diagram, apart from the two legs that have been generated from the cutting. Due to our choice of plane representation of the thermal diagrams, these are the reference leg and the leftmost one (the one that is reached from the reference vertex by always going left). If this were a genus zero diagram, these legs would be associated to the polynomials $\varepsilon^{-1}$ and $\varepsilon^p$ respectively, $p$ being the number of vertices in the necklace, while here they are associated to the fixed punctures $\infty$ and $0$ in the Lax. The point, however, is that for the limiting procedure one takes next, there is no difference between these two cases, and one might as well have set these punctures to $\infty$ and $0$ from the beginning also in the genus zero case.\\
For all the vertices, the Lax matrix \eqref{eq:genus_one_final_limit} one gets after the limit is then the same as for genus zero, with the only difference that now the reference leg and the leftmost one in the OPE diagram carry the operators $-\mathcal{T}_A^{(|1\dots N)}$ and $\mathcal{T}_A^{(1\dots N|)}$ instead of $t_A^{(i)}$. The contribution from the reference leg sitting at infinity never appears explicitly in the vertex Lax operators, and so it is not relevant for the final result \eqref{eq:genus_one_final_limit}. The leftmost leg instead contributes only to the Lax matrices associated to the vertices that lie along the leftmost branch of a plane diagram, which in this case correspond to the vertices in the necklace that has been opened up. For any given one of these vertices $v=v_n$, the contribution of the leftmost leg to the vertex Lax matrix $\mathcal{L}^{v_n}_A$ enters in its residue $\mathcal{T}_A^{(v_n,1)}$ at zero, and gives
\begin{equation}\label{eq:necklace_operators_shift}
  \mathcal{T}_A^{(v_n,1)}=\mathcal{T}_A^{(1\dots N|)}+\sum_{i\in I_{v_n,1}}t_A^{(i)} \;=\; \mathcal{T}_A^{(1\dots N|)}+\sum_{i\in I_k \mid k>n}t_A^{(i)}\;=\; \mathcal{T}_A^{(I_1\dots I_n|I_{n+1}\dots I_p)}\,,
\end{equation}
which is the claimed result \eqref{eq:genus_one_left_residue}.\\

Now that we have shown that the vertex Lax operators $\mathcal{L}^{v}(z)$ encode at their poles the same type of differential operators that build the quadratic thermal Casimirs, it is immediate to see how to extract these from the quadratic Hitchin Hamiltonian. Recall the expression \eqref{eq:WZNW_torus_quadratic_hamiltonian} of the Hamiltonian in terms of the Lax matrix components, which we rewrite here in plane coordinates $z,z_i$
\begin{equation}
    \mathcal{H}_{(2)}(z,z_i;\tau)=\Pi^{-1}(\tau)\left(\kappa_{(2)}^{AB} \mathcal{L}_A \mathcal{L}_B (z,z_i;\tau)+\frac{K_G}{z^2}\right)\Pi(\tau)\,,
\end{equation}
with $K_G$ the same constant appearing in the necklace Casimir equations \eqref{eq::D2_explicit}, and $\Pi$ the factor given in \eqref{eq:Pi_factor}, that depends only on $\tau$ (and on the parameters $\mu_a$). In the limit $\tau\to i\infty$, $\Pi$ reduces to the factor $\delta$ of \eqref{eq::weyl_denominator}, also appearing in the necklace Casimirs.\\
Combining these observations with our previous results for the Lax matrix, one readily verifies that, reducing the Hitchin Hamiltonian to three-punctured spheres with the same limiting procedure discussed for the Lax, the thermal Casimirs are recovered as coefficients of its double poles. For example
\begin{equation}
    C_{(2)}^{(I_{v,1})} =\left[\,\lim_{\varepsilon\to 0}\, \varepsilon^{2 n_v}\mathcal{H}_{(2)}\left(\varepsilon^{n_v}z+g_v(\varepsilon),z_i=f_i(\varepsilon);\,\tau=i\infty\right)\right] _{z^{-2}}\ ,   
\end{equation}
where, for a necklace vertex $v=v_n$, the Casimir reads
\begin{equation}
    C_{(2)}^{(I_{v,1})}=\delta^{-1}\left(\kappa_{(2)}^{AB}\mathcal{T}_A^{(I_1\dots I_n|I_{n+1}\dots I_p)}\mathcal{T}_B^{(I_1\dots I_n|I_{n+1}\dots I_p)}+K_G\right)\delta\,,
\end{equation}
while for a vertex on a pendant
\begin{equation}
   C_{(2)}^{(I_{v,1})}=\kappa_{(2)}^{AB}\mathcal{T}_A^{(v,1)}\mathcal{T}_B^{(v,1)}, \quad \text{with } \;\mathcal{T}_A^{(v,1)}=\sum_{i\in I_{v,1}}t_A^{(i)}\ .
\end{equation}
In particular, the constant $K_G$ survives only in the necklace Casimirs, and the conjugation with the factor $\delta$ has no effect on the differential operators $\mathcal{T}_A^{(v,1)}$ of the pendant, and thus trivialises there.

\paragraph{Example.}
Consider the three possible OPE diagrams for a thermal three-point function, which we have already used as example in Section \ref{Subs::genus_1_manifolds}, where we discussed the associated quadratic Casimirs. We have depicted them again in Figure \ref{fig:genus_1_examples_plane_trees}, this time together with their plane representation, which we use to perform the limit from the genus one Hitchin system to the differential equations for the blocks.
\smallskip

Let us show here explicitly, for these three diagrams, that the general limiting procedure discussed in this section reproduces the Casimir operators found in Section \ref{Subs::genus_1_manifolds}. We start from the rightmost OPE channel in Figure \ref{fig:genus_1_examples_plane_trees}. In this case, we have a single necklace vertex $v_1$ and a single necklace Casimir, while the pendant contains the two vertices $v_2$ and $v_3$. Following the above prescription, the polynomials associated with the punctures and with the vertices are
\begin{equation*}
  z_1=1+\varepsilon^2\,,\quad z_2=1+\varepsilon+\varepsilon^3\,,\quad
  z_3=1+\varepsilon+\varepsilon^2\,,\qquad
  g_{v_1}=0\,,\quad g_{v_2}=1\,,\quad g_{v_3}=1+\varepsilon\,,
\end{equation*}
with depths $n_{v_1}=0$, $n_{v_2}=1$ and $n_{v_3}=2$. For the necklace vertex, our limiting procedure then reads
\begin{align*}
  \mathcal{L}_A^{v_1}(z)&=\lim_{\varepsilon\to0}\bigg(
    \frac{\mathcal{T}_A^{(123|)}}{z}
    +\frac{t_A^{(1)}}{z-1-\varepsilon^2}
    +\frac{t_A^{(2)}}{z-1-\varepsilon-\varepsilon^3}
    +\frac{t_A^{(3)}}{z-1-\varepsilon-\varepsilon^2}\bigg)\\
  &=\frac{\mathcal{T}_A^{(123|)}}{z}+\frac{t_A^{(1)}+t_A^{(2)}+t_A^{(3)}}{z-1}\,,
\end{align*}
in agreement with \eqref{eq:genus_one_final_limit}-\eqref{eq:genus_one_left_residue}. The residue at $z=0$ gives $\mathcal{T}_A^{(123|)}$, and hence the Casimir \eqref{eq::necklace_3pt_casimir_unconj} of $\mathcal{O}_1$. The residue at $z=1$ gives $\sum_{i=1}^{3}t_A^{(i)}$, the generator of the edge $\mathcal{O}_2$ connecting the necklace to the pendant, from which its plane Casimir is built. Let us now consider the operators associated with the pendant. For its two vertices we find
\begin{align*}
  \mathcal{L}_A^{v_2}(z)&=\lim_{\varepsilon\to0}\,\varepsilon\,\bigg(
    \frac{\mathcal{T}_A^{(123|)}}{\varepsilon z+1}
    +\frac{t_A^{(1)}}{\varepsilon z-\varepsilon^2}
    +\frac{t_A^{(2)}}{\varepsilon z-\varepsilon-\varepsilon^3}
    +\frac{t_A^{(3)}}{\varepsilon z-\varepsilon-\varepsilon^2}\bigg)
   =\frac{t_A^{(1)}}{z}+\frac{t_A^{(2)}+t_A^{(3)}}{z-1}\,,\\[4pt]
  \mathcal{L}_A^{v_3}(z)&=\lim_{\varepsilon\to0}\,\varepsilon^2\,\bigg(
    \frac{\mathcal{T}_A^{(123|)}}{\varepsilon^2 z+1+\varepsilon}
    +\frac{t_A^{(1)}}{\varepsilon^2 z+\varepsilon-\varepsilon^2}
    +\frac{t_A^{(2)}}{\varepsilon^2 z-\varepsilon^3}
    +\frac{t_A^{(3)}}{\varepsilon^2 z-\varepsilon^2}\bigg)
   =\frac{t_A^{(2)}}{z}+\frac{t_A^{(3)}}{z-1}\,,
\end{align*}
again in accord with \eqref{eq:genus_one_final_limit} and \eqref{eq:genus_one_left_residue}: the term $\mathcal{T}_A^{(123|)}$ that depends on the twist drops out, and we are left with vertex Lax matrices purely of the genus zero type. The residue of $\mathcal{L}^{v_2}$ at $z=1$ gives $t_A^{(2)}+t_A^{(3)}$, from which the plane Casimir of $\mathcal{O}_3$ is built, while the residues of $\mathcal{L}^{v_3}$ at $z=0,1$ only give the generators of the external fields.
\smallskip

Consider now the middle channel in Figure \ref{fig:genus_1_examples_plane_trees}. Now, there are two necklace vertices $v_1$ and $v_2$, and a pendant with a single vertex $v_3$. From Figure \ref{fig:genus_1_examples_plane_trees} we read off
\begin{equation*}
  z_1=1\,,\quad z_2=\varepsilon+\varepsilon^3\,,\quad z_3=\varepsilon+\varepsilon^2\,,\qquad
  g_{v_1}=g_{v_2}=0\,,\quad g_{v_3}=\varepsilon\,,
\end{equation*}
with $n_{v_1}=0$, $n_{v_2}=1$ and $n_{v_3}=2$. The Lax matrices of the two necklace vertices are then
\begin{align*}
  \mathcal{L}_A^{v_1}(z)&=\lim_{\varepsilon\to0}\bigg(
    \frac{\mathcal{T}_A^{(123|)}}{z}
    +\frac{t_A^{(1)}}{z-1}
    +\frac{t_A^{(2)}}{z-\varepsilon-\varepsilon^3}
    +\frac{t_A^{(3)}}{z-\varepsilon-\varepsilon^2}\bigg)
   =\frac{\mathcal{T}_A^{(1|23)}}{z}+\frac{t_A^{(1)}}{z-1}\,,\\[4pt]
  \mathcal{L}_A^{v_2}(z)&=\lim_{\varepsilon\to0}\,\varepsilon\,\bigg(
    \frac{\mathcal{T}_A^{(123|)}}{\varepsilon z}
    +\frac{t_A^{(1)}}{\varepsilon z-1}
    +\frac{t_A^{(2)}}{\varepsilon z-\varepsilon-\varepsilon^3}
    +\frac{t_A^{(3)}}{\varepsilon z-\varepsilon-\varepsilon^2}\bigg)
   =\frac{\mathcal{T}_A^{(123|)}}{z}+\frac{t_A^{(2)}+t_A^{(3)}}{z-1}\,,
\end{align*}
where in the first line we used $\mathcal{T}_A^{(123|)}+t_A^{(2)}+t_A^{(3)}=\mathcal{T}_A^{(1|23)}$, see \eqref{eq:necklace_operators_shift}. Again, these expressions recover \eqref{eq:genus_one_final_limit}-\eqref{eq:genus_one_left_residue}. The residues of $\mathcal{L}^{v_1}$ at $z=0$ and $z=1$ give respectively $\mathcal{T}_A^{(1|23)}$, i.e. the Casimir of $\mathcal{O}_1$, and the generators $t_A^{(1)}$ of the external field. The residues of $\mathcal{L}^{v_2}$ give $\mathcal{T}_A^{(123|)}$, hence again the Casimir \eqref{eq::necklace_3pt_casimir_unconj}, now for $\mathcal{O}_2$, and $t_A^{(2)}+t_A^{(3)}$, from which the plane Casimir of $\mathcal{O}_3$ is built. Finally, for the vertex of the pendant we have
\begin{equation*}
  \mathcal{L}_A^{v_3}(z)=\lim_{\varepsilon\to0}\,\varepsilon^2\,\bigg(
    \frac{\mathcal{T}_A^{(123|)}}{\varepsilon^2 z+\varepsilon}
    +\frac{t_A^{(1)}}{\varepsilon^2 z+\varepsilon-1}
    +\frac{t_A^{(2)}}{\varepsilon^2 z-\varepsilon^3}
    +\frac{t_A^{(3)}}{\varepsilon^2 z-\varepsilon^2}\bigg)
  =\frac{t_A^{(2)}}{z}+\frac{t_A^{(3)}}{z-1}\,,
\end{equation*}
whose residues at $z=0,1$ only give the generators of the external fields.
\smallskip

The necklace channel, the leftmost in Figure \ref{fig:genus_1_examples_plane_trees}, can be treated similarly: placing $z_i=\varepsilon^{i-1}$, with $g_{v_n}=0$ and $n_{v_n}=n-1$ for $n=1,2,3$, gives three Lax matrices $\mathcal{L}^{v_1,v_2,v_3}$, whose residues at $z=0$ are $\mathcal{T}_A^{(1|23)}$, $\mathcal{T}_A^{(12|3)}$ and $\mathcal{T}_A^{(123|)}$, and provide the three Casimir operators of the channel, while the residues at $z=1$ only give the generators of the external fields.

\subsection{Conformal blocks for genus-\texorpdfstring{$g$}{g} manifolds}
Having reviewed the genus zero case and discussed its genus one extension, it is now straightforward to describe how to obtain the Casimir equations for the conformal blocks from the Hitchin Hamiltonians in a generic genus setting.\\
The elements we need of the genus $g$ integrable model, namely its Lax matrix and quadratic Hamiltonian, have been introduced in Section \ref{Ss::genus_g_integrable_model}. Expressions for the Casimir operators associated to a genus $g$ OPE diagram have been discussed instead in Section \ref{Subs::graph_Casimirs}. We will use in particular their formulation in the graph-independent parametrisation of the moduli space of conformal structures, given in \eqref{eq::tree_casimir} and \eqref{eq::edge_generator}. It will be also useful to adopt the interpretation of these equations in terms of the cut version of the OPE diagram, as explained at the end of Section \ref{Ss::Casimirs_reduction_to_coset}.
\smallskip

Starting from the integrable model, the limit we take is that of a maximal degeneration of the $2d$ surface on which it is defined. Let us discuss how the different functions entering the genus $g$ quadratic Hamiltonian \eqref{eq::genus_g_Hamiltonian} behave in the limit, beginning with the Lax matrix \eqref{eq::genus_g_WZW_Ward_identities}. We rewrite it here for the reader's convenience
\begin{equation}\label{eq::genus_g_Lax_section4}
\mathcal{L}_{[g]}^A=\sum_{j=1}^{g}\omega_j(z|g_\text{twist})^A{}_B\,R^B_{(j)}+\sum_{i=1}^N\Theta(z,z_i|g_\text{twist})^A{}_B\,t^B_{(i)}\,,
\end{equation}
where the functions $\Theta$ and $\omega_j$ were defined respectively in \eqref{eq::Poincare_series} and \eqref{eq:poincare_series_omega}. They explicitly depend on the $G$-bundle we introduced on the surface $\Sigma_g$, which is encoded here in the map $g_\text{twist}:\pi_1(\Sigma_g)\rightarrow G$, specified in \eqref{eq:twisting_map}.
We recall in particular that we chose the holonomy to be trivial around the $a$-cycles of the surface and equal to the twist element $g_j$ around the $b$-cycle $b_j$, $j=1,\dots,g$. $R^A_{(j)}$ here are the Lie derivatives generating right translations of $g_j$.
\smallskip

In analogy to the genus one case, where we first degenerated the torus to the cylinder (i.e. the sphere with two marked points), the idea is to study the degeneration procedure in two steps: in the first, by pinching all its a-cycles, we degenerate the genus $g$ surface to the sphere with $2g$ additional marked points, without touching the field insertions. In the second, the insertion points, together with the $2g$ marked points generated in the first step, are sent to the boundary of the moduli space, i.e. to 0, 1 and $\infty$ at different rates.
\smallskip 

\begin{figure}[ht]
\centering
\begin{tikzpicture}[
    line width=0.8pt,
    lab/.style={font=\footnotesize},
    fp/.style={font=\scriptsize},
    acyc/.style={line width=1.3pt, postaction={decorate}, decoration={markings,
        mark=at position 0.62 with {\arrow{Stealth[length=5pt]}}}},
    glue/.style={thin, black!55, -{Stealth[length=4pt]}},
    pinch/.style={-{Stealth[length=6pt]}, line width=0.8pt},
    pt/.style={circle, draw, fill=white, inner sep=1.2pt, line width=0.7pt}
]

\begin{scope}
  \fill[black!8, rounded corners=12pt] (-1.5,-1.6) rectangle (1.5,1.6);
  \def\r{0.6}
  \coordinate (c)  at (0, 0.72);
  \coordinate (cp) at (0,-0.72);
  \fill[white] (c) circle (\r) (cp) circle (\r);
  \draw[acyc] (c) ++(90:\r) arc[start angle=90, end angle=-270, radius=\r];
  \draw (cp) circle (\r);
  \node[fp] at ($(c)+(0,0.17)$)  {$\times$}; \node[fp] at ($(c)+(0,-0.13)$)  {$P'_{\gamma_k}$};
  \node[fp] at ($(cp)+(0,0.17)$) {$\times$}; \node[fp] at ($(cp)+(0,-0.13)$) {$P_{\gamma_k}$};
  \node[lab, anchor=west] at ($(c)+(\r+0.05,0.12)$)  {$a_{\gamma_k}$};
  \node[lab, anchor=west] at ($(cp)+(\r+0.05,-0.12)$) {$a'_{\gamma_k}$};
  \draw[glue] ($(c)+(205:\r+0.07)$) to[bend right=40] node[fp, midway, left, text=black!60] {$\gamma_k$} ($(cp)+(155:\r+0.07)$);
\end{scope}
\draw[pinch] (1.85,0) -- node[lab, above] {$q_{\gamma_k}\to0$} (3.25,0);
\begin{scope}[xshift=4.75cm]
  \fill[black!8, rounded corners=12pt] (-1.5,-1.6) rectangle (1.5,1.6);
  \node[pt] at (0,0.72) {};
  \node[fp, anchor=west] at (0.1,0.72) {$P'_{\gamma_k}$};
  \node[fp, anchor=east, text=black!60] at (-0.1,0.72) {$R_{(k)}$};
  \node[pt] at (0,-0.72) {};
  \node[fp, anchor=west] at (0.1,-0.72) {$P_{\gamma_k}$};
  \node[fp, anchor=east, text=black!60] at (-0.1,-0.72) {$L_{(k)}$};
\end{scope}

\begin{scope}[yshift=-3.3cm, xshift=-3.8cm]
  \draw (0,0.6) .. controls (0.9,0.32) and (1.7,0.32) .. (2.6,0.6);
  \draw (0,-0.6) .. controls (0.9,-0.32) and (1.7,-0.32) .. (2.6,-0.6);
  \draw (0,0) ellipse (0.13 and 0.6);
  \draw (2.6,0) ellipse (0.13 and 0.6);
  \draw[densely dotted, line width=0.6pt] (1.3,0.39) arc[start angle=90, end angle=-90, x radius=0.08, y radius=0.39];
  \draw[line width=1.3pt] (1.3,0.39) arc[start angle=90, end angle=270, x radius=0.08, y radius=0.39];
  \node[lab, above] at (1.3,0.42) {$a_{\gamma_k}$};
  \draw[pinch] (3.0,0) -- (3.8,0);

  \begin{scope}[xshift=4.2cm]
    \draw (0,0.6) .. controls (0.75,0.5) and (1.15,0.04) .. (1.3,0) .. controls (1.45,0.04) and (1.85,0.5) .. (2.6,0.6);
    \draw (0,-0.6) .. controls (0.75,-0.5) and (1.15,-0.04) .. (1.3,0) .. controls (1.45,-0.04) and (1.85,-0.5) .. (2.6,-0.6);
    \draw (0,0) ellipse (0.13 and 0.6);
    \draw (2.6,0) ellipse (0.13 and 0.6);
    \fill (1.3,0) circle (1.4pt);
    \node[lab, below=4pt] at (1.3,-0.05) {node};
  \end{scope}
  \draw[pinch] (7.2,0) -- (8.0,0);

  \begin{scope}[xshift=8.4cm]
    \draw (0,0.6) .. controls (0.7,0.55) and (1.05,0.3) .. (1.05,0) .. controls (1.05,-0.3) and (0.7,-0.55) .. (0,-0.6);
    \draw (0,0) ellipse (0.13 and 0.6);
    \node[pt] at (0.92,0) {};
    \node[fp, anchor=west] at (1.1,0) {$P'_{\gamma_k}$};
    \draw (4.0,0.6) .. controls (3.3,0.55) and (2.95,0.3) .. (2.95,0) .. controls (2.95,-0.3) and (3.3,-0.55) .. (4.0,-0.6);
    \draw (4.0,0) ellipse (0.13 and 0.6);
    \node[pt] at (3.08,0) {};
    \node[fp, anchor=east] at (2.9,0) {$P_{\gamma_k}$};
  \end{scope}
\end{scope}
\end{tikzpicture}
\caption{Pinching the handle that belongs to the Schottky generator $\gamma_k$. Top: as $q_{\gamma_k}\to0$, the circles $a_{\gamma_k}$ and $a'_{\gamma_k}$, which are identified by $\gamma_k$, shrink to the fixed points $P'_{\gamma_k}$ and $P_{\gamma_k}$. These become additional punctures, which carry the generators $R_{(k)}$ and $L_{(k)}$ in the Lax matrix \eqref{eq:genus_g_degenerated_Lax}. Bottom: the same degeneration on the surface. The a-cycle $a_{\gamma_k}$ is pinched to a node, and separating the two branches at the node leaves a surface of genus $g-1$ with two additional marked points.}
\label{fig:pinching}
\end{figure}
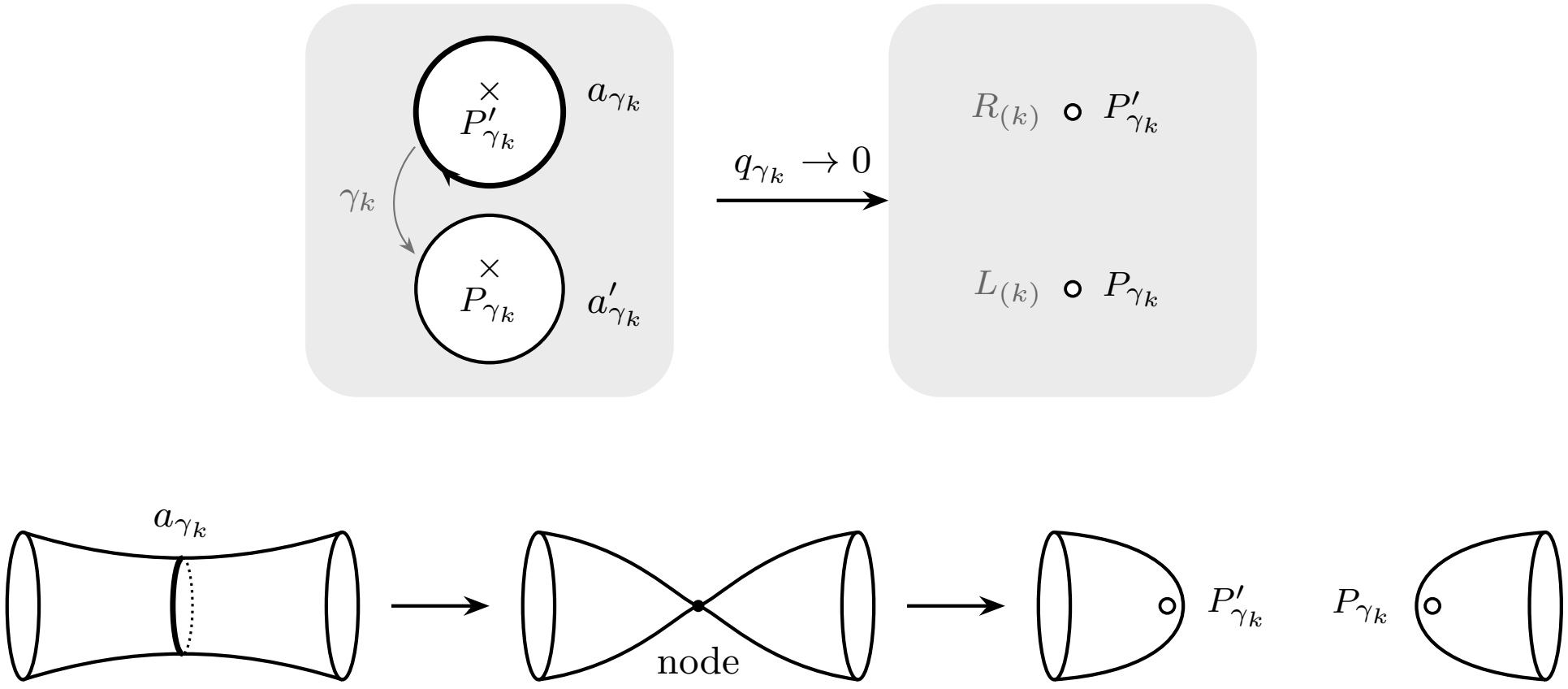

\noindent 
In the Schottky parametrisation that we are using to describe Riemann surfaces (refer to Section \ref{Ss::genus_g_integrable_model} for an explanation), the procedure of degenerating a surface from genus $g$ to genus $g-1$ consists of shrinking one pair of circles $a_{\gamma_k},a^\prime_{\gamma_k}$ to the fixed points that sit in their interior, i.e. $a_{\gamma_k}\rightarrow P^\prime_{\gamma_k},\; a^\prime_{\gamma_k}\rightarrow P_{\gamma_k}$ 
(see Figure~\ref{fig:pinching}).
In terms of the associated M\"obius transformation $\gamma_k$, the degeneration implies sending its multiplier $q_{\gamma_k}$ to zero. In the limit, the transformation and its inverse become constant maps (which are no longer of M\"obius type)
\begin{equation*}
\begin{split}
      \lim_{q_{\gamma_k}\to 0}\gamma_k(z)&= P_{\gamma_k}, \quad\forall \,z\neq P_{\gamma_k}^\prime\,,\\[2pt]
      \lim_{q_{\gamma_k}\to 0}\gamma_k^{-1}(z)&= P^\prime_{\gamma_k}, \quad\forall z\,\neq P_{\gamma_k}\ .
\end{split}
\end{equation*}
 All other generators $\gamma_j,\,j\neq k$, remain unchanged, and generate the Schottky group $\TSchottkyG $ of the degenerated surface with genus $g-1$.

\medskip

In this process, the two types of terms appearing in the Lax operator \eqref{eq::genus_g_Lax_section4} behave quite differently. To describe their degeneration, we borrow the analysis of \cite{Baune:2024biq}, which studied closely related objects. The first term we consider is the one that depends on the insertion points $z_i$, the rightmost in \eqref{eq::genus_g_Lax_section4}. This degenerates directly to the same term defined on the surface at one genus less, namely
\begin{equation}
\Theta(z,z_i|g_\text{twist})
\underset{\gamma_k\rightarrow P_{\gamma_k}}{\longrightarrow}
\sum_{\gamma\in\TSchottkyG }\;\frac{\gamma^\prime(z)}{\gamma(z)-z_i}\text{Ad}\,\tilde{g}_\text{twist}^{-1}(\gamma)
\equiv\Theta(z,z_i|\tilde{g}_\text{twist})\,,
\end{equation}
where after the limit we are summing over the Schottky group $\TSchottkyG $ of the degenerated surface, and we introduced the notation $\tilde{g}_\text{twist}$ for the twisting map $g_\text{twist}$ reduced to this surface. This result can be easily seen by rewriting the twisted Poincaré series as (recall the relation \eqref{eq::partial_fraction_Moebius})
\begin{equation}\label{eq:theta_rewriting_for_limit}
\Theta(z,w|g_\text{twist})=\sum_{\gamma\in\SchottkyG }\frac{\gamma(w)-\gamma(\infty)}{(z-\gamma(w))(z-\gamma(\infty))}\text{Ad}\,g_\text{twist}(\gamma)\ .
\end{equation}
If an element $\gamma\in \SchottkyG $ in the sum contains a non-zero power $\gamma_k^n$ of the generator $\gamma_k$ that we are degenerating, then for generic $w$ both $\gamma(w)$ and $\gamma(\infty)$ will be sent to the same point in the degeneration limit, and thus subtract to give zero. The only terms that survive in the limit are those associated with a Schottky group $\TSchottkyG $ at one genus less, that contain no power of the generator $\gamma_k$.\\
More care is needed for non-generic $w$. This is the case for the other type of terms appearing in the Lax matrix. These are expressed in terms of the functions $\omega_j (z|g_\text{twist})$, defined by fixing $w=\gamma_j^{-1}(\infty)$ in $\Theta$. In this case we have to distinguish two situations:

\begin{itemize}
    \item if $j\neq k$, then $\gamma_j^{-1}(\infty)$ is a generic point from the point of view of the limiting process, and thus we simply have
    \begin{equation}
        \omega_j(z|g_\text{twist})\underset{\gamma_k\rightarrow P_{\gamma_k}}{\longrightarrow}\omega_j(z|\tilde{g}_\text{twist}),\qquad j\neq k
    \end{equation}
    \item for $j=k$ instead $\gamma_k^{-1}(\infty)\rightarrow P_{\gamma_k}^\prime$ in the limit, and we get
    \begin{equation}
    \begin{split}
        \omega_k (z|g_\text{twist})& = \sum_{\gamma\in\SchottkyG /\langle\gamma_k\rangle}\sum_{n\in\mathbb{Z}}\frac{\gamma\gamma_k^{n-1}(\infty)-\gamma\gamma_k^{n}(\infty)}{(z-\gamma\gamma_k^{n-1}(\infty))(z-\gamma\gamma_k^{n}(\infty))}\text{Ad}\,g_\text{twist}(\gamma\gamma_k^{n})\\
        &\underset{\gamma_k\rightarrow P_{\gamma_k}}{\longrightarrow}\sum_{\gamma\in\SchottkyG /\langle\gamma_k\rangle}\frac{\gamma(P_{\gamma_k}^\prime)-\gamma(\infty)}{(z-\gamma(P_{\gamma_k}^\prime))(z-\gamma(\infty))}\text{Ad}\,\tilde{g}_\text{twist}(\gamma)\\
        & +\sum_{\gamma\in\SchottkyG /\langle\gamma_k\rangle}\frac{\gamma(\infty)-\gamma(P_{\gamma_k})}{(z-\gamma(\infty))(z-\gamma(P_{\gamma_k}))}\text{Ad}\,\tilde{g}_\text{twist}(\gamma)\text{Ad}\,g_k\\
        &=\Theta(z,P_{\gamma_k}^\prime\,|\tilde{g}_\text{twist})-\Theta(z,P_{\gamma_k}\,|\tilde{g}_\text{twist})\text{Ad}\,g_k\ .
    \end{split}
    \end{equation}
    Here, in the first line we wrote the elements $\gamma$ of the Schottky group $\SchottkyG $ as elements of the coset $\SchottkyG /\langle\gamma_k\rangle=\{\gamma_{j_1}^{n_1}\dots \gamma_{j_m}^{n_m}:\gamma_{j_m}\neq\gamma_k\}$ multiplied on the right by a power of $\gamma_k$. In the limit, only the terms having a power $\gamma_k^0=1$ or $\gamma_k^1=\gamma_k$ give a non-vanishing contribution, which we spell out in the second and third lines. These contributions can then be expressed in terms of the Poincaré series $\Theta$ of the degenerated surface. In both terms we can in fact replace the sum over $\SchottkyG /\langle\gamma_k\rangle$ with that over $\TSchottkyG $, as any element $\gamma\in \SchottkyG /\langle\gamma_k\rangle$ containing an appearance of the generator $\gamma_k$ gives a vanishing contribution.\\    
    Notice how the functions obtained after reducing  $\omega_{k}$ have additional poles in $z$ compared to those present at genus $g$, located at the fixed points $P_{\gamma_k},P_{\gamma_k}^\prime$ of the degenerated transformation $\gamma_k$ (together with their images under the elements $\gamma$ of the Schottky group $\TSchottkyG $). It was already noted by Bernard \cite{Bernard:1988yv} that in the degeneration procedure from genus $g$ to genus $g-1$ correlation functions in the WZNW model with $N$ vertex operator insertions become effectively like $(N+2)$-point ones.
\end{itemize}
Iterating the limiting procedure from genus $g$ all the way to genus zero, the Lax operator \eqref{eq::genus_g_Lax_section4} becomes thus
\begin{equation}\label{eq:genus_g_degenerated_Lax}
\begin{split}
\mathcal{L}_{[g]}^A\rightarrow\,&\sum_{j=1}^g \left(\frac{R^A_{(j)}}{z-P_{\gamma_j}^\prime}-\frac{{\text{Ad}\, g_j\,}^A{}_B\,R^B_{(j)}}{z-P_{\gamma_j}}\right)+\sum_{i=1}^N\frac{t^A_{(i)}}{z-z_i}\\[1ex]
&=\sum_{j=1}^g \left(\frac{R^A_{(j)}}{z-P_{\gamma_j}^\prime}+\frac{L^A_{(j)}}{z-P_{\gamma_j}}\right)+\sum_{i=1}^N\frac{t^A_{(i)}}{z-z_i}\equiv \tilde{\mathcal{L}}^A\left(z,z_i,P_{\gamma_j},P_{\gamma_j}^\prime\right),
\end{split}
\end{equation}
namely a Gaudin-like Lax matrix on the $(N+2g)$-punctured sphere, where $N$ punctures carry the actions $t^A_{(i)}$ of the conformal group on the fields, while the remaining $2g$ ones carry the generators of left and right translations $L^A_{(j)},R^A_{(j)}$ of the twists $g_j$.\footnote{After the degeneration the twists no longer describe the monodromy of the $G$-bundle along the handles, but the gluing of its fibres at the pairs of points $P_{\gamma_j},P^\prime_{\gamma_j}$ into which the handles have been pinched.}

Before discussing the second step of the degeneration procedure, which involves the punctures, let us briefly comment also on the result of the genus reduction procedure for the quadratic Hitchin Hamiltonian \eqref{eq::genus_g_Hamiltonian}, that we rewrite here
\begin{equation}\label{eq::genus_g_Hamiltonian_section4}
    \mathcal{H}_{[g]}(z,z_i|g_\text{twist})=\kappa_{AB}\mathcal{L}_{[g]}^A\mathcal{L}_{[g]}^B-if_{ABC}\Theta^{\text{reg}}(z|g_\text{twist})^{BC}\mathcal{L}_{[g]}^A-h^\vee Q (z|g_\text{twist})\,,
\end{equation}
where we recall $f_{ABC}$ are the structure constants of the Lie algebra, $h^\vee$ its dual Coxeter number, and the functions $\Theta^{\text{reg}}$ and $Q$ were defined in \eqref{eq:Theta_reg_and_Q}.
Apart from the explicit form of the Lax matrix components after the limit, which we have already discussed, it is straightforward to argue that in this expression \eqref{eq::genus_g_Hamiltonian_section4} only the term that is quadratic in the $\mathcal{L}_{[g]}^A$ survives the degeneration procedure. The term that is linear in $\mathcal{L}_{[g]}$ comes multiplied by $\Theta^{\text{reg}}(z|g_\text{twist})$, which is zero by definition on the sphere. In the limit from genus $g$ to $g-1$, the function simply reduces to its lower genus counterpart as it happens for $\Theta(z,z_k|g_\text{twist})$, and thus vanishes in the full degeneration to $g=0$.
\smallskip

The same holds true also for the ``constant term'' in \eqref{eq::genus_g_Hamiltonian_section4}. To convince oneself that no additional term is generated in the degeneration process, it is convenient to use the rewriting
\begin{equation}
Q(z|g_\text{twist})=\sum_{\substack{\gamma\in\SchottkyG \\ \gamma\neq 1}}\frac{q_\gamma}{(1-q_\gamma)^2}
  \left(\frac{1}{z-P_\gamma}-\frac{1}{z-P^\prime_\gamma}\right)^2\tr_{\mathrm{Ad}}\big(g_\text{twist}^{-1}(\gamma)\big)\,, 
\end{equation}
where we have encoded the elements $\gamma\in\SchottkyG $ in terms of their fixed points $P_\gamma,P^\prime_\gamma$ and multiplier $q_\gamma$. As the multiplier $q_{\gamma_k}$ of one Schottky generator is sent to zero, all the terms $\gamma$ in the sum that contain the generator $\gamma_k$ give a vanishing contribution, and the sum reduces to the Schottky group $\TSchottkyG $ of the lower genus surface.
\smallskip 

\noindent 
Let us now discuss the second and final stage of the degeneration procedure, which allows us to recover the formulas for conformal blocks. As already anticipated, this stage involves taking limits of the puncture positions in the degenerated Lax $\tilde{\mathcal{L}}$, and it is the part that depends on the choice of the OPE channel.
\smallskip 

\noindent 
In order to describe the limit, it is convenient to use on the CFT side the graph independent parametrisation $\mathcal{M}\;=\;G\,\backslash\,\left(G^g\times X^N\right)$ of the moduli space of conformal structures, and adopt the cut representation of the OPE diagrams, explained at the end of Section \ref{Ss::Casimirs_reduction_to_coset}. Recall that, in this representation, a genus $g$ diagram $\Gamma$ with $N$ external operators is rewritten as a tree $\Gamma_\text{cut}$ with $N+2g$ legs. The $N$ legs corresponding to the external operators carry the actions $t_A^{(i)}$, while the legs generated after cutting are associated to the actions describing left and right translations $L_A^{(j)},R_A^{(j)},\, j=1,\dots, g$ on the $g$ copies of $G$ in the numerator of $\mathcal{M}$. For later convenience, we introduce the notation $\mathcal{O}_j,\bar{\mathcal{O}}_j$ to label the legs generated after cutting that carry the action $L_A^{(j)}$ and $R_A^{(j)}$ respectively. The Casimirs of the genus $g$ diagram are then built from the cut diagram following the same recipe as in flat space, with the only difference that one has to consider not only the Casimirs associated to the internal edges in $\Gamma_\text{cut}$, but also those associated to the $g$ external legs $\mathcal{O}_j$ (or equivalently $\bar{\mathcal{O}}_j$).

\smallskip
From this perspective, it is immediate to see that to recover the differential equations for the genus $g$ blocks from the Lax matrix \eqref{eq:genus_g_degenerated_Lax} one can use exactly the same procedure of the genus zero case, provided that one associates the legs $\mathcal{O}_j,\bar{\mathcal{O}}_j$ of $\Gamma_\text{cut}$ carrying the action $L_A^{(j)},R_A^{(j)}$ with, respectively, the punctures $P_{\gamma_j}$ and $P_{\gamma_j}^\prime$ in the integrable model. With this identification, together with the usual one between the external fields $\phi_i$ in the block and the punctures $z_i$ in the integrable model, the procedure of Section \ref{Subs::genus_0_limiting_procedure} can indeed be applied to $\Gamma_{\text{cut}}$ without any modification.\\
In particular, we may pick any leg $\ell_*$ of $\Gamma_{\text{cut}}$ as reference leg, draw the plane representation of $\Gamma_{\text{cut}}$, and read off the sequences $s^v$, $s^\ell$ and the polynomials $g_v(\varepsilon)$, $f_\ell(\varepsilon)$ from \eqref{eq:vertex_polynomial} and \eqref{eq:edge_polynomial}. All the puncture positions in the Lax \eqref{eq:genus_g_degenerated_Lax} are then fixed according to the polynomial of the associated leg in the OPE diagram, i.e.
\begin{equation}\label{eq:positions}
  z_i=f_{i}(\varepsilon)\,,\qquad P_{\gamma_j}=f_{\mathcal{O}_j}(\varepsilon)\,,\qquad P_{\gamma_j}^\prime=f_{\bar{\mathcal{O}}_j}(\varepsilon)\ .
\end{equation}
For every vertex $v$ we then obtain, as in \eqref{eq:genus_zero_limit} 
\begin{equation}\label{eq:vertex_Lax_genus_g}
\begin{split}
  \mathcal{L}_A^{v}(z)&=\lim_{\varepsilon\to0}\,\varepsilon^{n_v}\,
  \tilde{\mathcal{L}}_A\left(\varepsilon^{n_v}z+g_v(\varepsilon),\,z_i=f_i(\varepsilon),P_{\gamma_j}=f_{\mathcal{O}_j}(\varepsilon),P_{\gamma_j}^\prime=f_{\bar{\mathcal{O}}_j}(\varepsilon)\right)\\
  &=\frac{\mathcal{T}_A^{(I_{v,1})}}{z}+\frac{\mathcal{T}_A^{(I_{v,2})}}{z-1}\,,
\end{split}
\end{equation}
where $I_{v,1}$ and $I_{v,2}$ are the sets of legs of $\Gamma_{\text{cut}}$ in the branches that develop from $v$ downwards to the left and to the right, and $\mathcal{T}_A^{(I)}$ is as usual the sum of all the actions carried by the legs in the set $I$. In particular, calling $e$ the edge attached to $v$ and developing down to its left, we have that
\begin{itemize}
    \item if $e$ is an internal line of $\Gamma_\text{cut}$ (and so is part of the spanning tree $T$ of $\Gamma$), then $\mathcal{T}_A^{(I_{v,1})}=\pm\mathcal{T}_A^{(e)}$, with the plus (minus) if $e$ is oriented downwards (upwards) in the plane representation of $\Gamma_\text{cut}$. Here $\mathcal{T}_A^{(e)}$ are the differential operators defined in \eqref{eq::edge_generator}
    \item if $e$ is one of the external legs produced by the cut (and so $e\notin T$), i.e. $e=\mathcal{O}_j$ or $e=\bar{\mathcal{O}}_j$, then $\mathcal{T}_A^{(I_{v,1})}=L_A^{(j)}$ or $R_A^{(j)}$, respectively
\end{itemize}
Analogous relations hold for the operators $\mathcal{T}_A^{(I_{v,2})}$, and $-\mathcal{T}_A^{(I_{v,1})}-\mathcal{T}_A^{(I_{v,2})}$ that sit at the residues at $1$ and $\infty$ of the vertex Lax matrix \eqref{eq:vertex_Lax_genus_g}. For any given vertex in the OPE diagram, the corresponding Lax matrix we get after the degeneration encodes thus at its poles the actions of the conformal algebra on all the three edges that meet at the vertex, from which the Casimirs are built. Indeed, if we call $\tilde{\mathcal{H}}=\kappa^{AB}\tilde{\mathcal{L}}_A\tilde{\mathcal{L}}_B$ the quadratic Hitchin Hamiltonian we get after degenerating the integrable model from the genus $g$ surface to the punctured sphere, we have, for a chosen vertex $v$
\begin{equation}\label{eq:final_limit_genus_g_Hamiltonian}
  \begin{aligned}
  \Big[\lim_{\varepsilon\to0}\varepsilon^{2n_v}\,&\tilde{\mathcal{H}}
  \left(\varepsilon^{n_v}z+g_v(\varepsilon),\,z_i=f_i(\varepsilon),P_{\gamma_j}=f_{\mathcal{O}_j}(\varepsilon),P_{\gamma_j}^\prime=f_{\bar{\mathcal{O}}_j}(\varepsilon)\right)\Big]_{z^{-2}}\\[4pt]
  &=\kappa^{AB}\,\mathcal{T}_A^{(I_{v,1})}\mathcal{T}_B^{(I_{v,1})}=\begin{cases}
    \;C^{(e)} & \text{if } e\in T\,,\\[2pt]
    \;\Delta_G^{(j)} & \text{if } e=\mathcal{O}_j\text{ or }\bar{\mathcal{O}}_j\,,
  \end{cases}
  \end{aligned}
\end{equation}
where, as before, $e$ is the left downward edge of $v$ in the plane representation of $\Gamma_\text{cut}$, and $C^{(e)},\Delta_G^{(j)}$ are the quadratic Casimirs of the genus $g$ OPE channel given in \eqref{eq::tree_casimir} and \eqref{eq::handle_casimir}, that we were aiming to recover.

\paragraph{Remark: comparison with Section \ref{Subs::genus_1_limiting_procedure}.} Before concluding this section with an explicit example, let us add a comment about the comparison with the previous subsection, where we discussed the case of genus one. The degeneration procedure explained there is the $g=1$ specialisation of the one just discussed for arbitrary genus. In particular, also there we first degenerated the torus to the punctured sphere, and then used the same prescription of genus zero to send the punctures to $0,1,\infty$, with the cut version of the thermal OPE diagram to specify the procedure.\\
In that case, however, we had to take a little extra care, due to two choices we had already made when writing down the genus one integrable model in Section \ref{Ss::genus_1_integrable_model} and the thermal Casimir equations in Section \ref{Subs::genus_1_manifolds}:
\begin{enumerate}
    \item As already discussed at the end of Section \ref{Ss::genus_g_integrable_model}, when mapping the torus to the plane coordinates $z,z_i$ we used a specific choice of Schottky parametrisation, that is the concentric one. The fixed points of its Schottky generator $\gamma$ (there is only one generator at $g=1$) are already fixed at $P_\gamma=0,P_\gamma^\prime=\infty$, and this implied that we had to impose extra rules when drawing the plane representation of the thermal OPE diagrams after cutting. One may in fact remember from Section \ref{Subs::genus_1_limiting_procedure} that we explicitly chose one of the two legs generated after cutting as reference leg, and forced the necklace edges to lie on the leftmost branch of the plane representation of the diagram.
    \item Both in the case of the integrable model and of the thermal CFT correlators, we gauge fixed the twist to the Cartan slice. While this allowed us to write more explicit formulas for the left and right actions $L_A,R_A$ on the twist, it also makes some formulas in Section \ref{Subs::genus_1_limiting_procedure} appear more complicated than their counterparts at generic genus. For the case of the CFT correlators, we have already discussed this point in Section \ref{Ss::Back to thermal Casimir equations}.
\end{enumerate}

\begin{figure}[t]
  \centering
\begin{tikzpicture}[
    edge/.style={line width=0.8pt},
    tree/.style={line width=5.5pt,black!18,line cap=round},
    vtx/.style={circle,fill,inner sep=1.3pt},
    lab/.style={font=\scriptsize,text=black!55},
    cut/.style={line width=0.7pt,dash pattern=on 2.2pt off 1.6pt,black!55},
    mid arrow/.style={postaction={decorate},decoration={markings,mark=at position #1 with {\arrow{stealth}}}},
    mid arrow/.default=0.55,
    base/.style={rectangle, fill, inner sep=0pt, minimum size=6pt},
  ]

  \coordinate (top) at (1.9,5.75);
  \coordinate (v1)  at (1.9,4.6);
  \coordinate (v3)  at (4.0,3.05);
  \coordinate (v2)  at (6.2,1.5);
  \coordinate (l1)  at (0,0);   
  \coordinate (f1)  at (2.4,0);      
  \coordinate (l2)  at (4.8,0);     
  \coordinate (r2)  at (7.6,0);   

  \draw[tree] (v1) -- (v3) -- (v2);
  \draw[edge,mid arrow]      (v1) -- (top);      
  \draw[edge,mid arrow=0.45] (l1) -- (v1);     
  \draw[edge,mid arrow]      (v1) -- (v3);           
  \draw[edge,mid arrow]      (v3) -- (v2);           
  \draw[edge]                (v3) -- (f1);           
  \draw[edge,mid arrow=0.45] (l2) -- (v2);          
  \draw[edge,mid arrow=0.62] (v2) -- (r2);       
  \foreach \p in {v3,v2} \node[vtx] at (\p) {};
  \node[base] at (v1) {};
  \draw[line width=0.6pt,fill=white] (f1) circle (1.6pt);

  \draw[cut] ($(top)+(-0.42,0.25)$) to[out=180,in=90] (-1.05,3.2) to[out=-90,in=165] ($(l1)+(-0.42,-0.25)$);
  \draw[cut] ($(l2)+(0.22,0.1)$) to[out=38,in=142] ($(r2)+(-0.22,0.1)$);

  \node[above] at (top) {$\bar{\mathcal{O}}_1$};
  \node[font=\scriptsize,anchor=west] at ($(top)+(0.38,0.3)$) {$P_{\gamma_1}^\prime=\varepsilon^{-1}$};
  \node[below] at (l1) {$\mathcal{O}_1$};
  \node[below] at ($(f1)+(0,-0.03)$) {$\phi_1$};
  \node[below] at (l2) {$\mathcal{O}_2$};
  \node[below] at (r2) {$\bar{\mathcal{O}}_2$};

  \node[anchor=east] at ($(v1)+(-0.14,0.08)$) {$v_*\!=\!v_1$};
  \node[lab,anchor=west] at ($(v1)+(0.2,0.2)$) {$s=(\,)$};
  \node[anchor=south west] at ($(v3)+(0.02,0.1)$) {$v_3$\,{\scriptsize\color{black!55}$(2)$}};
  \node[anchor=south west] at ($(v2)+(0.02,0.1)$) {$v_2$\,{\scriptsize\color{black!55}$(2,2)$}};

  \node[lab] at ($(v1)!0.3!(l1)+(-0.2,0.04)$) {1};
  \node[lab] at ($(v1)!0.3!(v3)+(0.1,0.2)$) {2};
  \node[lab] at ($(v3)!0.5!(f1)+(-0.18,0.05)$) {1};
  \node[lab] at ($(v3)!0.3!(v2)+(0.1,0.2)$) {2};
  \node[lab] at ($(v2)!0.28!(l2)+(-0.2,0.0)$) {1};
  \node[lab] at ($(v2)!0.28!(r2)+(0.2,0.0)$) {2};

  \node[anchor=north east] at ($(v1)!0.55!(v3)+(0.02,-0.08)$) {$e_3$};
  \node[anchor=north east] at ($(v3)!0.55!(v2)+(0.02,-0.08)$) {$e_4$};

  \node[lab,anchor=east] at (-0.8,-1.0) {$s^\ell$};
  \node[lab] at (0,-1.0)   {$(1)$};
  \node[lab] at (2.4,-1.0) {$(2,1)$};
  \node[lab] at (4.8,-1.0) {$(2,2,1)$};
  \node[lab] at (7.6,-1.0) {$(2,2,2)$};
  \node[lab,anchor=east] at (-0.8,-1.6) {$f_\ell(\varepsilon)$};
  \node[font=\scriptsize] at (0,-1.6)   {$P_{\gamma_1}=\varepsilon$};
  \node[font=\scriptsize] at (2.4,-1.6) {$z_1=1+\varepsilon^2$};
  \node[font=\scriptsize] at (4.8,-1.6) {$P_{\gamma_2}=1+\varepsilon+\varepsilon^3$};
  \node[font=\scriptsize] at (7.6,-1.6) {$P_{\gamma_2}^\prime=1+\varepsilon+\varepsilon^2$};

  \begin{scope}[shift={(8.2,4.95)}]
    \def\r{0.5}
    \coordinate (a) at (-1.15,0);
    \coordinate (b) at (0,0);
    \coordinate (c) at (1.15,0);
    \draw[tree] (a) -- (c);

    \draw[edge,postaction={decorate},decoration={markings,mark=at position 0.5 with {\arrow{stealth}}}]
         (a) arc[start angle=0,end angle=-360,radius=\r];
    \draw[edge,postaction={decorate},decoration={markings,mark=at position 0.5 with {\arrow{stealth}}}]
         (c) arc[start angle=180,end angle=-180,radius=\r];
    \draw[edge,mid arrow] (a) -- (b);
    \draw[edge,mid arrow] (b) -- (c);
    \draw[edge] (b) -- ++(0,-0.75) coordinate (leg);
    \draw[line width=0.6pt,fill=white] (leg) circle (1.6pt);
    \foreach \p in {b,c} \node[vtx] at (\p) {};
    \node[base] at (a) {};
    \node at ($(a)+(-\r,0)$) {$e_1$};
    \node at ($(c)+(\r,0)$)  {$e_2$};
    \node[above] at ($(a)!0.5!(b)+(0,0.05)$) {\small$e_3$};
    \node[above] at ($(b)!0.5!(c)+(0,0.05)$) {\small$e_4$};
    \node[below] at ($(leg)+(0,-0.03)$) {$\phi_1$};
    \node[lab,anchor=north west] at ($(a)+(0.02,-0.08)$) {$v_1$};
    \node[lab,anchor=north west] at ($(b)+(0.03,-0.03)$) {$v_3$};
    \node[lab,anchor=north east] at ($(c)+(-0.02,-0.08)$) {$v_2$};

    \draw[cut] ($(a)+(-\r,0)+(120:\r-0.22)$) -- ($(a)+(-\r,0)+(120:\r+0.3)$);
    \draw[cut] ($(c)+(\r,0)+(60:\r-0.22)$)   -- ($(c)+(\r,0)+(60:\r+0.3)$);
  \end{scope}
\end{tikzpicture}
  \caption{Plane representation of the dumbbell graph with one leg (small in the top right) obtained after cutting. Dashed lines connect the two halves of each cut edge. The spanning tree is shaded and arrows indicate the orientation of the edges of the diagram. Grey labels give the sequences $s^v$ and $s^\ell$. The last row lists the positions of the punctures in the integrable model associated to the different legs in the diagram, according to \eqref{eq:positions} and \eqref{eq:edge_polynomial}.}
  \label{fig:dumbbell-plane}
\end{figure}
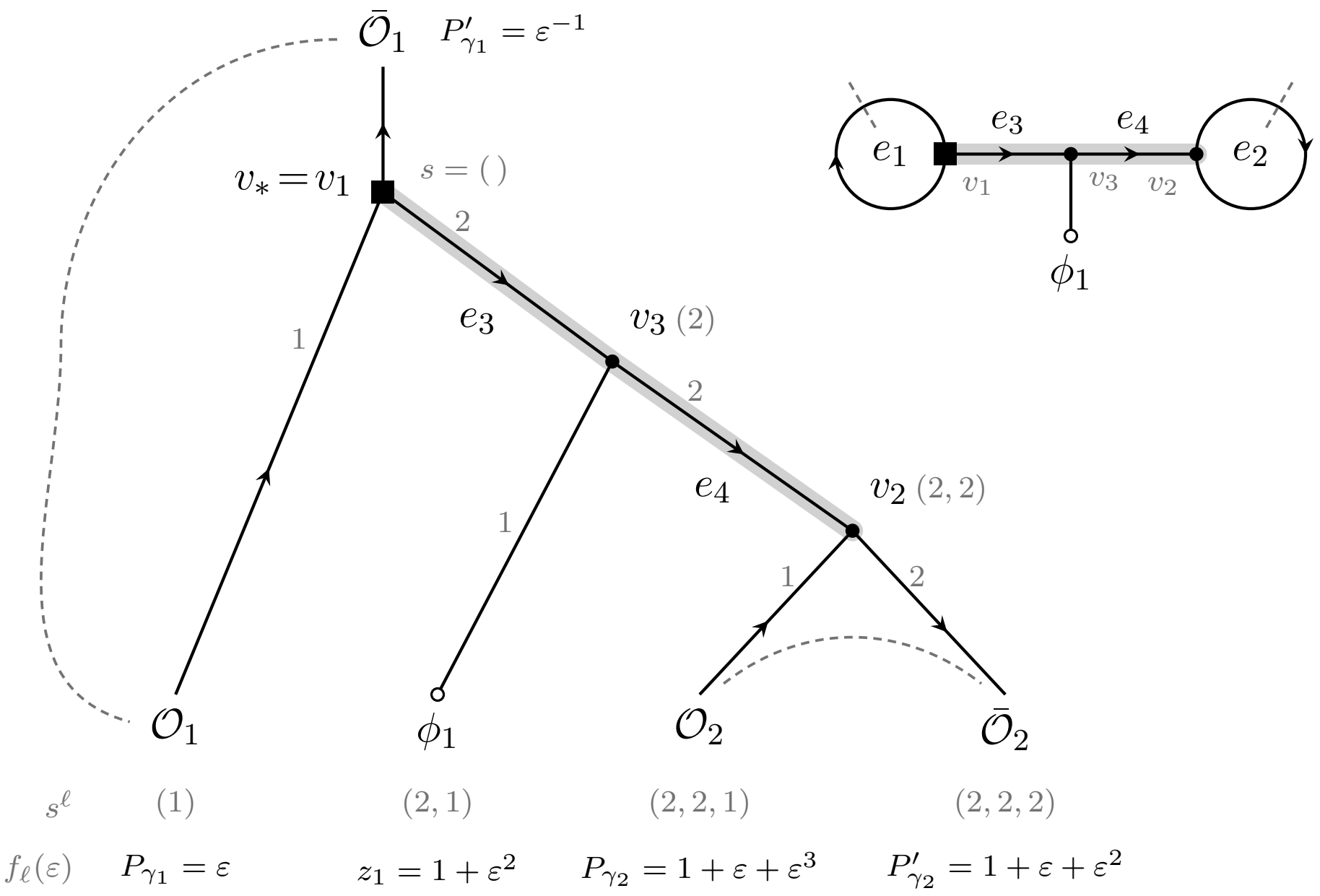

\paragraph{Example: the dumbbell graph with one leg.}
Let us illustrate the limiting procedure for the genus two graph of Figure \ref{fig:graph-and-tree}, the dumbbell graph with one external leg, whose Casimir operators were given in \eqref{eq:dumbbell_plus_leg_Casimirs}. Its cut version $\Gamma_{\text{cut}}$, which we already displayed in Figure \ref{fig:cut-graph}, has three vertices and five legs. We pick one choice of plane representation for $\Gamma_{\text{cut}}$, that we display in Figure \ref{fig:dumbbell-plane}. Using the rule \eqref{eq:positions}, we read off from it the positions of the five punctures in the integrable model after its degeneration to the sphere
\begin{equation}
  P_{\gamma_1}^\prime=\varepsilon^{-1}\,,\quad P_{\gamma_1}=\varepsilon\,,\quad z_1=1+\varepsilon^2\,,\quad
  P_{\gamma_2}=1+\varepsilon+\varepsilon^3\,,\quad P_{\gamma_2}^\prime=1+\varepsilon+\varepsilon^2\,,
\end{equation}
so that the Lax matrix \eqref{eq:genus_g_degenerated_Lax} becomes
\begin{equation}\label{eq:Lax-dumbbell}
  \tilde{\mathcal{L}}_A=\frac{R_A^{(1)}}{z-\varepsilon^{-1}}+\frac{L_A^{(1)}}{z-\varepsilon}
  +\frac{t_A^{(1)}}{z-1-\varepsilon^2} +\frac{L_A^{(2)}}{z-1-\varepsilon-\varepsilon^3}+\frac{R_A^{(2)}}{z-1-\varepsilon-\varepsilon^2}\ .
\end{equation}
The rule \eqref{eq:vertex_polynomial} tells us which polynomials to associate to the vertices
\begin{equation}
  g_{v_1}=0 \,,\quad g_{v_2}=1+\varepsilon \,,\quad g_{v_3}=1 \,,\quad 
\end{equation}
and that their depths are $n_{v_1}=0,\,n_{v_2}=2,\,n_{v_3}=1$. The vertex Lax matrices follow then from \eqref{eq:vertex_Lax_genus_g}
\begin{equation*}\label{eq:Lv1}
\begin{split}
\mathcal{L}_A^{v_1}(z)&=\lim_{\varepsilon\to0}\,\bigg(
    \frac{R_A^{(1)}}{z-\varepsilon^{-1}}
    +\frac{L_A^{(1)}}{ z-\varepsilon}
    +\frac{t_A^{(1)}}{ z-1-\varepsilon^2}
    +\frac{L_A^{(2)}}{ z-1-\varepsilon-\varepsilon^3}
    +\frac{R_A^{(2)}}{ z-1-\varepsilon-\varepsilon^2}\bigg)\\[1pt]
    &=\frac{L_A^{(1)}}{z}+\frac{t_A^{(1)}+L_A^{(2)}+R_A^{(2)}}{z-1}
  =\frac{L_A^{(1)}}{z}+\frac{\mathcal{T}_A^{(e_3)}}{z-1}\,,\qquad
  \mathcal{T}_A^{(e_3)}=\mathrm{Ad}_A^{(2)}+t_A^{(1)}\\[3pt]
\mathcal{L}_A^{v_3}(z)&=\lim_{\varepsilon\to0}\,\varepsilon\,\bigg(
    \frac{R_A^{(1)}}{\varepsilon z+1-\varepsilon^{-1}}
    +\frac{L_A^{(1)}}{\varepsilon z+1-\varepsilon}
    +\frac{t_A^{(1)}}{\varepsilon z-\varepsilon^2}
    +\frac{L_A^{(2)}}{\varepsilon z-\varepsilon-\varepsilon^3}
    +\frac{R_A^{(2)}}{\varepsilon z-\varepsilon-\varepsilon^2}\bigg)\\[1pt]
  &=\frac{t_A^{(1)}}{z}+\frac{L_A^{(2)}+R_A^{(2)}}{z-1}
   =\frac{t_A^{(1)}}{z}+\frac{\mathcal{T}_A^{(e_4)}}{z-1}\,,\qquad
  \mathcal{T}_A^{(e_4)}=\mathrm{Ad}_A^{(2)}\\[3pt]
\mathcal{L}_A^{v_2}(z)&=\lim_{\varepsilon\to0}\,\varepsilon^2\,\bigg(
    \frac{R_A^{(1)}}{\varepsilon^2 z+1+\varepsilon-\varepsilon^{-1}}
    +\frac{L_A^{(1)}}{\varepsilon^2 z+1}
    +\frac{t_A^{(1)}}{\varepsilon^2 z+\varepsilon-\varepsilon^2}
    +\frac{L_A^{(2)}}{\varepsilon^2 z-\varepsilon^3}
    +\frac{R_A^{(2)}}{\varepsilon^2 z-\varepsilon^2}\bigg)\\[1pt]
  &=\frac{L_A^{(2)}}{z}+\frac{R_A^{(2)}}{z-1} \ .
\end{split}
\end{equation*}
Taking double poles of the corresponding vertex quadratic Hamiltonian as in \eqref{eq:final_limit_genus_g_Hamiltonian} we recover the four Casimir operators \eqref{eq:dumbbell_plus_leg_Casimirs}
\begin{equation}
  \begin{aligned}
    &\mathcal{L}^{v_1}\text{ at } z=0: &\qquad \kappa^{AB}L_A^{(1)}L_B^{(1)}&=C^{(e_1)}\,,\\
    &\mathcal{L}^{v_2}\text{ at } z=0: &\qquad \kappa^{AB}L_A^{(2)}L_B^{(2)}&=C^{(e_2)}\,,\\
    &\mathcal{L}^{v_1}\text{ at } z=1: &\qquad \kappa^{AB}\big(\mathrm{Ad}_A^{(2)}+t_A^{(1)}\big)\big(\mathrm{Ad}_B^{(2)}+t_B^{(1)}\big)&=C^{(e_3)}\,,\\
    &\mathcal{L}^{v_3}\text{ at } z=1: &\qquad \kappa^{AB}\,\mathrm{Ad}_A^{(2)}\,\mathrm{Ad}_B^{(2)}&=C^{(e_4)}\,.
  \end{aligned}
\end{equation}
Other choices of reference leg lead to the same operators.

\section{From Class \texorpdfstring{$\mathcal{S}$}{S} Theories to Conformal Blocks}
\label{S:From Class S Theories to Conformal Blocks}

In the previous section, we have located the theory of conformal blocks for conformally flat genus-$g$ manifolds on the map of Hitchin integrable systems. As we stressed before, there is another area of physics with close links to Hitchin systems, namely the wide arena of supersymmetric gauge theories and in particular four-dimensional $\mathcal{N}=2$ supersymmetric gauge theories of class $\mathcal{S}$ \cite{Gaiotto:2009we,Gaiotto:2009hg}. The goal of this section is to put these two different contexts together on the same map and to extract a direct dictionary between supersymmetric gauge theories of class $\mathcal{S}$ and conformal blocks. As we shall see, this link can readily be applied to the construction of conformal blocks in case the corresponding supersymmetric gauge theory is Lagrangian, which, in the language of conformal kinematics, is equivalent to the blocks having a single tensor structure.

In the first subsection, we present a very short review of class $\mathcal{S}$ theories, mostly in order to introduce some of the terminology. Then we move on to the dictionary in the second subsection. Finally, we illustrate the construction of conformal blocks from partition functions of class $\mathcal{S}$ theories through the example of scalar four-point blocks in $d=1$ and $d=4$ dimensions (these blocks are of course well known). Possible extensions to other cases will be touched upon in the concluding section.

\subsection{A lightning review of class \texorpdfstring{$\mathcal{S}$}{S} theories}
\label{SS:6d-origin}

As we described in the introductory paragraph to this section, our main goal here is
to set up a dictionary between supersymmetric gauge theories of class $\mathcal{S}$ and
conformal blocks. Before we get there, we need to introduce some of the vocabulary that
appears in the class $\mathcal{S}$ column of the dictionary in
Section~\ref{SS:classS-to-Hitchin}. We refer e.g. to
\cite{Gaiotto:2009we,Gaiotto:2009hg,Teschner:2014oja,LeFloch:2020uop} for details.

\paragraph{Six-dimensional origin and duality frames.}
Theories of class $\mathcal{S}$ descend from six-dimensional $\mathcal{N}=(2,0)$ superconformal field theories, which are labelled by a simply-laced Lie algebra $\mathfrak{g}$ and possess neither a Lagrangian nor any dimensionless parameter; for $\mathfrak{g}=A_{n-1}$ they describe a stack of $n$ M5-branes. Compactification on a Riemann surface $\Sigma_{g,N}$ of genus $g$ with $N$ punctures, with a partial topological twist that preserves $\mathcal{N}=2$ supersymmetry, yields a four-dimensional theory of class $\mathcal{S}$ \cite{Gaiotto:2009we,Gaiotto:2009hg}. The punctures are codimension-two defects of the six-dimensional theory. Some class $\mathcal{S}$ theories are ordinary gauge theories of vector multiplets and hypermultiplets, which can be described in conventional terms using Lagrangians. Many others involve strongly coupled building blocks without a known
Lagrangian description, such as the $T_n$ theories with $n\geq3$, associated with a sphere with three
full punctures \cite{Gaiotto:2009we}. A given theory typically admits several
descriptions, one for every pants decomposition of $\Sigma_{g,N}$ into three-punctured
spheres. As we have seen above, we can encode a pants decomposition in a trivalent graph
$\Gamma$ with $g$ loops and $N$ legs and call it a duality frame. Different duality
frames are related by S-duality. In our application, $\mathfrak{g}$ is the complexified
conformal algebra, which for $d=4$ is isomorphic to $\mathfrak{sl}(4)$ and thus selects
the theory of type $A_3$.

\paragraph{Couplings, degenerations and trinions.}
The four-dimensional theory depends on the complex structure of $\Sigma_{g,N}$ but not
on its metric. The $E=3g-3+N$ complex structure moduli are its exactly marginal couplings.
In the duality frame $\Gamma$, every internal edge $e$ corresponds to a tube in
$\Sigma_{g,N}$ whose plumbing parameter $q_e$ plays the role of the exponentiated
complexified coupling of a gauge group $G_e$. When we go to the weak coupling limit
$q_e\to0$, the tube is pinched to a node and the vector multiplet of $G_e$ decouples.
What used to be the gauge group becomes the diagonal subgroup of a flavour symmetry
$G_e\times G_e$ of the two punctures into which the node opens. We refer to this
process as \textit{ungauging} of the gauge symmetry $G_e$. When all couplings are
sent to zero, the surface degenerates maximally into $2g-2+N$ three-punctured
spheres, and the theory falls apart into trinions, also called fixtures
\cite{Chacaltana:2010ks}. These have no exactly marginal gauge couplings and are characterised
by the types of their three punctures. Conversely, the full theory is assembled from its trinions by gauging diagonal subgroups of their flavour symmetries, one for every internal edge of $\Gamma$. A duality frame is Lagrangian if all of its trinions consist of free hypermultiplets, which is always the case for $\mathfrak{g}=A_1$. For $\mathfrak{g}=A_3$ on the other hand, the interacting trinions include e.g. $T_4$ and the rank-one Minahan-Nemeschansky theory with $E_7$ flavour symmetry \cite{Minahan:1996cj,Chacaltana:2010ks}. Which one appears depends on the nature of the punctures, see below.

\paragraph{Punctures and masses.}
Regular punctures are labelled by embeddings of $\mathfrak{sl}(2)$ into $\mathfrak{g}$, up to conjugation \cite{Gaiotto:2009we,Chacaltana:2012zy}. For $\mathfrak{g}=A_{n-1}$, such embeddings may be labelled by partitions $\lambda$ of $n$, which are called Nahm partitions. A puncture carries a flavour symmetry $\mathfrak{f}_\lambda$ which is given by the centraliser of the embedded $\mathfrak{sl}(2)$. If the integer $a$ occurs $r_a$ times in $\lambda$, then $\mathfrak{f}_\lambda$ is the traceless part of the direct sum of the algebras $\mathfrak{u}(r_a)$. Hence, the full puncture $[1^n]$ carries the largest flavour symmetry $\mathfrak{su}(n)$, the so-called minimal puncture $[n-1,1]$ carries a single $\mathfrak{u}(1)$, and the partition $[n]$ describes the absence of a puncture. The
theory can be deformed by masses for these flavour symmetries, which take values in a
Cartan subalgebra of $\mathfrak{f}_\lambda$. We refer to them as the masses of the puncture. 
In a Lagrangian duality frame, the masses of the hypermultiplets are linear combinations of 
the masses of the adjacent punctures, determined by the trinions of the frame. A puncture 
of type $\lambda$ therefore carries $\sum_a r_a  -1$ mass parameters. For $\mathfrak{g}=A_3$, 
the partitions $[1^4]$, $[2,1,1]$, $[2,2]$, $[3,1]$ and $[4]$ come with three, two, one,
one and no masses, respectively, see Table~\ref{tab:punctures}. The theory is
superconformal when all masses vanish. Gauge groups $SU(n)$ arise from tubes that
join two full punctures, whereas collisions of other punctures can produce smaller
gauge groups \cite{Chacaltana:2010ks}.

\paragraph{Coulomb branch.}
Coulomb branch operators are the $\mathcal{N}=2$ chiral primary operators whose scaling weights assume the minimal values that are allowed by their $U(1)_r$ charge, and the Coulomb branch is the space of vacua parametrised by their expectation values. At a generic point, the low energy 
theory is an abelian gauge theory, encoded in a Seiberg-Witten curve together with a meromorphic differential \cite{Seiberg:1994rs, Seiberg:1994aj}. For $\mathfrak{g}$ of type $A_{n-1}$, the Seiberg-Witten curve of a class $\mathcal{S}$ theory is the $n$-sheeted cover of $\Sigma_{g,N}$ in $T^*\Sigma_{g,N}$ given by
\begin{equation}\label{eq::SW-curve}
x^n+\phi_2\,x^{n-2}+\phi_3\,x^{n-3}+\dots+\phi_n\;=\;0\ ,\qquad \lambda_{\text{SW}}\;=\;x\,dz\ ,
\end{equation}
where $x$ is the fibre coordinate and $\lambda_{\text{SW}}$ is the Seiberg-Witten differential \cite{Gaiotto:2009we}. The coefficients $\phi_k$ are meromorphic $k$-differentials, locally of the form $f(z)\,dz^k$, with poles at the punctures. For a fixed type of punctures, these $k$-differentials form a finite-dimensional space, and the expectation values of the Coulomb branch operators of dimension $k$ are the expansion coefficients of $\phi_k$ in a basis of this space. Masses fix the leading pole coefficients, and the expectation values are then the coefficients that remain free. In a duality frame, the Coulomb branch operators split into those of the gauge groups and those of the interacting trinions. Every gauge group $G_e$ contributes the invariants $\mathrm{tr}\,(\Phi_e)^k$ of its adjoint scalar $\Phi_e$, one for each degree of a Casimir element of $G_e$. At weak coupling, their expectation values are, up to instanton corrections, symmetric functions of the eigenvalues $a_e$ of $\Phi_e$. The interacting trinions have no vector multiplets of their own. Their Coulomb branch operators are those of isolated superconformal theories, such as the single operator of dimension three of the $T_3$ theory or of dimension four of the $E_7$ theory, and their expectation values provide further parameters $u_v$. On the curve, the $a_e$ fix the leading pole coefficients of the $\phi_k$ at the two punctures into which the edge $e$ opens in the maximal degeneration, while the $u_v$ are the coefficients on the trinion $v$ that remain free once all its leading pole coefficients are fixed. We refer to both $a_e$ and $u_v$ as Coulomb parameters.

\paragraph{Surface operators.}
Gauge theories also admit half-BPS surface operators, which are supported on a plane in $\mathbb{R}^4$. Following Gukov and Witten \cite{Gukov:2006jk}, a surface operator for a gauge group $G_e$ is defined by prescribing a holonomy of the gauge field around the plane together with a two-dimensional theta angle, both valued in a maximal torus of $G_e$. Along the defect, the gauge symmetry is broken to the subgroup that commutes
with these data. For generic data, the unbroken gauge symmetry is the maximal torus
itself, and the resulting full surface operator carries the largest possible number
of complex parameters, namely $\mathrm{rank}\,G_e$. Since every gauge group of a duality
frame can carry its own full surface operator, we obtain up to $\mathrm{rank}\,G_e$
parameters $x_k$ for every internal edge $e$. An interacting trinion, on the other
hand, comes with no gauge group, and hence we cannot use the same construction to
associate parameters with the trinions. From now on we therefore restrict to Lagrangian
theories, i.e.\ to theories that are glued from free trinions.

\paragraph{Partition functions.}
Lagrangian theories can be studied by localisation in the $\Omega$-back\-ground \cite{Nekrasov:2002qd}, which rotates the two planes $\mathbb{C}_1$ and $\mathbb{C}_2$ of $\mathbb{R}^4$ with parameters $\varepsilon_1$ and $\varepsilon_2$. Nekrasov's partition function depends on the Coulomb parameters $a$, the masses $m$ of the punctures, which in turn determine the hypermultiplet masses $\mu$, the couplings $q$ and on $\varepsilon_{1,2}$. Full surface operators placed along the plane $\mathbb{C}_2$ add a dependence on the additional parameters $x$ \cite{Gaiotto:2009fs,Alday:2010vg,Kanno:2011fw} of the surface operators we discussed in the previous paragraph. In the Nekrasov--Shatashvili
(NS) limit \cite{Nekrasov:2009rc}, $\varepsilon_1$ tends to zero while $\varepsilon_2$ is kept fixed. Since the two parameters are then treated so asymmetrically, we denote $\varepsilon_2$ by $\hbar$. In the NS limit, the partition function without a defect is singular, and its leading behaviour
\begin{equation}\label{eq::NS-limit}
Z_\textrm{bulk}(a,m,q;\varepsilon_1,\hbar)\;\sim\;\exp\Big(\frac{1}{\varepsilon_1}\,\mathcal{W}(a,m,q;\hbar)\Big)\,,
\end{equation}
defines a function $\mathcal{W}$, known as the effective twisted superpotential \cite{Nekrasov:2009rc}.
A surface operator along the plane $\mathbb{C}_2$ sits at a point of the plane $\mathbb{C}_1$, whose rotation is switched off in the NS limit, and does not change this singularity. Hence, the normalised defect partition function
\begin{equation}\label{eq::NS-defect}
\psi(x;a,m,q;\hbar)\;=\;\lim_{\varepsilon_1\to0}\,\frac{Z_\textrm{defect}(a,m,q,x;\varepsilon_1,\hbar)}{Z_\textrm{bulk}(a,m,q;\varepsilon_1,\hbar)}\,,
\end{equation}
is finite. For given Coulomb parameters and masses, it is a function of $\hbar$, of
the parameters $x_k$ of the surface operators and of the surface moduli $q_e$. The
expectation values of the Coulomb branch operators also remain finite in this limit
and are determined by the function $\mathcal{W}$. For the quadratic operators of the
gauge groups, for example, they are given by the derivatives of $\mathcal{W}$ with
respect to $\log q_e$, up to the normalisation. Moreover, $\psi$ is a joint eigenfunction
of a family of commuting differential operators in the variables $x_k$, with these
expectation values as their eigenvalues \cite{Nekrasov:2009rc,Alday:2010vg,Frenkel:2015rda}.
In this sense, the Coulomb branch operators are quantised into the Hamiltonians of an
integrable system with Planck constant $\hbar$, in which the $x_k$ serve as coordinates
and the $q_e$ as parameters.

\subsection{Integrability and the dictionary}
\label{SS:classS-to-Hitchin}

Every class $\mathcal{S}$ theory comes with a complex integrable system, the Hitchin system on $\Sigma_{g,N}$ with structure group $G$ \cite{Donagi:1995cf,Gaiotto:2009we,Gaiotto:2009hg}; see e.g.~\cite{Teschner:2014oja,LeFloch:2020uop} for a review. Classically, its phase space consists of pairs of a holomorphic $G$-bundle on $\Sigma_{g,N}$, with parabolic structures at the punctures, and a Lax matrix - a $\mathfrak{g}$-valued meromorphic one-form whose residues at the punctures are constrained by the puncture data. As we saw at the end of Section~\ref{SS:6d-origin}, the class
$\mathcal{S}$ theory quantises this system in the NS limit, with Planck constant $\hbar$ \cite{Nekrasov:2009rc,Teschner:2010je,Teschner:2013tqy}, and we work with the quantum system throughout this section. Its wavefunctions are functions on the space $\mathrm{Bun}^{\text{par}}_G(\Sigma_{g,N})$ of bundles with parabolic structures, and the entries of its Lax matrix $\mathcal{L}$ are first order differential operators. A degenerate version of
this system, with $G$ the complexified conformal group, governs conformal blocks, as shown in Sections~\ref{S:Sewing Conformally Flat Manifolds} to~\ref{S:Hitchin}. There, the bundles are parametrised by the twists and the insertion points, and $\mathcal{L}$ is $\hbar$ times the Lax
matrices of Sections~\ref{S:WZNW Models and Critical Level Integrable Systems} and~\ref{S:Hitchin}. The classical Lax matrix $\mathcal{L}_{\text{cl}}$ is recovered as $\hbar$ tends to zero with $\hbar$ times the weights of all fields held fixed. In the text below, we go through
Table~\ref{tab:classS-dictionary} group by group, relating class $\mathcal{S}$ first to the quantum Hitchin system and then to conformal blocks, setting $d=4$ where details depend on the dimension.

 \begin{table}[h]
\centering
\renewcommand{\arraystretch}{1.3}
\small
\newcolumntype{P}[1]{>{\raggedright\arraybackslash}p{#1}}
\begin{tabular}{P{2.0cm}P{3.5cm}P{3.9cm}P{3.5cm}}
\toprule
 & Class $\mathcal{S}$ & Hitchin system & Conformal blocks \\
\midrule
\multirow{3}{=}{\textit{Algebra\\ \quad \& \\ surface}}
 & type $\mathfrak{g}$ of the \qquad \qquad 6D (2,0) theory
 & Lie algebra \qquad \qquad \qquad $\mathcal{L}$ takes values in
 & $d$-dimensional \qquad \qquad conformal algebra \\
 & $2D$ compactification surface $\Sigma_{g,N}$
 & base curve $\Sigma_{g,N}$
 & \textit{none}\\
 & duality frame of \qquad \qquad 4D class $\mathcal{S}$ theory
 & pants decomposition\qquad  of the surface $\Sigma_{g,N}$
 & sewing graph $\Gamma_{g,N}$ \qquad for genus-$g$
 manifold \\
\midrule
\multirow{2}{=}{\textit{Surface moduli  \&  degeneration }}
 & gauge couplings
 & complex structure moduli of surface $\Sigma_{g,N}$
 & \textit{none} \\
 & weak gauge \qquad \qquad coupling limits & maximal degenerations
 \qquad of the surface $\Sigma_{g,N}$ &  OPE channels \qquad \qquad in CFT$_d$\\
\midrule
\multirow{2}{=}{\textit{Cutting\\ \& trinions}}
 & ungauging $G_e$
 $\rightarrow$ flavour sym. $G \times G$
 & pinching a cycle \qquad \qquad $\rightarrow$ pair of punctures
 & cutting edge into \qquad  pair of legs \\
 & trinion/fixture
 & Hitchin system on $\Sigma_{0,3}$
 & three-point function \\
\midrule
\multirow{2}{=}{\textit{Punctures}}
 &  Nahm partition $\lambda_i$
 & type of $\mathfrak{g}$ representation
 at the puncture $z_i$
 & type of external field $\phi_i$ inserted at $x_i$\\
 & masses $m_i$
 & Casimir values of $\mathrm{Res}_{z_i}\mathcal{L}$
 & weights ($\Delta_i$, spins) \\
\midrule
\multirow{2}{=}{\textit{Observables}}
 & Coulomb branch operators of degree $k$
 & commuting Hamiltonians of degree $k$
 & Casimir/vertex operators of order $k$\\
 & Coulomb parameters
 & eigenvalues of the Hamiltonians
 & weights of fields $\mathcal{O}_e$ $\&$ tensor structure labels\\
\midrule
\multirow{2}{=}{\textit{Partition functions*}}
& parameters of the full surface operators
 & coordinates in $\mathrm{Bun}^\text{par}_G(\Sigma_{g,N})$
 & cross ratios in
   $\mathcal{M}=G\backslash(G^g\times X^N)$
 \\ &
 NS partition function with surface operators in weak coupling limit
 & joint eigenfunctions of Hamiltonians for maxi- mal degeneration of
 $\Sigma_{g,N}$
 & conformal blocks in OPE channel $\Gamma_{g,N}$ \\
\bottomrule
\end{tabular}
\caption{Dictionary between selected notions in 4D class $\mathcal{S}$ theories,
quantum Hitchin systems with Planck constant $\hbar$, and $d$-dimensional conformal blocks for
$N$-point functions of scalar fields on conformally flat manifolds considered in this work. The
asterisk in the last group of entries is a reminder that, as formulated, these only apply to
Lagrangian theories. Conformal blocks with non-trivial tensor structures require class
$\mathcal{S}$ theories without a Lagrangian description.}
\label{tab:classS-dictionary}
\end{table}

\paragraph{Algebra and surface.}
The Seiberg-Witten curve \eqref{eq::SW-curve} of a class $\mathcal{S}$ theory of type $\mathfrak{g}$
is the spectral curve of the classical Hitchin system on $\Sigma_{g,N}$, i.e.\ the $k$-differentials
$\phi_k$ are the coefficients of the characteristic polynomial of $\mathcal{L}_{\text{cl}}$
\cite{Gaiotto:2009we,Gaiotto:2009hg}. The type thus fixes the Lie algebra in which $\mathcal{L}$
takes values, and the compactification surface is the base curve of the Hitchin system. The
integrable system itself does not depend on the duality frame. In
Section~\ref{S:WZNW Models and Critical Level Integrable Systems}, the Hitchin systems arose from
WZNW models on $\Sigma_{g,N}$ upon going to the critical level. The target of the WZNW model is the
complexified conformal group, and the Lax matrices are given by the current Ward identities, see
equations \eqref{eq:Laxgenus0}, \eqref{eq::genus_1_Lax} and
\eqref{eq::genus_g_WZW_Ward_identities}. There, $\Sigma_{g,N}$ is an auxiliary worldsheet whose
genus and number of punctures agree with those of the conformally flat manifold $\mathcal{X}$ of
Section~\ref{SS:sewing}, but which is otherwise not visible in the $d$-dimensional theory. In the
dictionary, $\mathfrak{g}$ is the complexified conformal algebra, which is of ADE type for $d=1$
and for even $d$, and a duality frame corresponds to a sewing graph $\Gamma$ of $\mathcal{X}$,
which likewise affects only the description, see
Section~\ref{Ss::Reduction to a graph independent description}.

\paragraph{Surface moduli and degeneration.}
The gauge couplings, i.e.\ the complex structure moduli of $\Sigma_{g,N}$, are parameters of the Hitchin
Hamiltonians, such as the positions of the punctures in the Gaudin model or the modulus of the torus in
the elliptic Calogero-Moser model of the $\mathcal{N}=2^*$ theory \cite{Donagi:1995cf,DHoker:1997hut}.
In the frame $\Gamma$, the couplings $q_e$ are plumbing parameters near the boundary point labelled by
$\Gamma$ of the Deligne-Mumford compactification, and the weak coupling limit is the maximal degeneration
at this point. These are the points at which conformal blocks live. In Section~\ref{S:Hitchin}, Casimir
operators arose from Hitchin Hamiltonians only after the maximal degeneration selected by the OPE channel,
see the limits \eqref{eq:genus_zero_limit} and \eqref{eq:genus_one_final_limit} at genus zero and one. For
higher genus, we performed the degeneration in two steps \eqref{eq:genus_g_degenerated_Lax} and
\eqref{eq:vertex_Lax_genus_g}. The complex structure moduli must not be confused with the conformal
moduli of the conformally flat manifold, such as the temperature and the angular fugacities. The latter
are coordinates on the space on which the Hamiltonians act. In the dictionary, gauge couplings have no
counterpart in the rightmost column, and the weak coupling limit of the frame $\Gamma$ is the OPE
channel $\Gamma$, so that changes of the OPE channel correspond to changes of the duality frame.

\paragraph{Cutting and trinions.}
Sending a coupling $q_e$ to zero pinches a cycle to a node, which opens into two full punctures
whose masses, defined in the paragraph on punctures below, are the eigenvalues of $a_e$ and
$-a_e$. Ungauging $G_e$ thus turns its Coulomb parameters into the mass parameters of the two new
punctures. Conversely, gluing two full punctures is a quantum Hamiltonian reduction, which
restricts to wavefunctions that are annihilated by the sum of the residues at the two punctures.
A trinion corresponds to the Hitchin system on the three-punctured sphere. Its configuration space
is the space $(G/P_1\times G/P_2\times G/P_3)/G$ of parabolic structures at the three punctures up
to the action of $G$, with the partial flag manifolds $G/P_i$ described in the next paragraph. Its
dimension is that of the Coulomb branch of the trinion, see Table~\ref{tab:trinions}, i.e.\ the
number of its Hamiltonians. On the side of conformal blocks, cutting the $g$ edges outside the spanning tree
produced the graph $\Gamma_{\text{cut}}$ of Section~\ref{Ss::Casimirs_reduction_to_coset}, whose new
legs sit at the punctures into which the handles are pinched, see equation \eqref{eq:positions}. The
maximal degeneration then attaches to every vertex a Lax matrix on a three-punctured sphere, see
equation \eqref{eq:vertex_Lax_genus_g}, whose Hamiltonians encode the Casimir operators of the adjacent
edges and vertex differential operators \cite{Buric:2021ywo}. The latter act on the cross ratios of
the three-point function at the vertex, which are built from the insertion points and polarisations
of the three fields. In the dictionary, ungauging $G_e$
corresponds to cutting the edge $e$ into two legs, on which $G_e\times G_e$ acts by left and right
translations of the gluing element, and the masses of the two punctures are set by the weights of the field $\mathcal{O}_e$ exchanged along $e$. A trinion corresponds to the three-point function at a vertex,
its configuration space to the space of cross ratios of this three-point function, and its Coulomb
parameters $u_v$ label the three-point tensor structures that diagonalise the vertex differential
operators. A frame is thus Lagrangian precisely when its OPE channel involves no tensor structure
labels. In $d=4$, a vertex with one scalar and two generic fields is realised by the $E_7$ theory.
Its vertex differential operator is of fourth order in one cross ratio and depends on seven
parameters \cite{Buric:2021ttm}, matching the Coulomb branch operator of degree four and
the seven masses, and it is the quantised Seiberg-Witten curve of the $E_7$ theory
\cite{Etingof:2010av,Argyres:2023crg}.

\paragraph{Punctures.}
For the Lie algebra $\mathfrak{sl}(n)$, consider a Nahm partition $\lambda=[a_1,\dots,a_p]$ and
write $n\times n$ matrices in blocks of sizes $a_1,\dots,a_p$. The block diagonal, block upper
triangular and strictly block upper triangular matrices form the Levi subalgebra
$\mathfrak{l}_\lambda$, the parabolic subalgebra $\mathfrak{p}_\lambda$ and its nilradical
$\mathfrak{n}_\lambda$, respectively \cite{BorhoKraft1979}, and $P_\lambda$ denotes the parabolic
subgroup with Lie algebra $\mathfrak{p}_\lambda$. At a puncture $z_i$ of type $\lambda$, the
components of $\hbar^{-1}\mathrm{Res}_{z_i}\mathcal{L}$ act by first order differential operators
on functions on the partial flag manifold $G/P_\lambda$, the configuration space of the puncture,
in a representation that is induced from a character of $P_\lambda$ fixed by the masses. On the
side of conformal blocks, these are the operators of equation \eqref{eq:Laxgenus0} acting on the
field $\phi_i$, and $G/P_\lambda$ is the space of its insertion points and polarisations. In
$d=4$, this is the space $X$ of equation \eqref{eq::flag_manifold} for scalars, with
$\lambda=[2,2]$, and its extension by one or two projective lines of polarisations for chiral
fields, $[2,1,1]$, and generic fields, $[1^4]$.  The masses at the puncture of a field with conformal weight
$\Delta$ and spins $(l_1,l_2)$ are then the four numbers
\begin{equation}\label{eq::mass-eigenvalues}
m_{\sigma_1\sigma_2}\;=\;\tfrac12\big(\sigma_1\delta_1+\sigma_2\delta_2+\sigma_1\sigma_2\delta_3\big)\ ,\qquad (\delta_1,\delta_2,\delta_3)\;=\;\hbar\,\big(\Delta-2,\,l_1+1,\,l_2\big)\ ,
\end{equation}
where the signs $\sigma_1$ and $\sigma_2$ take the values $\pm1$. Here, $\delta$ is $\hbar$ times
the $\rho$-shifted weight of the field, and the masses of the punctures are its eigenvalues in the 
four-dimensional representation of $\mathfrak{sl}(4)$. Because of the $\rho$-shift, they form 
strings with spacing $\hbar$, whose lengths are the parts of $\lambda$.  The centers of the strings 
are the mass parameters of the flavour symmetry of the puncture. For a scalar, for instance, the four 
masses form two strings of length two, centered at plus and minus one half of $\hbar(\Delta-2)$. In 
the classical limit, the strings collapse, and the residue of $\mathcal{L}_{\text{cl}}$ lies in
\cite{Chacaltana:2010ks,Chacaltana:2012zy}
\begin{equation}\label{eq::residue-sheet}
\mathrm{Res}_{z_i}\mathcal{L}_{\text{cl}}\;\in\;\mathcal{O}_{\lambda,m}\;=\;\big\{\,g\,(m+n)\,g^{-1}\ :\ n\in\mathfrak{n}_\lambda\,,\ g\in G\,\big\}\ ,
\end{equation}
where $m$ is the element of the center of $\mathfrak{l}_\lambda$ whose eigenvalues are the
classical limits of the strings. For pairwise distinct masses, this is the coadjoint orbit of
$m$, and for vanishing masses the closure of the nilpotent orbit with the Hitchin partition
$\lambda^T$. It is a cotangent bundle of $G/P_\lambda$, twisted by the masses, i.e.\ the classical
phase space of the puncture. In the dictionary, Nahm partitions correspond to types of external
fields and masses to their weights.

\paragraph{Observables.}
The Coulomb branch operators of degree $k$ correspond to the commuting Hamiltonians\footnote{The Coulomb branch operators correspond to a family of commuting Hamiltonians that does not depend on the spectral parameter $z$, but only on the complex structure moduli. For example, at genus zero, they are the counterparts of the operators $\Ham_i$ of \eqref{eq::KZ}, rather than the $z$-dependent Hamiltonians $\mathcal{H}_{(p)}$ of \eqref{eq::Hitchin_Hamiltonians}, from which the former can be extracted. Here we refer to both as Hamiltonians, and the distinction should be clear from the context.} of degree
$k$, whose eigenvalues are the expectation values of the Coulomb branch operators in the NS limit. Classically, these Hamiltonians are the expansion coefficients of the $\phi_k$ appearing in the characteristic polynomial of $\mathcal{L}_\text{cl}$, whose maximal pole orders $p_k$ are given in Table~\ref{tab:punctures}. In the quantum system,
they are generated by a quantum characteristic polynomial, a suitably ordered determinant of
$\hbar\partial_z-\mathcal{L}(z)$ \cite{Talalaev2004,ChervovTalalaev2006}, with analogous
constructions for orthogonal Lie algebras \cite{Molev2013BCD,Molev2013Pfaffian}. In the frame
$\Gamma$, the Hamiltonians split into $\mathrm{rank}\,G_e$ Hamiltonians for every internal edge,
whose weak coupling eigenvalues are the Casimir values of the representation at the node and
hence functions of $a_e$, and the Hamiltonians of the interacting trinions, with eigenvalues
$u_v$. On the side of conformal blocks, Section~\ref{S:Hitchin} established that the double poles
of the quadratic Hamiltonian of the vertex Lax matrices are the quadratic Casimir operators
\eqref{eq::handle_casimir} and \eqref{eq::tree_casimir}, see equation
\eqref{eq:final_limit_genus_g_Hamiltonian}. Higher Hamiltonians are expected to give the higher
Casimir operators \eqref{eq::tree_casimir_higher} and the vertex differential operators, as is
known at genus zero \cite{Buric:2021ywo}, and the quantum characteristic polynomial provides
natural candidates for them. In the dictionary, Coulomb branch operators of degree $k$ correspond, in the weak-coupling limit, to Casimir and vertex differential operators of order $k$. The Coulomb parameters $a_e$ are fixed by the weights of the exchanged fields, and the $u_v$ by the tensor structure labels. Explicitly, the edge $e$ opens into two full punctures whose masses are the eigenvalues of $a_e$ and $-a_e$, so that these eigenvalues are given by equation \eqref{eq::mass-eigenvalues} for the conformal weight $\Delta_e$ and the spins $(l_{1,e},l_{2,e})$ of the exchanged field $\mathcal{O}_e$. Weyl images of $a_e$ correspond to the other solutions of the Casimir equations. One illustrative example is provided by the thermal one-point function of a scalar, which corresponds to the torus with one $[2,2]$ puncture. Its vertex Hamiltonians, of degrees two, three, four and four, provide the three Casimir operators of the necklace edge and the vertex differential operator of the $E_7$ trinion. These operators act on four cross ratios, three fugacities and the position of the field.

\paragraph{Partition functions.}
The rows of this part of the table, marked with an asterisk, apply to Lagrangian theories only. On the side of the CFT, this corresponds to conformal blocks without tensor structure labels. For partition functions and alternative realisations of non-Lagrangian trinions, we refer to
\cite{Bao:2013pwa,Mitev:2014isa,Coman:2019eex,Baume:2021qho,Distler:2022yse}. In the NS limit, the
function $\mathcal{W}$ of equation \eqref{eq::NS-limit} is the Yang-Yang function of the quantum
Hitchin system \cite{Nekrasov:2009rc}, and the eigenvalues of the quadratic Hamiltonians of the
edges are
\begin{equation}\label{eq::YY-eigenvalues}
E_e\;=\;\hbar q_e\,\partial_{q_e}\mathcal{W}\ ,\qquad \mathcal{W}\;\simeq\;\frac{1}{2\hbar}\sum_e a_e^2\,\log q_e\;+\;\dots\ ,
\end{equation}
where the second relation holds at weak coupling, so that the $E_e$ approach the quadratic Casimir values of the residues at the nodes. With full surface operators, Nekrasov's partition function becomes an affine $\hat{\mathfrak{g}}$ conformal block on $\Sigma_{g,N}$ at the level
\begin{equation}\label{eq::defect-level}
k+h^\vee\;=\;-\,\varepsilon_1/\varepsilon_2\ ,
\end{equation}
which becomes critical in the NS limit \cite{Alday:2010vg,Kanno:2011fw,Frenkel:2015rda,Balasubramanian:2017gxc}. This is the gauge theory version of the critical level limit of Section~\ref{Subs::Critical level limit and the Gaudin model}, with the singular factor in equation \eqref{eq::NS-limit} in the role of the semi-classical factor $\exp(S/\epsilon)$. The defect parameters $x_k$ are coordinates on the space $\mathrm{Bun}^{\text{par}}_G(\Sigma_{g,N})$ of holomorphic $G$-bundles with parabolic structures at the punctures, and in a Lagrangian frame they exhaust it, so that the normalised defect partition function \eqref{eq::NS-defect} is a wavefunction of the quantum Hitchin system. On the side of conformal blocks, this space is the moduli space $\mathcal{M}$ of equation \eqref{eq::second_coset} for the maximally degenerate curve, with the twists of Section~\ref{Ss::genus_g_integrable_model} as holonomies and the insertion points in $X$ as parabolic structures. By the main result of Section~\ref{S:Hitchin}, the blocks of the channel $\Gamma$ are joint eigenfunctions of the Hamiltonians in the maximal degeneration labelled by $\Gamma$. In the dictionary, defect parameters correspond to cross ratios, and the NS partition function with surface operators at weak coupling corresponds to conformal blocks in the channel $\Gamma$.

\paragraph{Blocks from partition functions.}
The last correspondence can be turned into a formula. In the normalised defect partition function \eqref{eq::NS-defect}, we send all couplings $q_e$ of the frame $\Gamma$ to zero at fixed defect parameters, after removing $x$-independent powers of the $q_e$, and set
\begin{equation}\label{eq::psi-Gamma}
\psi_\Gamma(x;a,m;\hbar)\;=\;\lim_{q\to0}\,\psi(x;a,m,q;\hbar)\ .
\end{equation}
The conformal blocks of the channel $\Gamma$, normalised as in equation \eqref{eq:correlatorgenusg}, are then given by
\begin{equation}\label{eq::blocks-from-Z}
g^{\Gamma;\{\Delta_i\}}_{\{\Delta_e,\ell_e\}}(\zeta)\;=\;\mathcal{N}\,\omega(x)\,\psi_\Gamma(x;a,m;\hbar)\ ,\qquad x\;=\;x(\zeta)\ ,
\end{equation}
with the following identification of parameters. The Coulomb parameters $a_e$ and the masses $m$ are $\hbar$ times the $\rho$-shifted weights of the exchanged fields $\mathcal{O}_e$ and of the external fields $\phi_i$, respectively, with eigenvalues given by equation \eqref{eq::mass-eigenvalues} in $d=4$. The defect parameters $x_k$ are coordinates on $\mathcal{M}$, related to the cross ratios $\zeta$ by a change of variables $x(\zeta)$. The constant $\mathcal{N}$ is independent of $x$ and absorbs the one-loop factors and the normalisation of the blocks, while $\omega(x)$ is an elementary prefactor that conjugates the limiting Hitchin Hamiltonians into the Casimir operators in the coordinates $\zeta$. Given the identification of the higher Hamiltonians anticipated above, both sides are joint eigenfunctions of the same operators with matching eigenvalues, and the leading power of $\psi_\Gamma$ in the OPE limit selects the block among the solutions. The remaining parameters of the gauge theory have no counterpart: the couplings $q_e$ have been sent to zero, $\varepsilon_1$ has been removed in the NS limit, and $\hbar$ drops out. Indeed, all weights in the localisation computation are linear in $a$, $m$ and $\hbar$, so that, up to $x$-independent factors, $\psi_\Gamma$ depends on $\hbar$ only through the ratios $a_e/\hbar$ and $m/\hbar$, i.e.\ through the $\rho$-shifted weights themselves. An explicit example is worked out in Section~\ref{SS:example-4pt}.

\subsection{Example: four-point blocks on the sphere}
\label{SS:example-4pt}

Let us now show how the dictionary between gauge theory and $d$-dimensional conformal blocks
allows us to reproduce the simplest flat space block beyond the three-point function, namely the
four-point block of scalar fields. We mostly focus on $d=1$, where the gauge theory counterpart is
well established in the literature and serves as a simple illustration. At the end, we briefly discuss the closely related case of scalar blocks in
$d=4$.

\paragraph{Conformal blocks in $d=1$.}
In $d=1$, the complexified conformal algebra is $\mathfrak{so}(3,\mathbb{C})\cong\mathfrak{sl}(2,\mathbb{C})$,
of type $B_1=A_1$. Unlike for other odd $d$, it is of ADE type, and the discussion of
Section~\ref{SS:classS-to-Hitchin} applies with minor adaptations. A four-point function of
primaries $\phi_i(z_i)$ with weights $\Delta_i$ has a single cross ratio $z$, and its s-channel
blocks read
\begin{equation}\label{eq::1d_4pt_block}
g_\Delta(z)=z^\Delta\,{}_2F_1\big(\Delta-\Delta_{12},\,\Delta+\Delta_{34};\,2\Delta;\,z\big)
=\sum_{n\ge0}\frac{(\Delta-\Delta_{12})_n\,(\Delta+\Delta_{34})_n}{n!\,(2\Delta)_n}\,z^{\Delta+n}\ ,
\end{equation}
where $\Delta$ is the weight of the exchanged field and $\Delta_{ij}$ denotes the difference of
$\Delta_i$ and $\Delta_j$. The $n$-th term in the sum is the contribution of the descendant
$L_{-1}^n|\Delta\rangle$. Its (squared) norm is $n!\,(2\Delta)_n$, and the two Pochhammer symbols in the
numerator come from its three-point functions with $\phi_1\phi_2$ and with $\phi_3\phi_4$.

\paragraph{Gauge theory.}
For $\mathfrak{sl}(2)$, there is a single type of regular puncture, the full puncture with flavour
symmetry $SU(2)$, and the four-punctured sphere gives $SU(2)$ gauge theory with four fundamental
hypermultiplets \cite{Gaiotto:2009we}. The masses at the puncture of $\phi_i$ are $\pm m_i$, and
the Coulomb parameter has the eigenvalues $\pm a$, with
\begin{equation}\label{eq::sl2-masses}
m_i\;=\;\hbar\,\big(\Delta_i-\tfrac12\big)\ ,\qquad a\;=\;\hbar\,\big(\Delta-\tfrac12\big)\ ,
\end{equation}
as dictated by the $\rho$-shift of $\mathfrak{sl}(2)$, in analogy with equation
\eqref{eq::mass-eigenvalues}. The masses of the hypermultiplets are $m_1\pm m_2$ and $m_3\pm m_4$.
The complex structure of the four-punctured sphere is described by the plumbing parameter $q$,
which is the gauge coupling, and the OPE channel corresponds to the weak coupling limit $q\to0$.
The full surface operator of $SU(2)$ carries a single parameter $x$, which will be identified with
the cross ratio. For the localisation computation, we follow the papers \cite{Lee:2020hfu,Jeong:2026rge}. The normalised defect partition function \eqref{eq::NS-defect}
factorises into three contributions,
\begin{equation}\label{eq::defect_psi_su2}
\psi\;=\;\psi_{\rm cl}\,\psi_{\text{1-loop}}\,\psi_{\rm inst}\ ,\qquad \psi_{\rm cl}\;=\;x^{a/\hbar}\ ,
\end{equation}
where $\psi_{\text{1-loop}}$ does not depend on $x$ and is irrelevant for the comparison with
conformal blocks. The instanton part $\psi_{\rm inst}$ is the regular part, as $\varepsilon_1$
tends to zero, of the ratio of the instanton sums with and without the defect. In the presence of
the defect, the fixed points of the $\Omega$-rotations and of constant gauge and flavour rotations
on the instanton moduli space are labelled by pairs $\vec\lambda=(\lambda^1,\lambda^2)$ of Young
diagrams, and each fixed point carries two instanton numbers,
\begin{equation}\label{eq::instanton_numbers_su2}
k_1\;=\;\lambda^1_1+\lambda^2_2+\lambda^1_3+\dots\ ,\qquad
k_2\;=\;\lambda^2_1+\lambda^1_2+\lambda^2_3+\dots\ ,
\end{equation}
where $\lambda^i_j$ is the height of the $j$-th column of $\lambda^i$. The instanton sum is a
double series in $x$ and $q/x$,
\begin{equation}\label{eq::Zinst_defect}
Z_{\rm inst}\;=\;\sum_{\vec\lambda}\,x^{k_1}\,(q/x)^{k_2}\,Z_{\vec\lambda}(a,m;\varepsilon_1,\hbar)\ ,
\end{equation}
whose coefficients $Z_{\vec\lambda}$ are rational functions of the Coulomb parameter, the masses
and $\varepsilon_{1,2}$, determined by the weights of the symmetries at the fixed point
\cite{Lee:2020hfu,Jeong:2026rge}. We shall not need them in general.

\paragraph{The degeneration limit.}
In the limit $q\to0$ at fixed $x$, the instanton sum without the defect tends to one, and only
fixed points with $k_2=0$ survive in equation \eqref{eq::Zinst_defect}. By equation
\eqref{eq::instanton_numbers_su2}, these have $\lambda^2=\emptyset$ and $\lambda^1$ a single column
of height $n=k_1$. Their contributions do not depend on $\varepsilon_1$, so that the NS limit acts
trivially on them, and they are given by
\begin{equation}\label{eq::Zn_su2}
Z_n\;=\;\prod_{s=1}^{n}\frac{\big(a-\mu_1+\hbar(s-1)\big)\big(a-\mu_2+\hbar(s-1)\big)}{\hbar s\,(2a+\hbar s)}
\;=\;\frac{\big(\frac{a-\mu_1}{\hbar}\big)_n\big(\frac{a-\mu_2}{\hbar}\big)_n}{n!\,\big(1+\frac{2a}{\hbar}\big)_n}\ .
\end{equation}
Each fixed point contributes the product of the weights of the hypermultiplet zero modes divided by the product of the weights of the tangent space to the instanton moduli space \cite{Kanno:2011fw,Alday:2010vg}. In equation \eqref{eq::Zn_su2}, the denominator thus comes from the vector multiplet and the numerator from the fundamental hypermultiplets. Each of the two pairs of fundamental hypermultiplets, associated with the external fields $\phi_1,\phi_2$ and $\phi_3,\phi_4$, has one zero mode for each box, and in this sector their weights depend on a single combination of its masses. We choose these combinations as
\begin{equation}\label{eq::mu_su2}
\mu_1\;=\;m_1-m_2-\tfrac{\hbar}{2}\ ,\qquad \mu_2\;=\;m_4-m_3-\tfrac{\hbar}{2}\ .
\end{equation}
Summing over $n$ and including the classical contribution, we obtain the function
\eqref{eq::psi-Gamma}, up to $x$-independent factors,
\begin{equation}\label{eq::psi_deg_su2}
\psi_\Gamma(x)\;=\;x^{a/\hbar}\,{}_2F_1\Big(\tfrac{a-\mu_1}{\hbar},\,\tfrac{a-\mu_2}{\hbar};\,1+\tfrac{2a}{\hbar};\,x\Big)\ .
\end{equation}
With the identification \eqref{eq::sl2-masses}, the parameters of the hypergeometric function
become $\Delta-\Delta_{12}$, $\Delta+\Delta_{34}$ and $2\Delta$. Identifying the defect parameter
$x$ with the cross ratio $z$, we therefore recover the block \eqref{eq::1d_4pt_block}, up to the
prefactor $z^{1/2}$,
\begin{equation}\label{eq::4point_to_gauge_precise_1d}
g_\Delta(z)\;=\;z^{1/2}\,\psi_\Gamma(z)\ .
\end{equation}
This is the formula \eqref{eq::blocks-from-Z}, with $z^{1/2}$ as the prefactor $\omega$. The
match holds term by term: the $n$-instanton configuration reproduces the contribution of the
descendant $L_{-1}^n|\Delta\rangle$, with the vector multiplet providing its norm and the two
fundamental hypermultiplets its three-point functions. The prefactor $z^{1/2}$ can be traced back
to the precise relation between the differential equation satisfied by $\psi_\Gamma$ and the
Casimir equation of the $\mathfrak{sl}(2)$ Gaudin model associated with the four-point function.

\paragraph{Scalar blocks in $d=4$.}
In a four-point function of scalars in $d=4$, only symmetric traceless tensors can be exchanged,
and the s-channel block is known in closed form,
\begin{equation}\label{eq::4point_block_4d}
g_{\Delta,\ell}(z,\bar{z})\;=\;\frac{z\bar{z}}{z-\bar{z}}\Big[k_{\Delta+\ell}(z)\,k_{\Delta-\ell-2}(\bar{z})-(z\leftrightarrow\bar{z})\Big]\ ,
\end{equation}
where $z$ and $\bar z$ are the two cross ratios, $\Delta$ and $\ell$ are the weight and the spin
of the exchanged field, and
\begin{equation}\label{eq::k-beta}
k_\beta(z)\;=\;z^{\beta/2}\,{}_2F_1\big(\tfrac\beta2-\tfrac{\Delta_{12}}2,\,\tfrac\beta2+\tfrac{\Delta_{34}}2;\,\beta;\,z\big)\ .
\end{equation}
Apart from a simple prefactor, the block is thus built from products of functions of $z$ and of
$\bar z$.

On the gauge theory side, the algebra is now $\mathfrak{sl}(4)$, and scalar fields correspond to
punctures of type $[2,2]$. The compactification surface is again the four-punctured sphere, with
the plumbing parameter $q$ as gauge coupling. The theory is Lagrangian and has been discussed in
the literature, see e.g.\ \cite{Gaiotto:2012uq}: it is a $USp(4)$ gauge theory with four
fundamental hypermultiplets and one hypermultiplet in the traceless antisymmetric
representation.\footnote{In the terminology of \cite{Gaiotto:2012uq} the theory of four $[2,2]$ punctures is ``bad''.} As anticipated in Section~\ref{SS:6d-origin}, the collision of
two $[2,2]$ punctures thus produces a gauge group smaller than $SU(4)$. Its Casimir elements have
degrees two and four, matching the two Casimir operators that act on scalar four-point blocks. For
a scalar field $\phi_i$, equation \eqref{eq::mass-eigenvalues} gives the four masses
$\pm m_i\pm\hbar/2$, and the hypermultiplet masses are $m_1\pm m_2$ and $m_3\pm m_4$. The Coulomb
parameter of $USp(4)$ has the eigenvalues $\pm a_+$ and $\pm a_-$ in the four-dimensional
representation. For a symmetric traceless tensor with weight $\Delta$ and spin $\ell$, i.e.\ with
spins $(\ell,0)$, they follow from equation \eqref{eq::mass-eigenvalues}, and we find
\begin{equation}\label{ex:coulomb}
m_i\;=\;\tfrac{\hbar}{2}\,(\Delta_i-2)\ ,\qquad a_+\;=\;\tfrac{\hbar}{2}\,(\Delta+\ell-1)\ ,\qquad a_-\;=\;\tfrac{\hbar}{2}\,(\Delta-\ell-3)\ .
\end{equation}
A full surface operator of $USp(4)$ carries two parameters, which should be identified with the
two cross ratios. To recover the block \eqref{eq::4point_block_4d}, one would have to compute the
normalised defect partition function in the limit $q\to0$, as for $\mathfrak{sl}(2)$. To the best
of our knowledge, this computation has not been carried out in the literature, and we do not
attempt it here. We only point out a property of the gauge theory that suggests the structure of
the conformal block \eqref{eq::4point_block_4d}.

When the antisymmetric hypermultiplet is massless, the scalar potential has a flat direction
along which this hypermultiplet acquires an expectation value. Along it, $USp(4)$ is broken to
the subgroup $SU(2)_+\times SU(2)_-$ generated by its long roots, which are $(\pm2,0)$ and
$(0,\pm2)$ in an orthogonal basis of the Cartan subalgebra. In the vacuum we consider, the
Coulomb parameters of the two factors are $a_+$ and $a_-$. Under $SU(2)_+\times SU(2)_-$, the
adjoint, antisymmetric and fundamental representations of $USp(4)$ decompose as
\begin{equation}
\mathbf{10}\to(\mathbf 3,\mathbf 1)+(\mathbf 1,\mathbf 3)+(\mathbf 2,\mathbf 2)\,,\qquad
\mathbf{5}\to(\mathbf 2,\mathbf 2)+(\mathbf 1,\mathbf 1)\,,\qquad
\mathbf{4}\to(\mathbf 2,\mathbf 1)+(\mathbf 1,\mathbf 2)\,.
\end{equation}
The components of the vector multiplet in the $(\mathbf 2,\mathbf 2)$ acquire masses through the
Higgs mechanism, combining with the $(\mathbf 2,\mathbf 2)$ components of the antisymmetric
hypermultiplet. Each fundamental hypermultiplet supplies one doublet to each $SU(2)$ factor, so
that both factors inherit the same four flavour masses $m_1\pm m_2$ and $m_3\pm m_4$. At low
energies, the theory along this flat direction is therefore described by two decoupled copies of
$SU(2)$ gauge theory with four fundamental hypermultiplets, together with a free neutral
hypermultiplet. Since the metric on the Coulomb branch does not depend on the expectation values
of hypermultiplets, this description has been used, e.g., in \cite{Douglas:1996js} to argue that
the prepotential of the full theory is the sum of the two $SU(2)$ prepotentials. This is a
statement in flat space, and it does not directly imply a factorisation in the
$\Omega$-background and in the presence of a surface defect. Nonetheless, it is suggestive to
consider the defect in this low energy description.

The full surface operator then restricts to full surface operators of the two factors, whose
parameters we denote by $y_\pm$. For each factor, the normalised defect partition function in the
limit $q\to0$ is the function \eqref{eq::psi_deg_su2} found above for $d=1$, with $a$ replaced by
$a_\pm$ and with the weights
\begin{equation}\label{eq::mu_4d}
\mu_1\;=\;m_1-m_2-\tfrac{\hbar}{2}\;=\;\tfrac{\hbar}{2}\,(\Delta_{12}-1)\ ,\qquad
\mu_2\;=\;m_4-m_3-\tfrac{\hbar}{2}\;=\;-\tfrac{\hbar}{2}\,(\Delta_{34}+1)\ .
\end{equation}
Identifying $y_+$ with $z$ and $y_-$ with $\bar z$, the product of the two defect partition
functions reproduces the product $k_{\Delta+\ell}(z)\,k_{\Delta-\ell-2}(\bar z)$ in the block
\eqref{eq::4point_block_4d}, up to the prefactor $(z\bar z)^{1/2}$, while the second product is
obtained by exchanging $a_+$ and $a_-$, which is a Weyl reflection of $USp(4)$. Compared with the
full formula \eqref{eq::4point_block_4d}, this heuristic argument misses only the overall factor
$(z\bar z)^{3/2}/(z-\bar z)$. In order to match the block precisely with the gauge theory partition
function, one would have to compare the differential equations satisfied by the block and by the
defect partition function, as in the $\mathfrak{sl}(2)$ case.

\section{Summary and Perspectives}
\label{S:Summary and Perspectives}

In this paper, we have established a direct relation between quantum Hitchin integrable systems and conformal blocks of $d$-dimensional CFTs on a large family of conformally flat manifolds. In Section~\ref{S:Sewing Conformally Flat Manifolds}, we generalised the sewing of three-holed spheres \cite{Benjamin:2023qsc,Simmons-Duffin:2025qox} to construct manifolds of arbitrary genus $g$ with $N$ insertions, on which correlation functions are determined by the same dynamical data as on $S^d$. After reducing the space of cross ratios to the graph-independent coset $\mathcal{M}=G\backslash(G^g\times X^N)$, we constructed the commuting quadratic Casimir operators for $N$-point correlators in any OPE channel, whose joint eigenfunctions are the conformal blocks, and revisited the genus-one thermal geometry $S^1\times S^{d-1}$ as a central example. Section~\ref{S:WZNW Models and Critical Level Integrable Systems} reviewed how quantum Hitchin Hamiltonians arise in the critical-level limit of WZNW models on an auxiliary Riemann surface $\Sigma_{g,N}$ \cite{Bernard:1987df,Bernard:1988yv,Feigin:1994in}. Finally, in Section~\ref{S:Hitchin}, we showed that the quadratic Casimir operators of any OPE channel $\Gamma$ emerge from these Hamiltonians in a maximal degeneration of $\Sigma_{g,N}$ dictated by $\Gamma$. For $g\ge 1$, this degeneration proceeds in two steps, first pinching all $a$-cycles to reduce $\Sigma_{g,N}$ to an $(N+2g)$-punctured sphere, and then taking a scaling limit on the punctures which depends on the OPE channel.

\begin{figure}[ht]
\centering
\begin{tikzpicture}[
    line width=0.8pt,
    item/.style={font=\small, inner sep=4pt},
    arr/.style={-{Stealth[length=5pt]}, line width=0.8pt},
    darr/.style={{Stealth[length=4.5pt]}-{Stealth[length=4.5pt]}, line width=0.7pt},
    lab/.style={font=\footnotesize}
]
  \node[item] (classS)  at (-2.8, 2.0) {Class $\mathcal{S}$ theories};
  \node[item] (wznw)    at ( 2.8, 2.0) {WZNW models};
  \node[item] (hitchin) at ( 0.0, 0.3) {Quantum Hitchin systems};
  \node[item] (blocks)  at ( 0.0,-1.4) {Conformal blocks};

  \draw[darr] (classS.east) -- (wznw.west)
    node[midway, above=2pt, lab, text=black!60] {eq.~\eqref{eq::defect-level}};

  \draw[arr] ([xshift=0.3cm]classS.south) -- ([xshift=-0.6cm]hitchin.north)
    node[midway, left=6pt, lab] {$\varepsilon_1\to 0$ (Sec.~\ref{S:From Class S Theories to Conformal Blocks})};

  \draw[arr] ([xshift=-0.3cm]wznw.south) -- ([xshift=0.6cm]hitchin.north)
    node[midway, right=6pt, lab] {$k\to -h^\vee$ (Sec.~\ref{S:WZNW Models and Critical Level Integrable Systems})};

  \draw[arr] (hitchin.south) -- (blocks.north)
    node[midway, right=6pt, lab] {maximal degeneration (Sec.~\ref{S:Hitchin})};
\end{tikzpicture}
\caption{Summary of the relations between class $\mathcal{S}$ theories, WZNW models, quantum Hitchin systems, and conformal blocks.}
\label{fig:summary-diagram}
\end{figure}
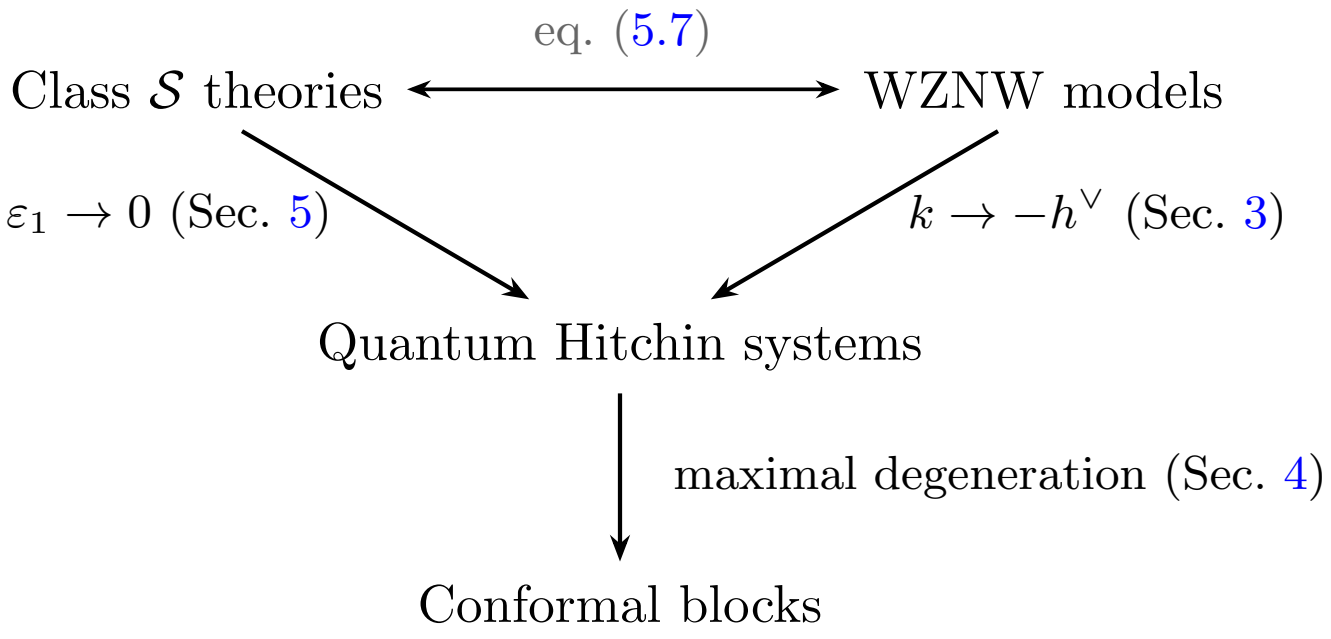

\smallskip
In Section~\ref{S:From Class S Theories to Conformal Blocks}, we used the common appearance of Hitchin systems \cite{Donagi:1995cf,Gaiotto:2009we} to connect four-dimensional $\mathcal{N}=2$ gauge theories of class $\mathcal{S}$ to conformal blocks, establishing the dictionary of Table~\ref{tab:classS-dictionary}. In this dictionary, blocks without tensor structures correspond to Lagrangian theories, where they arise from the weak-coupling limit of the Nekrasov--Shatashvili partition function with a full surface operator \cite{Nekrasov:2009rc,Alday:2010vg,Kanno:2011fw,Frenkel:2015rda}, whereas blocks with non-trivial tensor structures, such as thermal blocks with insertions in $d\ge 3$, correspond to non-Lagrangian theories. The structure of these relations is sketched in Figure~\ref{fig:summary-diagram}.

\smallskip
Our results open several directions for future work. At a technical level, the most immediate step is to extend the degeneration of Section~\ref{S:Hitchin} to higher-order Hitchin Hamiltonians, so as to recover the higher-order Casimir and vertex differential operators needed to characterise $N$-point blocks completely, as already established on $S^d$ \cite{Buric:2021ywo,Buric:2021kgy}. A second natural generalisation is to include spinning external fields, following \cite{Schomerus:2016epl,Schomerus:2017eny,Buric:2022ucg}, by replacing $X=G/P_0$ with larger flag manifolds encoding polarisations and assigning the corresponding representations to the punctures.

\smallskip
A third and more ambitious direction is to import methods from quantum integrability into the solution theory of higher-genus and thermal Casimir equations. Even before solving the differential equations, the Hitchin framework immediately fixes the number and degrees of the commuting operators required to specify a block uniquely. Furthermore, techniques such as separation of variables, which apply to Hitchin systems and are especially well developed for rational Gaudin models, may become directly applicable to higher-genus and in particular thermal blocks, offering a systematic way to simplify and construct them.

\smallskip
Finally, the gauge-theory dictionary of Section~\ref{S:From Class S Theories to Conformal Blocks} raises several longer-term questions. While direct CFT methods remain more practical for computing explicit blocks in $d\ge 3$, completing the dictionary on the gauge-theory side could still yield valuable structural insight, as well as uniform combinatorial formulas in Lagrangian frames such as $d=1$ blocks at arbitrary genus. In particular, it would be interesting to see how non-Lagrangian building blocks can be included in the partition-function correspondence, for instance via the refined topological vertex \cite{Iqbal:2007ii,Hollands:2011zc,Bao:2013pwa,Mitev:2014isa,Coman:2019eex} or through suitable generalisations of surface operators. Perhaps the most intriguing long-term prospect concerns crossing symmetry. Since different OPE channels $\Gamma$ correspond to different pants decompositions of $\Sigma_{g,N}$, and hence to S-dual frames of the same class $\mathcal{S}$ theory, relating two channels amounts to connecting distinct boundary points of the moduli space $\mathcal{M}_{g,N}$. Moving away from the maximal degeneration limit could therefore provide a new handle on crossing transformations between higher-genus or thermal blocks, such as that between the sunrise and dumbbell channels at genus two, by translating them into S-duality or monodromy transformations of the underlying Hitchin or KZB system.

\paragraph{Acknowledgements:} We would like to thank Jonah Baerman, Guido Bonori, Jakob Hollweck, Sylvain Lacroix, Sylvain Ribault and Alessandro Vichi for discussions and comments during different stages of this project.
IB is funded by Taighde Éireann – Research Ireland under Grant number SFI-22/FFP-P/11444. FM and VS are funded by the German Research Foundation DFG – SFB 1624 – “Higher structures, moduli spaces and integrability” – 506632645. This project also received funding from the German Research Foundation DFG under Germany’s Excellence Strategy - EXC 2121 Quantum Universe - 390833306. FR is supported by the European Union ERC “QFTinAdS”, project number 101087025. We used the language models Claude (Anthropic) and ChatGPT (OpenAI) to assist with polishing the text and checking computations. The authors take full responsibility for the content of this paper.

\appendix

\section{Casimir equations for the sunrise and dumbbell blocks}
\label{A:Casimir equations for the sunrise and dumbbell blocks}

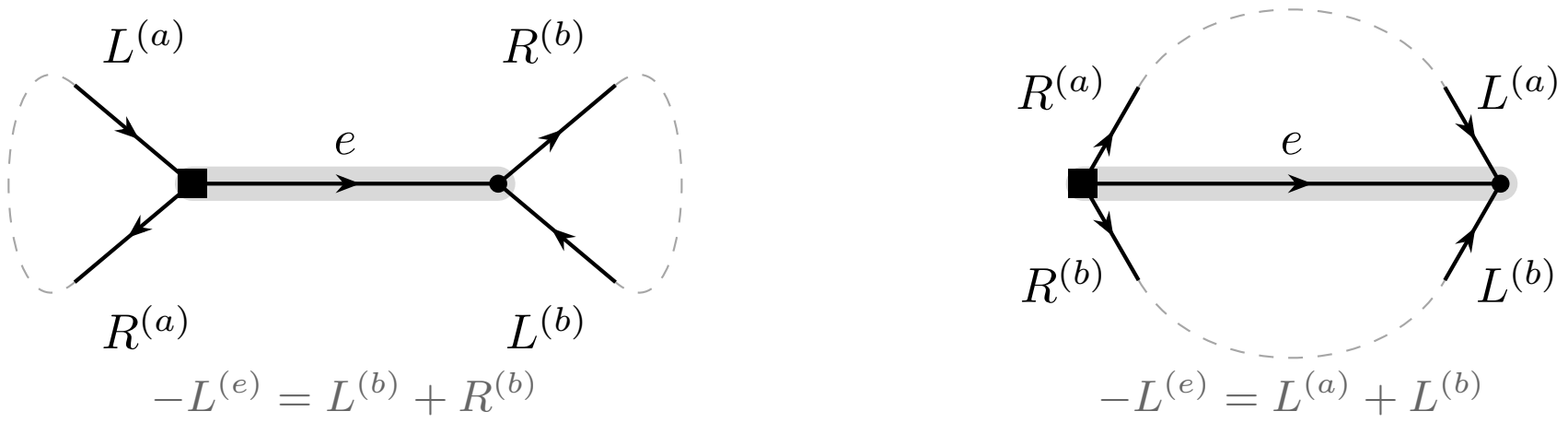
\begin{figure}[ht]
\centering
\begin{tikzpicture}[
    line width=0.8pt,
    vtx/.style={circle, fill, inner sep=1.3pt},
    base/.style={rectangle, fill, inner sep=0pt, minimum size=6pt},
    ext/.style={font=\small},
    lab/.style={font=\footnotesize},
    rule/.style={font=\footnotesize, text=black!60},
    tree/.style={black!15, line width=7pt, line cap=round},
    old/.style={black!35, dashed, thin},
    mid/.style={postaction={decorate}, decoration={markings,
        mark=at position 0.55 with {\arrow{Stealth[length=5pt]}}}}
]

\begin{scope}
  \coordinate (v1) at (0,0); \coordinate (v2) at (2.2,0);
  \coordinate (a) at ($(v1)+(140:1.1)$); \coordinate (b) at ($(v1)+(220:1.1)$);
  \coordinate (c) at ($(v2)+(40:1.1)$);  \coordinate (d) at ($(v2)+(-40:1.1)$);
  \draw[old] (a) to[out=140, in=220, looseness=1.5] (b);
  \draw[old] (c) to[out=40,  in=-40, looseness=1.5] (d);
  \draw[tree] (v1) -- (v2);
  \draw[mid] (v1) -- node[ext, above=2pt] {$e$} (v2);
  \node[rule] at (1.1,-1.5) {$-L^{(e)}=L^{(b)}+R^{(b)}$};
  \draw[mid] (a) -- (v1);  \draw[mid] (v1) -- (b);
  \draw[mid] (d) -- (v2);  \draw[mid] (v2) -- (c);
  \node[ext, anchor=south west] at ($(a)+(0.05,0.02)$) {$L^{(a)}$};
  \node[ext, anchor=north west] at ($(b)+(0.05,-0.02)$) {$R^{(a)}$};
  \node[ext, anchor=south east] at ($(c)+(-0.05,0.02)$) {$R^{(b)}$};
  \node[ext, anchor=north east] at ($(d)+(-0.05,-0.02)$) {$L^{(b)}$};
  \node[vtx] at (v1) {}; \node[vtx] at (v2) {};
  \node[base] at (v1) {};
\end{scope}

\begin{scope}[xshift=6.4cm]
  \coordinate (v1) at (0,0); \coordinate (v2) at (3.0,0);
  \coordinate (a) at ($(v1)+(60:0.8)$);  \coordinate (b) at ($(v2)+(120:0.8)$);
  \coordinate (c) at ($(v1)+(-60:0.8)$); \coordinate (d) at ($(v2)+(-120:0.8)$);
  \draw[old] (a) to[out=60, in=120] (b);
  \draw[old] (c) to[out=-60, in=-120] (d);
  \draw[tree] (v1) -- (v2);
  \draw[mid] (v1) -- node[ext, above=2pt] {$e$} (v2);
  \node[rule] at (1.5,-1.5) {$-L^{(e)}=L^{(a)}+L^{(b)}$};
  \draw[mid] (v1) -- (a);  \draw[mid] (b) -- (v2);
  \draw[mid] (v1) -- (c);  \draw[mid] (d) -- (v2);
  \node[ext, anchor=east] at ($(a)+(-0.08,0)$) {$R^{(a)}$};
  \node[ext, anchor=west] at ($(b)+(0.08,0)$)  {$L^{(a)}$};
  \node[ext, anchor=east] at ($(c)+(-0.08,0)$) {$R^{(b)}$};
  \node[ext, anchor=west] at ($(d)+(0.08,0)$)  {$L^{(b)}$};
  \node[vtx] at (v1) {}; \node[vtx] at (v2) {};
  \node[base] at (v1) {};
\end{scope}
\end{tikzpicture}
\caption{The graphs $\Gamma_{\rm cut}$ for the dumbbell (left) and the sunrise (right) with $(g,N)=(2,0)$. In the dumbbell, the tree edge $e$ is a bridge and carries a conjugation generator. In the sunrise, it lies on a loop and carries one-sided translations.}
\label{fig:bridge-vs-loop}
\end{figure}

As a further example of the general construction of Casimir equations described in Section \ref{S:Sewing Conformally Flat Manifolds}, we review here the derivation of these equations for the two OPE channels of the manifold with $(g,N)=(2,0)$ already studied in \cite{Simmons-Duffin:2025qox}, adapting it to our discussion. For simplicity of the presentation, we will stick to $1d$, but the same reasoning applies to higher dimensions.\\
According to the formula \eqref{eq::second_coset}, the moduli space in this case is
\begin{equation}
  \mathcal{M}=G\;\backslash (G\times G)\,, \qquad (a,b)\;\longmapsto\;(\gamma a\gamma^{-1},\,\gamma b\gamma^{-1})\ .
\end{equation}
If we restrict to $1d$, $G=SL(2,\mathbb{R})$ and $\dim \mathcal{M}=3$. We can thus use as global coordinates the set
\begin{equation}\label{eq:xyz}
  x=\mathrm{tr}\,a,
  \qquad
  y=\mathrm{tr}\,b,
  \qquad
  z=\mathrm{tr}\!\left(a^{-1}b\right).
\end{equation}
In these coordinates, the left and right action on $(a,b)$ read
\begin{equation}\label{eq::g_2_N_0_actions}
\begin{aligned}
     L^{(a)}_{A}&=\mathrm{tr}(t_Aa)\,\partial_x-\mathrm{tr}\!\left(t_Aba^{-1}\right)\partial_z ,\quad R^{(a)}_{A}=-\mathrm{tr}(t_Aa)\,\partial_x+\mathrm{tr}\!\left(t_Aa^{-1}b\right)\partial_z,\\[2pt]
     L^{(b)}_{A}&=\mathrm{tr}(t_Ab)\,\partial_y+\mathrm{tr}\!\left(t_Aba^{-1}\right)\partial_z, \quad R^{(b)}_{A}=-\mathrm{tr}(t_Ab)\,\partial_y-\mathrm{tr}\!\left(t_Aa^{-1}b\right)\partial_z
\end{aligned}
\end{equation}
In order to spell out the Casimir equations, we need to choose a spanning tree for the internal edges of the OPE diagrams. Here we follow the same choice done in Section \ref{Ss::Reduction to a graph independent description} when discussing these genus two examples, and pick the middle edge for the case of the sunrise graph and the bridge one for the dumbbell. Both diagrams have three internal edges and no legs, so we expect to have three Casimir equations associated to them. Furthermore, from the results of Section \ref{Ss::Casimirs_reduction_to_coset}, it is also immediate that two of the three Casimir equations, namely those associated to the edges that are not in the spanning tree, will be the same for both OPE diagrams. Let us start from those. For the edge associated to the generator $a$ we have, acting twice with \eqref{eq::g_2_N_0_actions}
\begin{equation*}
\begin{aligned}
L^{(a)}_{A}L^{(a)}_{B}f
  =&\, \tr(t_Bt_Aa)\,\partial_x f
      +\tr\!\left(t_At_Bba^{-1}\right)\partial_z f\\[0.2ex]
  &+\tr(t_Ba)\,\tr(t_Aa)\,\partial_x^2 f+\tr\!\left(t_Bba^{-1}\right)\tr\!\left(t_Aba^{-1}\right)\partial_z^2 f\\
  &-\Big[\tr(t_Ba)\,\tr\!\left(t_Aba^{-1}\right)
        +\tr\!\left(t_Bba^{-1}\right)\tr(t_Aa)\Big]\partial_x\partial_z f\;.
\end{aligned}
\end{equation*}
Contracting with $\kappa^{AB}$ (here the normalisation convention is $\kappa_{AB}=2\,\tr(t_At_B)$) and using the following properties of $SL(2,\mathbb{R})$ matrices
\begin{itemize}
\renewcommand\labelitemi{$\vcenter{\hbox{\tiny$\bullet$}}$}
    \item $M^{2}=(\tr M)\,M-\mathds{1}$ (Cayley-Hamilton)
    \item   $\kappa^{AB}\,\mathrm{tr}(t_A h_1)\,\mathrm{tr}(t_B h_2)
  =\tfrac12\,\mathrm{tr}(h_1h_2)-\tfrac14\,\mathrm{tr}\,h_1\;\mathrm{tr}\,h_2 ,
  \qquad
  \kappa^{AB}\,t_At_B=\tfrac34\,\mathds{1}$
\end{itemize}
one obtains
\begin{equation}\label{eq::Ca_genus_2_example}
    C^{(a)}
  =\Big(\frac{x^{2}}{4}-1\Big)\partial_x^{2}
  +\Big(\frac{z^{2}}{4}-1\Big)\partial_z^{2}
  +\Big(\frac{xz}{2}-y\Big)\partial_x\partial_z
  +\frac34\,x\,\partial_x+\frac34\,z\,\partial_z
\end{equation}
For the edge in the graph associated to the generator $b$, a similar computation gives the expression for $C^{(b)}$, which is the same as eq. \eqref{eq::Ca_genus_2_example} with the replacement $x\leftrightarrow y$.\\
Let us now discuss the last Casimir equation, the one that is OPE-channel specific, as shown in Figure~\ref{fig:bridge-vs-loop}.

For the sunrise channel, using the choice of orientation for the OPE diagram as in Section \ref{Ss::Sewing construction and moduli spaces} and following the prescription \eqref{eq::edge_generator}, the generator $L_A^{(e)}$ associated to the single internal edge of the graph can be written as
\begin{equation}
    -L_A^{(e)}=L_A^{(a)}+L_A^{(b)}=\tr(t_Aa)\,\partial_x+\tr(t_Ab)\,\partial_y
\end{equation}
resulting in the following Casimir operator
\begin{equation*}
\begin{aligned}
    C^{(e)}_\text{sunrise}=&\;\tr(t^At_Aa)\,\partial_x+\tr(t^A t_Ab)\,\partial_y+\tr(t^Aa)\tr(t_Aa)\,\partial^2_x\\
    &+\tr(t^Ab)\tr(t_Ab)\,\partial^2_y+2\,\tr(t^Aa)\tr(t_Ab)\,\partial_x\partial_y
\end{aligned}
\end{equation*}
which by the matrix identities already used before, together with the additional property $\tr(MN)+\tr(MN^{-1})=\tr M \tr N$, can be put again in the same form of eq. \eqref{eq::Ca_genus_2_example}, now with $z\leftrightarrow y$.\\
For the dumbbell channel instead, the generator associated to the internal edge is expressed as
\begin{equation}
    -L_A^{(e)}=L_A^{(b)}+R_A^{(b)}=\tr(t_A[b,a^{-1}])\,\partial_z
\end{equation}
It changes only $z$, as it corresponds to the adjoint action on $b$. By computations completely analogous to those already shown (and the additional identity $\tr(t^Ah_1t_Ah_2)=\frac12\tr h_1\tr h_2 -\frac14 \tr(h_1h_2)$), one gets the associated Casimir
\begin{equation}
  C^{(e)}_\text{dumbbell} = \partial_z[(x^2+y^2+z^2-xyz-4)\partial_z]
\end{equation}
It is immediate to check that, as expected, both $C^{(e)}_\text{sunrise}$ and $C^{(e)}_\text{dumbbell}$ commute with $C^{(a)},C^{(b)}$, but they do not commute with each other.

\section{More details on theories of class \texorpdfstring{$\mathcal{S}$}{S}}
\label{A:More details on theories of class S}

\subsection{Puncture types for \texorpdfstring{$\mathfrak{sl}(4)$}{sl4}}
\label{SS:Puncture types for sl4}

For a theory of type $A_3$, regular punctures are labelled by the five partitions of 4. We make use of two common conventions that must be kept apart. The \emph{Nahm} partition $\lambda$ specifies an embedding $\rho_\lambda:\mathfrak{sl}(2)\to\mathfrak{sl}(n)$ and fixes the flavour symmetry $\mathfrak{f_\lambda}\subset\mathfrak{g}$ as the centraliser
\begin{equation}\label{eq::flavour-from-multiplicities}
\mathfrak{f_\lambda}\;=\;\mathfrak{z}_{\mathfrak{g}}(\rho_\lambda)\;=\; \mathfrak{s}\Big(\bigoplus_{a} \mathfrak{u}(r_a )\Big)\,,
\end{equation}
of the image of $\rho_\lambda$ in $\mathfrak{g}$. The integers $r_a $ are the multiplicities with which the integer $a$ occurs in the partition, so that $n = \sum_a a\,r_a $. For $n=4$, the Nahm partitions and the associated flavour symmetries are displayed in the first and fourth columns of Table \ref{tab:punctures}. The quantity that will matter most to us is the rank of the flavour symmetry, since it counts the number of mass parameters one can associate with the puncture. It equals 3 for the full puncture and decreases as one goes down the table; for the puncture of type $[2,2]$, as well as for the minimal puncture, it is 1. We also use the associated \emph{Hitchin} partition, which for models of type $A$ is simply the transpose $\lambda^T$ of the Nahm partition. It is shown in the second column.

\begin{table}[h]
\centering
\begin{tabular}{c|c|c|c|c}
Nahm $\lambda$ & Hitchin $\lambda^{T}$ & poles $\{p_2,p_3,p_4\}$
& flavour $\mathfrak{f}_\lambda$ & $\dim_\mathbb{C}\mathcal{O}_{\lambda^T}$\\[1mm]
\hline
$[1,1,1,1]$ & $[4]$        & $\{1,2,3\}$ & $\mathfrak{su}(4)$ & $12$ \\
$[2,1,1]$   & $[3,1]$      & $\{1,2,2\}$ & $\mathfrak{su}(2)\oplus\mathfrak{u}(1)$ & $10$\\
$[2,2]$     & $[2,2]$      & $\{1,1,2\}$ & $\mathfrak{su}(2)$ & $8$ \\
$[3,1]$     & $[2,1,1]$    & $\{1,1,1\}$ & $\mathfrak{u}(1)$ & $6$ \\
$[4]$       & $[1,1,1,1]$  & $\{0,0,0\}$ & $-$ & $0$
\end{tabular}
\caption{Regular punctures of the $A_3$ theory: the first line is the
\emph{full} puncture, the fourth the \emph{minimal} one in the terminology of
\cite{Chacaltana:2010ks}, the last line describes the absence of a puncture.}
\label{tab:punctures}
\end{table}
Two columns of the table still require a word of explanation.
The integers $p_k$ in the third column record the maximal allowed pole
orders of the meromorphic $k$-differentials $\phi_k$ appearing in the
Seiberg-Witten curve \eqref{eq::SW-curve}. Their expansion coefficients parametrise the Coulomb branch of the supersymmetric theory. The dimensions in the last column, finally, are the dimensions of the coadjoint orbits through the relevant nilpotent element. Concretely, they agree with the real dimensions of the flag manifolds
\begin{equation}\label{eq::orbit-coset}
SU(n)\big/S\Big(\prod_a U(a)^{r_a }\Big)\ ,
\end{equation}
with the same multiplicities $r_a $ that enter formula \eqref{eq::flavour-from-multiplicities}, as one checks line by line in Table~\ref{tab:punctures}.

\subsection{Trinions for \texorpdfstring{$\mathfrak{sl}(4)$}{sl4}}
\label{SS:Trinions for sl4}

Here we discuss trinions for $\mathfrak{sl}(4)$ with two full punctures and the third puncture of arbitrary type. Let $p_k^{(i)}$ denote the pole order associated with the $i$-th puncture. For an admissible trinion, the number $d_k$ of independent Coulomb branch generators of scaling dimension $k$ is given by
\begin{equation}\label{eq::dk-genus0}
d_k\;=\;1-2k+\sum_{i=1}^3 p_k^{(i)}\ ,\qquad k=2,3,4\ .
\end{equation}
The corresponding theories were classified in \cite{Chacaltana:2010ks} and are listed in Table \ref{tab:trinions}.

\begin{table}[h]
\centering
\begin{tabular}{c|c|c|c|c}
$3^{rd}$ puncture & $(d_2,d_3,d_4)$ & $\dim_{\mathbb{C}}\mathcal{M}_{C}$
& $\mathfrak{f}_{\text{global}}$ & theory \\[1mm]
\hline
$[1,1,1,1]$  & $(0,1,2)$ & $3$ & $\mathfrak{su}(4)^{3}_{k=8}$ & $T_4$\\
$[2,1,1]$    & $(0,1,1)$ & $2$ & $\mathfrak{su}(2)_6\oplus\mathfrak{su}(8)_8$
             & $R_{0,4}$\\
$[2,2]$      & $(0,0,1)$ & $1$ & $(\mathfrak{e}_7)_{8}$
             & $E_7$ MN\\
$[3,1]$      & $(0,0,0)$ & $0$ & $\mathfrak{su}(4)^2\oplus\mathfrak{u}(1)$
             & $16$ free hypers\\
$[4]$        & $-$       & $-$ & $-$ & $-$
\end{tabular}
\caption{Trinions with two full punctures; Nahm labels for the third puncture.
Data from \cite{Chacaltana:2010ks}.}
\label{tab:trinions}
\end{table}

The last line is not an oversight: type $[4]$ is the absence of a puncture, and the {\it admissibility condition} $\sum_i p_k^{(i)}\geq2k-1$ fails for every $k$. The configuration degenerates to a bare cylinder carrying an $\mathfrak{su}(4)$ vector multiplet and no matter at all. The fourth line is the free-field trinion. The third line, on the other hand, with two full punctures and one $[2,2]$ puncture is the rank one interacting theory of Minahan and Nemeschansky. It has $E_7$ flavour symmetry \cite{Minahan:1996cj} and has been realised in class $\mathcal{S}$ in
\cite{Gaiotto:2009we,Chacaltana:2010ks}. The theory has a one-dimensional Coulomb branch with a single generator of dimension $\Delta=4$, and its flavour symmetry enhances,
\begin{equation}\label{eq::e7-enhancement}
\mathfrak{su}(4)\oplus\mathfrak{su}(4)\oplus\mathfrak{su}(2)\;\subset\; \mathfrak{e}_7\,, \qquad 3+3+1\;=\;7\;=\;\mathrm{rank}\,\mathfrak{e}_7\,,
\end{equation}
the two $\mathfrak{su}(4)$ factors coming from the full punctures and the $\mathfrak{su}(2)$ from the $[2,2]$ puncture. Note that the ranks match, as they must: the number of mass parameters is fixed by the punctures and cannot change when the symmetry enhances. The enhancement itself is a strong coupling statement, invisible in the class $\mathcal{S}$ presentation, and the theory is non-Lagrangian; it does, however, possess a weakly coupled S-dual frame, as the strong coupling point of the $USp(4)$ gauge theory with six fundamental hypermultiplets \cite{Argyres:2007cn,Chacaltana:2010ks}.

\bibliographystyle{JHEP}
\bibliography{references}

\end{document}